\let\oldlabel\label % Save modern kernel \label

\documentclass[aip,jmp,12pt,
 amsmath,amssymb,
onecolumn, %%%%% Comment onecolumn to override one column format %%%%%%%
numerical,%
]{revtex4-2}

\let\label\oldlabel % Restore it before hyperref/nameref loads

\usepackage{amsthm}
\usepackage{xcolor}
\usepackage{graphicx}% Include figure files
\usepackage{dcolumn}% Align table columns on decimal point
\usepackage{bm}% bold math

\usepackage[utf8]{inputenc}
\usepackage[T1]{fontenc}

\usepackage[colorlinks=true, allcolors=blue]{hyperref}
\usepackage[dvipsnames]{xcolor}

\usepackage{pgfplots}
\usepgfplotslibrary{groupplots}
\pgfplotsset{compat=1.18}

\newcommand{\Graph}{\Gamma}
\newcommand{\me}{\mathsf{e}}
\newcommand{\mv}{\mathsf{v}}
\newcommand{\Eset}{\mathsf{E}}
\newcommand{\Vset}{\mathsf{V}}

\newtheorem{theorem}{Theorem}

\newtheorem{lemma}[theorem]{Lemma}
\newtheorem{proposition}[theorem]{Proposition}

\theoremstyle{definition}

\theoremstyle{remark}
\newtheorem*{remark}{Remark}

\makeatletter
\def\@email#1#2{%
 \endgroup
 \patchcmd{\titleblock@produce}
  {\frontmatter@RRAPformat}
  {\frontmatter@RRAPformat{\produce@RRAP{*#1\href{mailto:#2}{#2}}}\frontmatter@RRAPformat}
  {}{}
}%
\makeatother
\begin{document}

%\preprint{AIP/123-QED}

\title{A unitary scattering approach for negative energies in quantum graphs with an extension of the Kottos--Smilansky trace formula}

\author{G{\"o}khan Mutlu}
\email{gmutlu@gazi.edu.tr}
\affiliation{Fen Fakültesi, Matematik, Gazi University, Ankara, Turkey}

\author{Sven Gnutzmann}
\email{sven.gnutzmann@nottingham.ac.uk}
\affiliation{School of Mathematical Sciences, University of Nottingham, University Park, Nottingham NG7 2RD, United Kingdom}

\date{\today}% It is always \today, today,

\begin{abstract}
We construct a unitary scattering approach
to compact quantum 
graphs 
with general self-adjoint vertex conditions 
at negative energies.
We construct a unitary quantum map that is
analytic across the negative spectrum
and prove that the map and a corresponding secular 
function describe the negative spectrum
including multiplicities.
We use this to derive an exact 
trace formula for the spectral counting function 
that expresses the number of 
negative eigenvalues in an 
interval. The construction and the trace 
formula extend 
the seminal scattering approach to quantum graphs 
by Kottos and Smilansky and their trace formula to 
the 
negative spectrum. 
We also remove a geometric restriction from the 
corresponding positive-energy multiplicity theorem.
\end{abstract}

\maketitle

\section{\label{sec:intro} Introduction}

Almost thirty years ago Kottos and Smilansky 
(who
are generally credited with introducing the 
term `quantum graphs') 
developed the 
scattering
approach to quantum graphs in a series of seminal papers
\cite{kottos:1997, kottos:1998, kottos:2000} 
and directly applied it 
in the field of quantum chaos. Their work turned
quantum graphs 
into a paradigmatic model for quantum chaos. 
The main reason for this is that semiclassical methods
which are generally asymptotic approximations that are hard 
to analyze either numerically or analytically 
have exact counterparts for quantum graphs which are, in comparison,
relatively easy
to simulate or analyze on a theoretical or 
mathematically rigorous basis.
One key ingredient of this approach is the 
Kottos--Smilansky trace formula that is based on the scattering 
approach. It describes the spectrum in terms of a mean density
(the Weyl part) and a sum over interfering quantum 
amplitudes related to periodic orbits. This trace formula
is analogous to the Gutzwiller trace formula
\cite{Gutzwiller_book} for quantum systems
with underlying classically chaotic dynamics that enters through
semiclassical WKB approximations. The latter has been one of 
the main tools to physically understand 
the Bohigas--Giannoni-Schmit 
conjecture \cite{BohGiaSch_prl84}
that quantum chaotic systems show universal
spectral statistics as predicted by random matrix theory
(see the textbook \cite{QSOC} and references therein 
for an overview of the semiclassical basis for universality
based on the trace formulas of Gutzwiller in general
and Kottos--Smilansky for quantum graphs, and 
the reviews \cite{gnutzmann:2006a, berkolaiko:2026} for 
the role that quantum graphs played in the development of 
quantum chaos). \\
The timing of the Kottos--Smilansky scattering approach to quantum 
graphs coincided with a surge of interest
in the topic in mathematical spectral theory (see textbooks
\cite{BK_book,Kurasov:Book} for an overview of the now quite well 
developed spectral theory of quantum graphs). 
The first trace formula for quantum graphs had however been around
since Roth expressed the trace of the heat kernel of quantum graphs with
canonical Kirchhoff matching conditions \cite{Roth:1984}. 
The scattering approach
by Kottos and Smilansky gave a new perspective on trace 
formulas that eventually led to a rigorous proof 
by Bolte and Endres \cite{Bolte_tf} of the
Kottos--Smilansky trace formula for
self-adjoint free Schr\"odinger Hamiltonians
with general local vertex matching conditions
(considerably extending the original scope by Kottos and
Smilansky).\\
The standard Kottos–-Smilansky formulation 
describes the positive spectrum through a quantum 
map that is unitary for real wave numbers. Our aim 
is to construct an analogous unitary formulation 
directly at negative energies and derive a 
corresponding periodic-orbit expansion for the 
negative-energy counting function.
In the canonical case of Kirchhoff matching
conditions this is not relevant as the 
spectrum is non-negative with a vanishing 
ground state energy
\(E_0=0\). More general self-adjoint 
matching conditions  may lead to 
a negative spectrum depending
on the details of the matching conditions and the 
geometry of the graph \cite{KS2006, behrndt:2010}.
The aim of the present manuscript is to extend 
the scattering
approach to negative energies in a physically and 
mathematically satisfying way and extend the rigorous
approach to the Kottos--Smilansky trace 
formula by Bolte and Endres
to negative energies.

\subsection{Non-technical overview of main 
results and overview of the manuscript}

At positive energies \(E=k^2>0\) the scattering approach
to quantum graphs 
by Kottos and Smilansky \cite{kottos:1997, kottos:1998}
considers vertices as scattering centres
where incoming plane waves along the edges are transmitted and reflected
into outgoing plane waves. Mathematically this is described by 
a scattering matrix that maps incoming plane wave 
amplitudes linearly to outgoing 
plane wave amplitudes. As each plane wave carries a probability
current proportional to the absolute square of its amplitude the physical
requirement of probability conservation implies that the 
scattering matrix be unitary (and this can be derived mathematically from
vertex matching conditions that define an appropriate 
self-adjoint Schr\"odinger Hamiltonian). Unitarity of the individual
vertex scattering matrices allowed Kottos and Smilansky to introduce
the unitary quantum map \(\mathsf{U}(k)\) which 
acts on all \(2|\Eset|\) amplitudes of plane waves on all edges
(one for each direction of each edge) and describes  
the scattering at the vertices, the propagation along the edges
and the full connectivity (in terms of directed edges) 
of the quantum graph. The quantum map describes the (positive energy)
spectrum and the corresponding eigenfunctions via the 
quantization condition that \(E=k^2>0\) is in the energy spectrum if and
only if there are  (non-vanishing) plane wave amplitudes \(\mathbf{a}\) such that
\(\mathsf{U}(k) \mathbf{a} =\mathbf{a}\). This observation 
directly leads to the Kottos-Smilansky trace formula for the
counting function.
\\
Many of the formulas that describe the scattering approach for 
positive energies extend mathematically to complex and negative energies
and stay relevant for describing the spectral properties. 
However, setting \(k= i\kappa\) does not lead to a 
satisfactory `scattering' approach for negative energies. One can
give both physical and mathematical reasons for this.
Physically, one loses well defined probability currents as
oscillatory exponential functions are replaced by exponentials
\(e^{\pm i k x} \mapsto e^{\mp \kappa x}\) and the latter do not
(individually) carry any probability current. As a consequence the vertex
scattering matrices lose their physical interpretation in terms of
reflection and transmission and with that the mathematical 
property of being unitary. 
The loss of unitarity obstructs a direct application 
of a standard unitary-map derivation. Moreover, the 
non-unitary description of the spectrum that one 
obtains by straightforward analytical 
continuation has singularities at negative 
energies (including energies that may 
be in the spectrum). 
Since the standard derivation starts from a unitary 
quantum map, the loss of unitarity at negative 
energies is the main reason why the Kottos–Smilansky 
trace formula has not been extended to include the 
negative spectrum.
\\
Scattering approaches to quantum graphs 
with evanescent  
waves (described by real exponentials)  
have recently been discussed in connection
to multi-mode quantum graphs or graphs with 
piecewise constant potentials \cite{Gnutzmann_2022}
where trace formulas can describe the spectrum
near the critical energies where some evanescent 
modes become propagating or in the context of 
elastic waves in beam networks where
evanescent modes exist naturally \cite{Brewer_2018}.
The approach here builds on 
these works though the way we deal with 
evanescent waves here is based on a different idea. 
We next summarize 
the two main contributions of the present manuscript.

\subsubsection{Construction of a unitary scattering approach for negative energies}

The first is 
a construction of a unitary scattering approach to negative energies 
that overcomes the physical and mathematical limitations that 
we mentioned above. In this approach we construct a 
\emph{unitary} negative energy quantum map \(\mathsf{U}_-(\kappa)\)
with a corresponding quantization condition 
\(\mathsf{U}_-(\kappa) \mathbf{b} = \mathbf{b}\)
for some non-zero vector \(\mathbf{b}\) iff
\(E=-\kappa^2<0\) is an energy eigenvalue.
At the basis of this approach is the physical observation that
\(b\left( e^{-\kappa x} \pm i e^{\kappa x}\right)\)
carries a probability current proportional to \(\pm |b|^2\)
which restores the physical interpretation of transmission and reflection
at a vertex. When considered in this basis probability 
conservation physically implies unitarity of the corresponding
scattering matrices that express outgoing amplitudes as
a linear combination of incoming amplitudes. In our construction 
we start from the general definition of a (free) self-adjoint
Schr\"odinger Hamiltonian on the graph and derive the corresponding
unitary scattering matrices on the level of the quantum map.

\subsubsection{A trace formula for negative energies}

The second main result is the derivation and proof 
of a trace
formula for the spectral counting function for 
negative energies.
This expresses the number of negative eigenvalues 
with
\(0> E >- \kappa^2\) as a sum of a smooth function 
of \(\kappa\)
and an infinite sum over contributions from periodic 
orbits. As a side result we noticed that 
one can relax a technical assumption on the 
geometry of quantum graphs in the standard proof 
of the trace formula
by Bolte and Endres.

\subsubsection{Overview of the manuscript}

In Section~\ref{sec:construction}
we first 
summarize the definition of quantum graphs, their self-adjoint Hamiltonians and 
the scattering approach for positive energies before presenting
the construction of the scattering approach for negative energies
in Section~\ref{sec:negative_energy_scattering_approach}.
In Section~\ref{sec:known_results} we summarize the relevant known
results and theorems that concern the spectrum of quantum 
graphs, including the Kottos-Smilansky trace formula 
as proven rigorously for general matching conditions
by Bolte and Endres \cite{Bolte_tf} (where we are able to relax some
technical conditions on the geometry of the graph).
In Section~\ref{main_results} we state the main mathematical results
in a number of spectral propositions 
and theorems. These
characterize the spectrum in terms of the negative energy quantum map
and a corresponding secular function and 
lead to the negative energy
trace formula. While some proofs follow directly from definitions
and basic properties of the construction all necessary detailed 
proofs can be found in Section~\ref{sec:proofs}.
For illustration Appendix~\ref{sec:worked_examples} contains explicit 
worked examples (interval with Robin conditions, star graph with central \(\delta\)-type condition).

\section{Quantum graphs, the scattering approach 
and
its construction for negative energies}
\label{sec:construction}

\subsection{Quantum Graphs with general 
self-adjoint boundary conditions}
\label{sec:self-adjoint-qg}

A \emph{metric graph} $\Graph$ is a set 
$\Eset$ of open intervals $\me := (0,\ell_{\me})$ that
are connected at vertices $\mv\in\Vset$ such that the
intervals form the edges of a graph and
each vertex $\mv$ is
understood as a set (or equivalence class) of 
endpoints of the
edges such that each endpoint of an edge belongs 
to a unique vertex.
We use standard graph terminology: 
an edge \(\me\) is \emph{adjacent} to a vertex \(\mv\)
if one of its endpoints is the vertex \(\mv\), two vertices
\(\mv_1\) and \(\mv_2\)
are adjacent if there is an edge \(\me\) that is 
adjacent to both,
and the \emph{degree} \(d_{\mv}\) of a vertex \(\mv\)
is the number of adjacent edges.
Our standard assumptions in this paper 
include that the number
\(\left|\Eset \right|\) of edges and the 
number \(\left|\Vset\right|\)
of vertices are finite.
We enumerate the edges and vertices in an arbitrary way
as \(\me_j\) with \(j=1,\dots,\left|\Eset \right|\)
and \(\mv_k\) with \(k=1,\dots, \left|\Vset \right|\).
We also assume that the length
$\ell_j\equiv \ell_{\me_j}\in (0,\infty)$ of any edge $\me_j$ is 
positive and finite.
We also assume that the underlying graph is
simple and connected.
A simple graph has no loops 
(edges where both endpoints are the same vertex) and no
parallel edges 
(for each pair of vertices there is at most one edge
adjacent to both).
Both assumptions can be imposed
without loss of generality:
if a graph is not connected one can focus on each 
connected component and if a graph is not simple then
there is a standard construction how to define a quantum graph
in an equivalent way on an altered graph which contains
additional vertices of degree two
on parallel edges or loops
such that the altered graph is simple.

To summarize 
the above assumptions we only consider 
simple connected compact metric graphs.
In order to refer to a point or position on the metric graph  
we introduce a local coordinate
\( x_j \equiv x_{\me_j} \in (0,\ell_j)\) 
on each edge \(\me_j\in \Eset \).
The choice of direction is arbitrary, but
fixed.  
The two endpoints \(x_{\me}=0\) and \(x_{\me}= \ell_{\me}\) are referred
to as \textit{origin} \({o}(\me)\) and \textit{terminus} \({t}(\me)\).

A metric graph is turned into a \emph{quantum graph} by introducing a 
Hilbert space of wavefunctions and a self-adjoint operator,
the Hamiltonian \(H\).
The appropriate Hilbert space is the Lebesgue space of square integrable
functions on the graph
\(
  L^2(\Graph):=\bigoplus_{\me\in\Eset} L^2 \big((0, \ell_\me)\big),
\)
with its natural inner product.  
For the Hamiltonian operator one often chooses 
Schr\"odinger operators that reduce
to the standard Schr\"odinger 
equation on each edge.
A general Schr\"odinger operator locally acts as a sum of two terms:
a negative Laplacian (second derivative) describing the kinetic energy
and an additional multiplicative potential. 
In this paper, we only consider free
Schr\"odinger operators \(H\) where the potentials vanish. 
Locally it acts as
\begin{equation}
  \label{eq:laplace_def}
  H: \boldsymbol{\psi} = \left(\psi_1(x_1), \ldots, \psi_{|\Eset|}(x_{|\Eset|})\right)
  \mapsto
  \left(-\frac{d^2}{dx_1^2}\psi_1(x_1), \ldots,
    -\frac{d^2}{dx_{|\Eset|}^2}\psi_{|\Eset|}(x_{|\Eset|})\right).
\end{equation}
which shows that we need to restrict the domain of the operator
such that the second derivatives are well-defined and square-integrable.
In this light we start from the Sobolev space $H^2(\Gamma)=\bigoplus_{\me}H^2(\me)$.
In order for this operator to be self-adjoint one also needs
to restrict the domain further by imposing
appropriate matching conditions at the vertices.
We only consider matching conditions that are local at the vertices:
for each vertex \(\mv \in \Vset\) we have a set of conditions that
involve the wavefunctions (and derivatives) at adjacent edge endpoints 
that are equivalent to the given vertex.
The most general conditions have first been characterized by
Kostrykin and Schrader \cite{KS1999} and can be 
characterized in 
various ways \cite{Kuchment2004,BK_book}. For the present purpose we 
follow the 
description of Kuchment \cite{Kuchment2004}, 
with notation
adapted for the present purpose.
At each vertex \(\mv\) with degree \(d_\mv\) we 
enumerate the
adjacent edges as \(\me_n\) with \(n=1,\dots, d_\mv\) 
the matching conditions at this vertex only involve the
boundary values of
wavefunctions and their derivatives at the 
edge endpoint that is incident to the vertex \(\mv\).
We introduce the complex column vectors
\(\boldsymbol{\Psi}_\mv, \boldsymbol{\Psi}'_\mv 
\in \mathbb{C}^{d_v}\) which collect the corresponding values
\begin{equation}
    \boldsymbol{\Psi}_{\mv,n}=
    \begin{cases}
        \psi_{\me_n}(0)& \text{if  \(\mv= o(\me_n)\), }\\
        \psi_{\me_n}(\ell_{\me_n}) & 
        \text{if \(\mv = t(\me_n);\)}
    \end{cases}
    \qquad
    \boldsymbol{\Psi}'_{\mv,n}=
    \begin{cases}
        \frac{d\psi_{\me_n}}{dx_{\me_n}}(0)& 
        \text{if  \(\mv= o(\me_n)\), }\\
        -
        \frac{d\psi_{\me_n}}{dx_{\me_n}}(\ell_{\me_n}) & 
        \text{if \(\mv = t(\me_n)\).}
    \end{cases}
\end{equation}
The matching conditions can then be described in terms of 
three (complex) hermitian \(d_{\mv} \times d_{\mv}\) matrices
\(\mathsf{P}_{\mv}=\mathsf{P}_\mv^\dagger\), 
\(\mathsf{Q}_\mv=\mathsf{Q}_{\mv}^\dagger\) and 
\(\mathsf{L}_\mv=\mathsf{L}_\mv^\dagger\) 
(where we use standard 
theoretical physics notation \(\mathsf{A}^\dagger\) 
for the hermitian adjoint of the complex matrix 
\(\mathsf{A}\)).
The matrices  \(\mathsf{P}_\mv\) and \(\mathsf{Q}_\mv\)
are orthogonal projections
\begin{equation}
    \mathsf{P}_\mv + \mathsf{Q}_\mv=\mathsf{Id}, \quad
    \mathsf{P}_\mv^2=\mathsf{P}_\mv,\quad
    \mathsf{Q}_\mv^2=\mathsf{Q}_\mv,\quad
    \mathsf{P}_\mv \mathsf{Q}_\mv=
    \mathsf{Q}_\mv \mathsf{P}_\mv = \mathsf{0}.
\end{equation}
where \(\mathsf{Id}\) is the identity matrix and
\(\mathsf{0}\) the zero matrix. The matrix 
\(\mathsf{L}_\mv=\mathsf{L}_\mv^\dagger\) satisfies the following properties
\begin{equation}
    \mathsf{L}_\mv \mathsf{P}_\mv=
    \mathsf{P}_\mv \mathsf{L}_\mv=\mathsf{0},
    \quad 
     \mathsf{L}_\mv \mathsf{Q}_\mv=
    \mathsf{Q}_\mv \mathsf{L}_\mv=\mathsf{L}_\mv \ .
    \label{eq:LPQ-properties}
\end{equation}
In other words the subspace of \(\mathbb{C}^{d_\mv}\)
spanned by \(\mathbf{P}_\mv\) 
is fully contained in the kernel
of the matrix \(\mathbf{L}_\mv\) (note that 
they 
need not be the same).
We can now introduce the matching conditions 
\begin{equation}
\begin{split}
    \mathsf{P}_\mv \boldsymbol{\Psi}_\mv=\mathbf{0},
    \quad \text{and} \quad
    \mathsf{L}_\mv \boldsymbol{\Psi}_\mv+
    \mathsf{Q}_\mv \boldsymbol{\Psi}'_\mv= \mathbf{0}
    \\
    \Leftrightarrow\qquad
    \left( \mathsf{P}_\mv + \mathsf{L}_\mv\right) \boldsymbol{\Psi}_\mv+
    \mathsf{Q}_\mv \boldsymbol{\Psi}'_\mv= \mathbf{0}
    \end{split}
    \label{eq:matching_vertex}
\end{equation}
where \(\mathbf{0} \in \mathbb{C}^{d_\mv}\) is the zero 
vector.
According to theorems by Kostrykin and Schrader \cite{KS1999}
or Kuchment \cite{Kuchment2004} 
one obtains a self-adjoint Schr\"odinger Hamiltonian
if the domain of the operator \eqref{eq:laplace_def}
is further restricted
by matching conditions 
as described above at each vertex -- and, vice versa, 
for any self-adjoint Schr\"odinger operator that acts as
a free Laplacian
\eqref{eq:laplace_def} on a set of intervals, there exists
a set of vertices (equivalence classes of interval endpoint) 
that turn the set of intervals into a 
metric graph (not necessarily simple and connected) and 
matrices \(\mathsf{P}_{\mv}\), \(\mathsf{Q}_{\mv}\), 
and \(\mathsf{L}_{\mv}\) at each vertex as described above.
We will refer to the domain of the Schr\"odinger Hamiltonian
\(H\) with the above matching conditions by
\(D(H)\subset H^2(\Gamma)\).

The spectral theorem for self-adjoint operators and
the compactness of the quantum graph imply that
the stationary Schr\"odinger equation
\begin{equation}
    H\boldsymbol{\psi}= E \boldsymbol{\psi} 
\end{equation}
has non-trivial solutions \(\psi \neq 0\)
for a discrete set of real energy eigenvalues
\(E \in \{E_n\}_{n=0}^\infty \equiv \boldsymbol{\sigma}(H) \)
(the \emph{spectrum} of the Schr\"odinger Hamiltonian)
which we order in non-decreasing way
(\(E_n \le E_{n+1}\)). 
The focus of the present work is on the properties 
of the negative part of the spectrum 
\begin{equation}
    \boldsymbol{\sigma}_-(H)=\{E \in 
    \boldsymbol{\sigma}(H): E< 0\}
\end{equation}
where it is non-empty.
Some known results about bounds and the total  
number of negative eigenvalues will be summarized below.
Our main contribution is a trace formula in the tradition of
Roth, Kottos, and Smilansky
that allows to count the number of negative eigenvalues
\(a<E_n<b<0 \) in any open negative interval \((a,b)\)
(counts for closed or semi-closed intervals follow from
suitable limits).

We may combine the local conditions at all vertices by 
enumerating the vertices \(\mv=1,\dots, \left|\Vset\right| \) and 
introducing the complex column vector \(\boldsymbol{\Psi} =
\left(\boldsymbol{\Psi}_1^T, 
\dots,\boldsymbol{\Psi}_{\left| \Vset\right|}^T
\right)^T\) of dimension \(2 \left| \Eset\right|\), and block-
diagonal orthogonal projection matrices 
\(\mathsf{P}= \mathrm{diag}\left(\mathsf{P}_{1}, \dots,
\mathsf{P}_{\left|\Vset \right|}
\right)\) and \(\mathsf{Q}= \mathsf{Id}-\mathsf{P}\), 
as well as the hermitian matrix
\(\mathsf{L}= \mathrm{diag}\left(\mathsf{L}_{1}, \dots, 
\mathsf{L}_{\left|\Vset \right|}    
\right)= \mathsf{L}^\dagger\).
The properties \eqref{eq:LPQ-properties}
apply to these global matrices as well
\begin{equation}
\mathsf{L}\mathsf{P}=
\mathsf{P} \mathsf{L}=\mathsf{0},
\quad 
\mathsf{L} \mathsf{Q}=
\mathsf{Q} \mathsf{L}=\mathsf{L} \ .
\label{eq:LPQ-properties-global}
\end{equation} 
As a result, the
\(\left|\Vset \right|\) sets of matching conditions
\eqref{eq:matching_vertex} can be written as one equation
\begin{equation}
\begin{split}
    \mathsf{P} \boldsymbol{\Psi}=\mathbf{0},
    \quad \text{and} \quad
    \mathsf{L} \boldsymbol{\Psi}+
    \mathsf{Q} \boldsymbol{\Psi}'= \mathbf{0}
    \\
    \Leftrightarrow\qquad
    \left( \mathsf{P} + z \mathsf{L}\right) \boldsymbol{\Psi}+
    z \mathsf{Q} \boldsymbol{\Psi}'= \mathbf{0}
    \end{split}
    \label{eq:matching_global}
\end{equation}
where \(z \neq 0\) is an arbitrary non-vanishing complex number
(in the sequel we will often use \(z=i\)).

Since the matrix \(\mathsf{L}\) is hermitian and 
block-diagonal, one can diagonalise the matrix in the form
\begin{equation}
    \mathsf{L}= \mathsf{W} \mathsf{\Lambda} 
    \mathsf{W}^\dagger
\end{equation}
where 
\(\mathsf{\Lambda}= \mathrm{diag}(\lambda_1, \dots, 
\lambda_{2|\Eset|})\)
is a diagonal matrix that contains the real eigenvalues 
\(\lambda_n\) and
\(\mathsf{W}\) is unitary and block-diagonal (with the same 
block structure). 
The columns of \(\mathsf{W}\) are the corresponding
eigenvectors of \(\mathsf{L}\).
As \(\mathsf{L}\mathsf{P}=\mathsf{P}\mathsf{L}=0\)
the null space of \(\mathsf{L}\) contains the subspace 
spanned by the projector \(\mathsf{P}\). 
If the null space is non-trivial one can always choose 
the corresponding columns in \(\mathsf{W}\) such 
that they are either in the span of
\(\mathsf{P}\) or of \(\mathsf{Q}\). 
We refer to the spectrum of \(\mathsf{L}\)
by \(\boldsymbol{\sigma}\left(\mathsf{L}\right)\) and introduce 
its positive and negative parts as
\(\boldsymbol{\sigma}_{\pm} \left(\mathsf{L}\right)=
\{\lambda \in\boldsymbol{\sigma}\left(\mathsf{L}\right): 
\pm \lambda > 0\}\) and the non-zero spectrum 
\(\boldsymbol{\sigma}_{\mathrm{nz}}\left(\mathsf{L}\right)=
\boldsymbol{\sigma}_{+} \left(\mathsf{L}\right)
\cup
\boldsymbol{\sigma}_{-} \left(\mathsf{L}\right)
\).

\begin{remark}
The above gives a complete
classification of all self-adjoint 
Schr\"odinger 
Hamiltonians on 
a metric graph.
The definition of the free Schr\"odinger Hamiltonian on a 
metric quantum graph involves a graph
\(\Gamma\), edge lengths \(\boldsymbol{\ell}\) and 
matching conditions that are fixed by the 
matrices \(\mathsf{Q}\) and \(\mathsf{L}\).
One may thus write \(H(\Gamma, \boldsymbol{\ell}, 
\mathsf{L},\mathsf{Q})\) to show that the definition depends
on a given set of data. In the sequel, we will assume that 
this data is fixed but arbitrary 
(and obeying all stated conditions).
\end{remark}

\begin{remark}
We have formulated the corresponding
matching conditions with vanishing 
potentials or magnetic 
fields along the edge -- non-zero
(real) potentials or magnetic fields 
can be added straightforwardly. 
\end{remark}

\begin{remark}
One additional physical requirement that is often
added beyond self-adjointness is continuity of the
energy eigenfunctions at each vertex.
This leads to the so-called
\emph{\(\delta\)-type matching conditions}
at the vertex \(\mv\),
defined by the matrices
\begin{equation}
    \mathsf{Q}_\mv= 
    \frac{1}{d_{\mv}}\mathbf{1} \mathbf{1}^\dagger,
    \quad \mathsf{P}_\mv= \mathsf{Id} - \mathsf{Q}_\mv,
    \text{and}
    \quad \mathsf{L}_\mv= \lambda_{\mv} \mathsf{Q}_\mv,
\end{equation}
where \(\mathbf{1}\) refers to the column vector with
all elements equal to one. This implies continuity of 
the wave function
at the vertex and, additionally
\begin{equation}
    \lambda_{\mv} 
    \boldsymbol{\Psi}_{\mv, 1}+ 
    \frac{1}{d_\mv}\sum_{n=1}^{d_\mv}
    \boldsymbol{\Psi}'_{\mv, n}=0\ .
    \label{eq:delta_condition}
\end{equation}
One may think of this as a vertex potential 
of strength \(- d_\mv \lambda_v\). 
The case \(\lambda_{\mv}=0\) is referred to as
Kirchhoff or Neumann or standard or canonical 
or free matching conditions.
\end{remark}

\subsection{The scattering approach by Kottos and 
Smilansky}
\label{sec:KS-scattering}

Kottos and Smilansky introduced the scattering 
approach to quantum 
graphs \cite{kottos:1997,kottos:1998} for positive 
energies \(E= k^2 >0 \)
with wave number \(k>0\).
They have formulated their approach initially 
for \(\delta\)-type matching conditions.
It was generalized to general
matching conditions by Bolte 
and Endres \cite{Bolte_tf}.
It is based on the observation
that any solution to the stationary 
Schr\"odinger equation on any edge \(\me\in \Graph\) 
is a superposition of two
plane waves 
\begin{equation}
    \psi_\me(x_\me)= a_{\me_+} e^{ik (x_\me-\ell_\me/2)}
    + a_{\me_-} e^{-ik (x_\me-\ell_\me/2)}
    \label{eq:plane_waves}
\end{equation}
with some complex amplitudes \(a_{\me_+}\) and 
\(a_{\me_-}\). 
For later use, we use the convention that
the amplitudes and their phase are taken at the midpoint
\(x_e=\ell_e/2\).
The notation \(\me_{\sigma}\) with \(\sigma =\pm 1\) 
corresponds to the two directions that one can 
pass through a given edge: by convention \(\me_+\) 
refers to the edge \(\me\) with the direction in 
which the coordinate \(x_e\) is increasing and
\(\me_-\) to the same edge in the 
opposite direction of decreasing coordinate \(x_\me\).
We extend the notion of origin and terminus to 
directed edges such that
\(o(\me)\equiv o(\me_+)\equiv t(\me_-)\) and
\(t(\me)\equiv t(\me_+)\equiv o(\me_-)\).
In total, there are \(2 |\Eset|\) 
plane wave amplitudes on directed edges.
Vertex matching conditions imply linear relations between
these amplitudes. 
In physics it is standard 
to use a scattering 
description of such relations.
At a vertex \(\mv\) of 
degree \(d_\mv\) this leads 
to the definition of the vertex scattering matrix
\begin{subequations}
\begin{equation}
    \mathsf{S}_{\mv}(k)=-\mathsf{P}_{\mv} +
    \mathsf{Q}_{\mv}
    \frac{ k+i \mathsf{L}_{\mv} }{ k -i \mathsf{L}_{\mv} }
    \mathsf{Q}_\mv 
\end{equation}
which relates outgoing plane wave amplitudes 
to incoming plane wave amplitudes at a given energy \(E=k^2\).
\begin{remark}
    We identify \(z \equiv z \mathsf{id}\) for any
    complex number \(z\) in matrix 
    equations -- as is standard (minor abuse of) notation in theoretical physics.
    Moreover, if two matrices obey
    \(\mathsf{A}^{-1} \mathsf{B} = \mathsf{B}\mathsf{A}^{-1}\)
    we write \(\frac{\mathsf{B}}{\mathsf{A}}\) without ambiguity.
\end{remark}
Combining all vertex scattering into a single block diagonal matrix 
gives the scattering matrix
\begin{equation}
\begin{split}
    \mathsf{S}(k)=&-\mathsf{P} +\mathsf{Q}
     \frac{ k+i \mathsf{L} }{ k -i \mathsf{L}}
    \mathsf{Q}\\
    =&
    -\mathsf{id} + 2 k\, \mathsf{Q}
    \left(k-i\mathsf{L} \right)^{-1} \mathsf{Q}
    =-\mathsf{id} + 2 k\, \mathsf{Q}\, \mathsf{W}
    \,
    \left(k-i\mathsf{\Lambda}\right)^{-1}\, 
    \mathsf{W}^\dagger \, \mathsf{Q}
    \end{split}
\end{equation}
\end{subequations}
of the graph.
While the physical construction of \(\mathsf{S}(k)\)
was originally devised for real positive
wave numbers \(k>0\) and corresponding positive
energies \(E=k^2\) one may extend 
the definition into the complex plane.
This has been developed 
by Bolte and Endres\cite{Bolte_tf} where 
the following properties have been stated -- 
the proofs
are elementary.
First, \(\mathsf{S}(k)\) is a meromorphic
matrix valued function
with the complex domain
\(k \in D_{\mathsf{L}} \equiv \mathbb{C} \setminus 
\{i\lambda: \lambda \in  
\boldsymbol{\sigma}_{\mathrm{nz}}
\left(\mathsf{L}\right)\}\).
Note that we only needed to exclude
\(k = i \lambda\) where \(\lambda \in 
\boldsymbol{\sigma}_{\mathrm{nz}}(\mathsf{L})\)
where \(\mathsf{S}(k)\) has poles and
\(\mathsf{S}(k)\) has no poles on the real axis.
If both \(k \in D_{\mathsf{L}}\)
and also \(-k \in D_\mathsf{L}\) then
the definition implies
\(\mathsf{S}(-k)\mathsf{S}(k)=\mathsf{id} \).
For real wave numbers \(k\) the scattering 
matrices are unitary
\(\mathsf{S}(k)^\dagger = \mathsf{S}(k)^{-1}=
\mathsf{S}(-k)\)
(and \(\mathsf{S}_{\mv}(k)^\dagger 
=\mathsf{S}_{\mv}(k)^{-1}\) at each vertex).
For purely imaginary \( k=i \kappa \in
D_{\mathsf{L}}\) with \(\kappa \in \mathbb{R}\)
the scattering matrix is hermitian 
\(\mathsf{S}(k)^\dagger = \mathsf{S}(k)\).
Finally, the 
derivative of the scattering matrix 
satisfies
\begin{equation}
    \frac{d}{dk} \mathsf{S}(k)=
    \frac{1}{2k}\left(\mathsf{id} - \mathsf{S}(k)^2 \right)
    \label{derivative_of_S}
\end{equation}
for \(k\in D_{\mathsf{L}}\). 

By construction the graph scattering matrix 
\(\mathsf{S}(k)\) is a 
block-diagonal matrix where the blocks are the 
vertex scattering matrices \(\mathsf{S}_\mv(k)\) according to 
a given 
(fixed, but essentially arbitrary) enumeration of the vertices.
Altogether, it is a square matrix of size 
\(2|\Eset| \times 2 |\Eset|\). Each edge appears twice, once for 
each adjacent vertex -- or, equivalently, once for each direction on
each edge. It is useful to consider scattering at a vertex as 
a mapping of amplitudes on directed edges. Introducing the 
transposition matrix 
\(\mathsf{\Pi}\) with elements
\begin{equation}
    \mathsf{\Pi}_{\me'_{\sigma'} \me_\sigma}
    = \delta_{\me' \me} \delta_{\sigma' -\sigma}
\end{equation}
where \(\me'_{\sigma'}\) and  
\(\me_\sigma\) are directed edges
(\(\me', \me \in \Eset\) 
and \(\sigma',\sigma\in \{+,-\}\)), 
the product \(\mathsf{\Pi}\mathsf{S}(k)\)
can be considered as a map on directed edges.
Plane wave amplitudes acquire phase factors along an edge. These
phase factors can be described by the transport matrix
\begin{equation}
\mathsf{T}(k)= e^{i k \boldsymbol\ell}
\quad
\text{where} \quad
\boldsymbol{\ell}_{\me'_{\sigma'} \me_\sigma}= 
\delta_{\me' \me} \delta_{\sigma' \sigma} \ell_\me
\end{equation} 
is the diagonal matrix of edge lengths (which are the same 
for each direction). Note that 
\(\mathsf{\Pi} \mathsf{T}(k)= \mathsf{T}(k) \mathsf{\Pi}\)
and \(\mathsf{T}(k_1)\mathsf{T}(k_2) =\mathsf{T}(k_1+k_2)\).

The \emph{quantum map} of a graph is defined as
\begin{equation}
    \mathsf{U}(k)= \mathsf{T}(k/2)\, 
    \mathsf{\Pi}\,
    \mathsf{S}(k)\, 
    \mathsf{T}(k/2)
    = \mathsf{\Pi}\,
    \mathsf{T}(k/2)\, 
    \mathsf{S}(k)\, \mathsf{T}(k/2)
    \label{KS_quantum_map}
\end{equation}
for \(k \in D_\mathsf{L}\)
where we have again extended
the definition to the complex plane
following Bolte and Endres\cite{Bolte_tf}.
The following properties are immediate consequences 
of the analogous properties of the scattering matrix
\(\mathsf{S}(k)\).
If both \(k \in D_\mathsf{L}\)
and \(- k \in D_\mathsf{L}\)
then \(\mathsf{U}(-k)\, \mathsf{\Pi}\,
\mathsf{U}(k)= \mathsf{\Pi}
\) or 
\(\mathsf{U}(k)^{-1}= \mathsf{\Pi} \, 
\mathsf{U}(-k)\, \mathsf{\Pi}\).
The quantum map is unitary 
\(\mathsf{U}(k)^\dagger \mathsf{U}(k) 
= \mathsf{id}\) for real \(k \in \mathbb{R}\)
and for imaginary
\( k=i \kappa \in
D_{\mathsf{L}}\) with \(\kappa \in \mathbb{R}\)
one has
\(\mathsf{U}(k)^\dagger= 
\mathsf{\Pi}\, \mathsf{U}(k)\, \mathsf{\Pi}\)
(that is the Kottos--Smilansky quantum map is 
pseudo-hermitian on the imaginary axis).

Consistency of a 
plane wave solution \eqref{eq:plane_waves}
on the quantum graph at energy \(E=k^2\)
and 
with the vertex scattering conditions at the 
vertices then implies
the condition
\begin{equation}
    \mathbf{a}= 
    \mathsf{U}(k)\, \mathbf{a}
    \label{eq:quantum_map_condition}
\end{equation}
where \(\mathbf{a}\) is a column vector that collects all the 
plane wave amplitudes 
\(a_{\me_\pm}\) at the center of 
the edge \(\me\) as defined
in \eqref{eq:plane_waves}.
%The quantum map is unitary for real wave numbers.
The corresponding secular function 
\begin{equation}
    \xi(k;z) =
    \mathrm{det} \left(\mathsf{id} - 
    z\, \mathsf{U}(k)\right)
    \label{KS_secular_function}
\end{equation}
contains the complete information on the 
positive spectrum:
for \(k\in \mathbb{R}\setminus\{0\}\),  
\(E=k^2\) is
an energy eigenvalue of 
\(H\) if 
and only 
if \(\xi(k,1)=0\). 
It also contains partial information on the 
negative energy
spectrum and we will state the full theorem 
later in
Sec.~\ref{sec:known_results}.
Kottos and Smilansky observed this for 
what is now known as \(\delta\)-type conditions and 
used the analytic properties of \(\xi(k,z)\) to 
derive the
seminal Kottos--Smilansky trace formula that 
represents 
spectral functions as a sum over contributions from 
periodic orbits
on the graph and a Weyl term
(see Sec.~\ref{sec:known_results}).

\begin{remark}
    For \(\delta-type\)
    matching conditions 
    at a vertex \(\mv\)
    the vertex scattering matrix is given by
    \begin{equation}
        \mathsf{S}_\mv(k) =
        -\mathsf{id} 
        +\frac{2 k}{d_\mv(k-i \lambda_\mv)} \mathbf{1}\mathbf{1}^\dagger\ .
    \end{equation}
\end{remark}

\begin{remark}
    The matrix \(\mathsf{\Pi}\) 
    interchanges amplitudes for the two directions on an edge. In the 
    quantum graph literature on
    the scattering approach, often one either combines the product
    \(\mathsf{\Pi}\, \mathsf{S}(k)\)
    or the product \(\mathsf{T}(k)\, \mathsf{\Pi}\) in one matrix. 
    We find it 
    more useful to keep these apart.
    
    Moreover, we have used a 
    midpoint convention to define the 
    quantum map. Other conventions are 
    often used and the term
    quantum map may refer to
    \(\mathsf{T}(k)\, \mathsf{\Pi}\, \mathsf{S}(k)\)
    or \(\mathsf{S}(k) \, \mathsf{T}(k)
    \, \mathsf{\Pi}\)
    or other unitary matrices that are 
    related by unitary similarity 
    transformations. All these conventions 
    lead to the same secular 
    function \(\xi(k,z)\). 
\end{remark}

\subsection{A scattering approach for negative energies}
\label{sec:negative_energy_scattering_approach}

The main aim of this work is to extend the unitary 
scattering approach
of Kottos and Smilansky to negative energies and 
use it to
extend their trace formula for the spectral counting function.
At negative energies we write \(0>E= - \kappa^2\) with 
\(\kappa>0\). Note that the secular function \(\xi(k,z)\)
and all matrices that we have defined above are well defined at
\(k= i\kappa\) as long as \(\kappa\) is not in 
\(\boldsymbol{\sigma}_{\mathrm{nz}}(\mathsf{L})\).
In that way some spectral theory can 
be directly extended to negative
energies (we state some relevant known theorems in
Sec.~\ref{sec:known_results}).
What is lost however is a 
unitary quantum map, indeed
neither \(\mathsf{S}(i \kappa)\) nor 
\(\mathsf{T}(i\kappa )= e^{- \kappa 
\boldsymbol{\ell}}\) are unitary.
This directly inhibits the representation of 
spectral 
functions in terms of periodic orbits. 
The latter expansion follows from the formal 
expansion
\(\log \xi(k,z) = - 
\sum_{n=1}^\infty \frac{z^n}{n} \mathrm{tr}\ 
\mathsf{U}(k)^n\)
in the limit \(z \to 1\).
This can be regularized for real wave numbers (in more than one way).
For imaginary wave numbers, the spectral radius of 
\(\mathsf{U}(i\kappa)\) 
need not be smaller than one, so the 
same regularization does not provide a 
generally valid expansion at \(z=1\).

The physical reason why the scattering 
approach by Kottos 
and Smilansky does not lead to a unitary 
quantum map can be 
seen directly from the Ansatz for the wave 
function \eqref{eq:plane_waves} as a 
superposition of plane waves
 on which it 
is based. 
At negative energies 
\(E=-\kappa^2\) (\(k=i\kappa\) with 
\(\kappa>0\)) the plane waves are 
replaced by exponentials
\(e^{\pm ik x_{\me}} \mapsto e^{\mp \kappa x_{\me}}\)
that describe the decay of amplitudes in the two directions.
This has the obvious
implication that the 
transport matrix 
\(
\mathsf{T}(k=i \kappa) \equiv  e^{-\kappa 
\boldsymbol{\ell}}\) is
real symmetric (and thus hermitian). 
Moreover, the scattering matrix \(\mathsf{S}(k)\)
is also not unitary for a physical reason. 
The physical reason for unitary scattering at 
positive energies 
is related to probability conservation.
In detail, plane waves for a
real wave number \(k>0\)
carry a probability current 
\(\mathrm{Im}\ 
\left(e^{\pm i k x}\right)^* \frac{d}{dx}
e^{\pm i k x}= \pm k
\) so that the 
total probability current of the Ansatz
\eqref{eq:plane_waves} is
\( j_{\me} = \mathrm{Im}\ 
\psi_{\me}(x_\me)^* \frac{d}{d x_{\me}} \psi(x_\me)=
k \left(|a_{\me_+}|^2 - |a_{\me_-}|^2 
\right)
\).
Probability conservation at a vertex \(\mv\) 
requires that the sum of all incoming 
probability currents
be equal to the sum of outgoing currents 
\(\sum_{\me_\sigma: t(\me_\sigma)=\mv }
| a_{\me_\sigma}|^2 =
\sum_{\me_\sigma: o(\me_\sigma)=\mv }
| a_{\me_\sigma}|^2 
\).
This in turn requires a 
unitary vertex scattering matrix (in addition 
to unimodular transport coefficients).
At negative energies \(E=-\kappa^2\) the 
decaying solutions
\(e^{\mp \kappa x}\) do not carry any probability 
current 
and the superposition 
\eqref{eq:plane_waves} carries a current
\(j_{\me} = 2 \kappa \, \mathrm{Im}\ a_{\me_+}^* 
a_{\me_-}\).
Physically, the lack of unitarity is a direct 
consequence of 
writing the wave function in the basis 
\(e^{\pm \kappa x_\me}\).
By writing \eqref{eq:plane_waves} for \(k=i\kappa\) 
in the equivalent form
\begin{equation}
    \psi_\me(x_e)=
    b_{\me_+}
    \frac{e^{-\kappa(x_\me - \ell_\me/2)}
    +ie^{\kappa(x_\me - \ell_\me/2)}
    }{\sqrt{2}}
    +
    b_{\me_-}
    \frac{e^{\kappa(x_\me - \ell_\me/2)}
    +ie^{-\kappa(x_\me - \ell_\me/2)}}{\sqrt{2}}
    \label{neg_energy_wf_expansion}
\end{equation}
one finds a current
\begin{equation}
    j_{\me}
    = \kappa\left(|b_{\me_+}|^2 - |b_{\me_-}|^2 \right) 
\end{equation}
such that probability conservation requires a unitary scattering
description.
This is the physical motivation for the approach that 
we develop mathematically in the rest of this 
manuscript.

Let us now construct and define the central 
mathematical objects
that lead to a unitary scattering 
approach at negative energies.
We will state basic properties that directly 
follow from the definitions using elementary algebra
in this section and formulate our main results 
in theorems in Sec.~\ref{main_results}.
We start by writing the matching conditions at 
the vertices
in terms of the \(2 |\Eset|\)
coefficients \(b_{\me_\pm}\) in \eqref{neg_energy_wf_expansion}.
Introducing the corresponding column vector \(\mathbf{b}\)
one has
\begin{subequations}
    \begin{align*}
        \boldsymbol{\Psi}=&
        \frac{1}{\sqrt{2}}
        \left[
        \left(\mathsf{id}+ i \mathsf{T}_-(\kappa) \right)
        \mathsf{T}_-(-\kappa/2) \mathsf{\Pi} \mathbf{b}
        +i\left(\mathsf{id}- i \mathsf{T}_-(\kappa) \right)
        \mathsf{T}_-(-\kappa/2) \mathbf{b}
        \right]
        \\
        \boldsymbol{\Psi}'=&
        -\frac{\kappa}{\sqrt{2}}
        \left[
        \left(\mathsf{id}- i \mathsf{T}_-(\kappa) \right)
        \mathsf{T}_-(-\kappa/2) \mathsf{\Pi} \mathbf{b}
        +i \left(\mathsf{id}+ i \mathsf{T}_-(\kappa) \right)
        \mathsf{T}_-(-\kappa/2) \mathbf{b}\right]
    \\    
        \mathsf{T}_-(\kappa) =& \mathsf{T}(k=i\kappa)
    = e^{-\kappa \boldsymbol{\ell}},
    \end{align*}
\end{subequations}
and the matching conditions 
\eqref{eq:matching_global} (where we choose \(z=i\) for definiteness) 
may be written as
\begin{equation}
\begin{split}
    \left[
    \left(\mathsf{P} + i\mathsf{L}\right)
    \left(\mathsf{id}+ i \mathsf{T}_-(\kappa) \right)
    - i \kappa  \mathsf{Q}
        \left(\mathsf{id}- i \mathsf{T}_-(\kappa) \right)
    \right]
    \mathsf{T}_-(-\kappa/2)
    \mathsf{\Pi}
    \mathbf{b}\\
    =
    -i\left[
     \left(\mathsf{P} +  i\mathsf{L}\right)
      \left(\mathsf{id}- i \mathsf{T}_-(\kappa) \right)
      - i \kappa  \mathsf{Q}
      \left(\mathsf{id}+ i \mathsf{T}_-(\kappa) \right)
    \right] 
    \mathsf{T}_-(-\kappa/2)
    \mathbf{b}
    \end{split}
    \label{matching_conditions_b}
\end{equation}
For convenience, let us also define
\begin{subequations}
\begin{align}
    \mathsf{S}_-(\kappa)=&
    \mathsf{S}(k=i\kappa)=
    -\mathsf{P} + \mathsf{Q}\,\frac{\kappa +\mathsf{L}}{
    \kappa -\mathsf{L}}\, \mathsf{Q}
    = - \mathsf{id} + 2\kappa\,  \mathsf{Q}\,
    \left(\kappa-\mathsf{L} \right)^{-1}
    \,\mathsf{Q} \\
    \mathsf{H}(\kappa)=
    &
    \mathsf{T}_-(\kappa/2)
    \,
    \mathsf{S}_-(\kappa)
    \,
    \mathsf{T}_-(\kappa/2)
\end{align}
\end{subequations}
It is easy to see that for real \(\kappa \in \mathbb{R}\setminus 
\boldsymbol{\sigma}_{\mathrm{nz}}(\mathsf{L})\)
one has \(\mathsf{S}_-(\kappa)=\mathsf{S}_-(\kappa)^\dagger\),
\(\mathsf{T}_-(\kappa)=\mathsf{T}_-(\kappa)^\dagger\),
and hence
\(\mathsf{H}(\kappa)=\mathsf{H}(\kappa)^\dagger\).
Our scattering approach is based on
the negative energy quantum map which we define as
\begin{subequations}
\begin{align}
    \mathsf{U}_-(\kappa) 
    =&
    -i \mathsf{\Pi}
    \mathsf{T}_-(\kappa/2)
     \left[
    \left(\mathsf{P} + i\mathsf{L}\right)
    \left(\mathsf{id}+ i \mathsf{T}_-(\kappa) \right)
    - i \kappa  \mathsf{Q}
        \left(\mathsf{id}- i \mathsf{T}_-(\kappa) \right)
    \right]^{-1}
    \times
    \nonumber\\
    &\times
    \left[
     \left(\mathsf{P} + i\mathsf{L}\right)
      \left(\mathsf{id}- i \mathsf{T}_-(\kappa) \right)
      - i \kappa  \mathsf{Q}
      \left(\mathsf{id}+ i \mathsf{T}_-(\kappa) \right)
    \right] 
    \mathsf{T}_-(-\kappa/2)
    \label{definition_unitary_map_main}
    \\
    =&
     - i \,
    \mathsf{\Pi}\,
    \frac{\mathsf{id}+i\, \mathsf{H}
    (\kappa)}{
    \mathsf{id}-i \, \mathsf{H}(\kappa)
    }
    \label{definition_unitary_map1}
    \\
    %
    %-i \mathsf{\Pi}
    %\mathsf{T}_-(-\kappa/2)
    %\left[
    %\left(\mathsf{id}- i \mathsf{T}_-
    %(\kappa)  \right)
    %\left(\mathsf{P}-\mathsf{L}\right)
    %+\kappa\left(\mathsf{id} +i 
    %\mathsf{T}_-(\kappa)\right)
    %\mathsf{Q}
    %\right] \times\\
    %&
    %\left[
    %\left(\mathsf{id}+ i \mathsf{T}_-
    %(\kappa)  \right)
    %\left(\mathsf{P}-\mathsf{L}\right)
    %+\kappa\left(\mathsf{id} -i %\mathsf{T}_-(\kappa)\right)
    %\mathsf{Q}
    %\right]^{-1} 
    %\mathsf{T}(\kappa/2)\\
    % =&
    % -i \mathsf{\Pi}
    %\left[\mathsf{T}_-(-\kappa/2)
    %- i 
    %\mathsf{T}_-(\kappa/2)  \right]
    %\left[\mathsf{P} 
    %+i \mathsf{L}
    %-i \kappa  
    %\frac{\mathsf{id}+i
    %\mathsf{T}(\kappa) }{
    %\mathsf{id}- i \mathsf{T}(\kappa)}
    %\mathsf{Q}
    %\right]
    %\left[\mathsf{P} -%\mathsf{Q}\right]
    %\\
    %&
    %\left[\mathsf{P}
    %-i
    %\mathsf{L}
    %+i \kappa  
    %\frac{\mathsf{id}-i
    %\mathsf{T}(\kappa) }{
    %\mathsf{id}+ i \mathsf{T}(\kappa)}
    %\mathsf{Q}
    %\right]^{-1}
    %\left[\mathsf{T}_-(-\kappa/2)
    %+ i \mathsf{T}_-(\kappa/2)  
    %\right]^{-1}\\
    =&
    -i \, \mathsf{\Pi} \,
    \mathsf{T}_-(-\kappa/2) \, 
    \left[
    \left(
    \mathsf{id}
    - i \,
    \mathsf{T}_-(\kappa)
    \right)
    \left(\mathsf{P} 
    +i\,  \mathsf{L}\right)
    -i\,  \kappa \,  
    \left(\mathsf{id}+i \,
    \mathsf{T}_-(\kappa) 
    \right)
    \mathsf{Q}
    \right] \times
    %\left[\mathsf{P} -
    %\mathsf{Q}\right]
    \nonumber
    \\
    &
    \quad \times\left[
     \left(
    \mathsf{id}
    + i \,
    \mathsf{T}_-(\kappa)
    \right)
    \left(\mathsf{P}
    +i\,
    \mathsf{L}\right)
    -i\, \kappa  
     \left(
    \mathsf{id}
    - i 
    \mathsf{T}_-(\kappa)
    \right)
    \mathsf{Q}
    \right]^{-1}\,
    \mathsf{T}_-(\kappa/2) 
    \label{definition_unitary_map2}
    \end{align}
\end{subequations}
where the first expression defines the map for real 
\(\kappa\) and the 
identity of the other two
expressions follows from a few lines 
of elementary algebra.
The inverse in the defining expression 
exists for all real \(\kappa \neq 0\). 
This can easily be checked using the 
spectral decomposition
of the matrices \(\mathsf{P}\),
\(\mathsf{Q}\) and \(\mathsf{L}\) (which have
a common basis of eigenvectors) and the fact that 
\(\mathsf{T}_-(\kappa)\) is a 
strictly positive matrix.
Formally the inverse may 
not exist at \(\kappa=0\) 
(if \(\mathsf{L}\) has vanishing eigenvalues
with eigenvectors in the subspace spanned by \(\mathsf{Q}\))
but the corresponding pole in the full expression 
is removable.
Note that the second expression
\eqref{definition_unitary_map1}
assumes that \(\kappa\neq 0\)
is not an eigenvalue of \(\mathsf{L}\)
where \(\mathsf{H}(\kappa)\) has poles. 
More precisely, one needs to assume
\(\kappa \notin 
\boldsymbol{\sigma}_{\mathrm{nz}}
(\mathsf{L})\) (the expression is well defined for \(\kappa=0\)
whether or not \(\mathsf{L}\) has vanishing eigenvalues).
These poles do not occur in the defining expression or in 
the third expression
\eqref{definition_unitary_map2}. 
Altogether \(\mathsf{U}_-(\kappa)\)
is well defined for real
\(\kappa\in \mathbb{R}\) and 
unitary 
\(\mathsf{U}_-(\kappa)^\dagger 
\mathsf{U}_-(\kappa)= \mathsf{id}\).
The latter can be seen easily
using the second expression \eqref{definition_unitary_map1}
-- though the latter is not defined on the whole real axis 
unitarity also follows from the defining expression 
\eqref{definition_unitary_map_main} where this 
requires a few lines of basic matrix algebra.
Moreover, the definition implies that there exists
an open domain \(D_{-}\) 
containing the
real axis \(\mathbb{R} \subset
D_-
\) such that \(\mathsf{U}_-(\kappa)\)
is analytic for 
\(\kappa \in D_-\).
Note that this does not 
extend to the whole complex plane.
If \(i\kappa \in \mathbb{R}\) is 
real 
(\(\kappa\) is purely imaginary) 
then \(\mathsf{H}(\kappa)\) is unitary
(and block-diagonal).
In this case 
the expression 
\eqref{definition_unitary_map1} 
shows that \(\mathsf{U}_-(\kappa)\)
has poles on the imaginary axis
whenever \(H(\kappa)\) has an eigenvalue
\(-i\) (which happens on an 
infinite discrete set). 
Note also that
\(\mathsf{id}\pm i \mathsf{T}_-(\kappa)\)
is invertible for real values of \(\kappa\) but 
its inverse
fails to exist only for a discrete set of purely 
imaginary values of \(\kappa\) (outside of the domain
\(D_-\)).
For our 
present purpose the detailed analytical structure
of \(\mathsf{U}_-(\kappa)\) outside
\(D_-\) is not relevant 
and will not be discussed in more 
detail.

In analogy to the positive energy quantum map
\(\mathsf{U}(k)\) the negative 
energy quantum map 
\eqref{definition_unitary_map2} incorporates the
matching conditions and connectivity of the graph.
Note that the matching conditions for real 
\(\kappa \neq 0\) \eqref{matching_conditions_b}
are equivalent to
\begin{equation}
    \mathsf{U}_-(\kappa)\, 
    \mathbf{b} = \mathbf{b}\ .
    \label{quantummap_spectrum}
\end{equation}
It follows that
a negative energy \(E=- \kappa ^2 <0\) 
is an eigenvalue 
if and only if \(\mathsf{U}_-(\kappa)\)
has a unit eigenvalue, that is  
there exists a
nonzero complex vector \(\mathbf{b} 
\in \mathbb{C}^{2|\Eset|}\)
such that 
\eqref{quantummap_spectrum} is satisfied.
The corresponding eigenfunction is 
obtained from the eigenvector \(\mathbf{b}\)
and 
\eqref{neg_energy_wf_expansion}.
 
Note that the definition 
\eqref{definition_unitary_map1} is equivalent to
\begin{equation}
    \mathsf{U}_-(\kappa)
    =
    -i\, \mathsf{\Pi}\,
    \frac{\mathsf{id} + i \,\mathsf{\Pi}\, \mathsf{U}(k=i\kappa)}{
    \mathsf{id} - i \,\mathsf{\Pi} \, \mathsf{U}(k=i\kappa)
    }
\end{equation}
which relates the quantum maps for positive and negative energies.
This implies that the condition 
\eqref{eq:quantum_map_condition} is satisfied for
\(k=i\kappa \in 
D_{\mathsf{L}}
%\mathbb{C}\setminus 
%\boldsymbol{\sigma}_{\mathrm{nz}}(\mathsf{L})
\)
with amplitudes \(\mathbf{a}\neq \mathbf{0}\) if 
and only if \eqref{quantummap_spectrum}
holds 
with amplitudes 
\(\mathbf{b}= 
\left(\mathsf{id}- i \mathsf{\Pi}
\right)\mathbf{a}/\sqrt{2}
%\left(\mathsf{\Pi}+i\right)\mathbf{a}
\neq 
\mathbf{0}\).

Finally, we define the corresponding secular 
function
\begin{equation}
    \xi_-(\kappa,z)= \mathrm{det} 
    \left(\mathsf{id} - z \,
    \mathsf{U}_-(\kappa)\right)
\end{equation}
that forms the basis of the 
trace formula 
for negative energies that
we state and prove below. Note that 
for \(\kappa \in D_-\) and 
\( i \kappa \in D_{\mathsf{L}}\) one has
\begin{equation}
    \xi_-(\kappa,1)
    = \frac{\mathrm{det} \left(\mathsf{id} +
    i \mathsf{\Pi}\right)}{
    \mathrm{det}\left( 
    \mathsf{id}- i \mathsf{H}(\kappa)
    \right)
    } \xi(i\kappa, 1)
    \label{eq:secular_identity}
\end{equation}
which relates the two secular functions.
Note that
the left-hand side is well-defined for 
\(\kappa \in \boldsymbol{\sigma}_{nz}(\mathsf{L})\)
and the apparent poles on the right-hand side 
are removable and the identity 
\eqref{eq:secular_identity} 
extends analytically to all of
\(\kappa \in D_-\).

\section{Relevant known results on the spectrum of a 
quantum graph and 
the Kottos--Smilansky trace formula for positive energy}
\label{sec:known_results}

Let us summarize some results about the spectrum 
of quantum graphs that are relevant for the
present work. We formulate these results 
(sometimes merely
implications of more general theorems)
in the 
present setting. In some cases we were able 
to relax technical assumptions and related proofs 
are given in Sec.~\ref{proof_extensions}.

\subsection{Spectral bounds and the negative 
energy spectrum}

The energy spectrum of quantum graphs 
(Schr\"odinger Hamiltonians on 
metric graphs) is always bounded from below.
Bounds can be obtained using 
variational methods based on
\begin{subequations}
\begin{equation}
    E_{\mathrm{min}}
    = \mathrm{min} \left(
    \boldsymbol{\sigma}(H)\right)
    = \min_{\boldsymbol{\Psi} \in D(H): \boldsymbol{\Psi}\neq 
    0}
    \frac{\left\langle \boldsymbol{\Psi}, 
    H\boldsymbol\Psi\right\rangle}{
    \left\langle \boldsymbol{\Psi}, 
    \Psi
    \right\rangle
    } 
\end{equation}
where
\begin{align}
     \left\langle \boldsymbol{\Psi}, 
    \Psi
    \right\rangle=&
    \sum_{\me \in \Eset}
    \int_0^{\ell_\me} |\psi_\me(x_\me)|^2 dx_\me\\
    \left\langle \boldsymbol{\Psi}, H\boldsymbol\Psi\right\rangle
    =&-
    \sum_{\me \in \Eset}
    \int_0^{\ell_\me} \psi_\me(x_{\me})^*\psi''_\me(x_\me) dx_\me
    \nonumber\\
    =&
    \sum_{\me \in \Eset}
    \int_0^{\ell_\me} \left|
    \psi'_\me(x_\me)\right|^2 dx_\me
    -
    \sum_{\mv \in \Vset}
    \boldsymbol{\Psi}_\mv^\dagger\,
    \mathsf{L}_{\mv} \,
    \boldsymbol{\Psi}_\mv
\end{align}
\end{subequations}
If \(\boldsymbol{\sigma}_+(\mathsf{L})\) is empty
then the above immediately implies
that the spectrum is non-negative.
Kostrykin and Schrader 
have proven \cite{KS2006} a more general
lower bound that applies to arbitrary
matching conditions.
\begin{theorem}[Kostrykin, Schrader \cite{KS2006}]
\ \\
The spectrum \(\sigma(H)\) of a quantum graph 
with Schr\"odinger Hamiltonian \(H\) is 
bounded from below 
\begin{equation}
    E_{\mathrm{min}}\ge -s^2
\end{equation}
where \(s \in \mathbb{R}\)
is the unique non-negative solution of
\begin{equation}
    s \tanh \left(\frac{s\, 
    \ell_{\mathrm{min}}}{2}\right)=
    \lambda^+_\mathrm{max}
\end{equation}
with
\(\ell_{\mathrm{min}}=\mathrm{min}_{\me \in \Eset}
(\ell_\me)
\) and
\begin{equation}
    \lambda^{+}_{\mathrm{max}}=
    \mathrm{max} \left( 
    \boldsymbol{\sigma}_+(\mathsf{L})
    \cup \{0\}
    \right) \ .
\end{equation}
\end{theorem}
This theorem directly 
implies that the negative spectrum
\(\boldsymbol{\sigma}_-(H)=\emptyset \)
is empty
if \(\boldsymbol{\sigma}_+(\mathsf{L})
=\emptyset\)
is empty (as the latter implies
\(\lambda_{\mathrm{max}}^+=0\) and \(s=0\)).
In the same manuscript
they showed that the number of 
negative eigenvalues of the 
Schr\"odinger Hamiltonian \(H\) of a quantum graph
is bounded above by the number
of positive eigenvalues of \(\mathsf{L}\).
This was refined by
Behrndt and Luger \cite{behrndt:2010}.
\begin{theorem}[Behrndt and 
Luger\cite{behrndt:2010}]\ \\
    The total 
    number of negative 
    eigenvalues in \(\boldsymbol{\sigma}_-(H)\) is 
    equal to 
    the number of positive eigenvalues of 
    the square matrix 
    \(\mathsf{L}+ \mathsf{Q}\, \mathsf{M}\,
    \mathsf{Q} \)
    of dimension \(2|\Eset| \times
    2 |\Eset|\) where 
    \(\mathsf{M} = 
    \boldsymbol{\ell}^{-1}
    \left(\mathsf{\Pi} - 
    \mathsf{id} \right)
    \). 
\end{theorem}
The matrix \(\mathsf{M}\) contains additional 
information about the graph geometry
(graph connectivity and metric information) 
that is not present in \(\mathsf{L}\).
Note that \(\mathsf{L}\) 
only contains information about the degree of 
each vertex and the local matching conditions 
but no information on what vertices are connected by
any edge or the metric lengths of edges.
Note that sending all edge lengths to infinity
this  gives the number of 
positive eigenvalues of 
\(\mathsf{L}\). This is an 
indication that the corresponding eigenstates 
become localized at the vertices with exponential 
decay from the vertex along its outgoing star 
of adjacent edges. 
\begin{remark}
    The result above by Behrndt and Luger extends naturally to (non-compact) `open' 
    or `scattering' 
    quantum graphs with a finite number of edges.
    In this case some edges are `leads' of infinite length attached to a single vertex represented as the halfline \(\mathbb{R}^+=(0,\infty)\).
\end{remark}

\subsection{The 
Kottos--Smilansky quantum map 
and the corresponding secular function}

Before we discuss the scattering approach 
at negative energies, let us summarize the 
corresponding results based on the
Kottos--Smilansky
quantum map \(\mathsf{U}(k)\) 
defined in \eqref{KS_quantum_map}
(which is unitary at positive energies \(E=k^2>0\))
and the corresponding 
secular functions
\(\xi(k,z)\) defined in \eqref{KS_secular_function}.

\begin{theorem}[Kostrykin, 
Schrader \cite{KS2006}]
\label{thmk}\ \\
Let \(k \in D_\mathsf{L}\)
and \(k\neq 0\). Then 
\( E =k^2 \in \boldsymbol{\sigma}(H)\)
is an eigenvalue of 
the Schr\"odinger Hamiltonian \(H\) with 
multiplicity \(m\)
if and only if one is an eigenvalue of 
\(\mathsf{U}(k)\)
with geometric multiplicity \(m\). 
\end{theorem}
Note that the eigenvalues \(E=k^2\) 
are real because the Schr\"odinger Hamiltonian \(H\)
is self-adjoint.
This implies that only wave numbers 
\(k \in \mathbb{R}\) 
or \(k=i \kappa ,\ \kappa >0\)
need to be considered.
The above theorem shows
that the quantum map \(\mathsf{U}(k)\) 
is essential to detect the eigenvalues and 
their multiplicities. 
However, the map is not defined  
for  \(-i k \in  \boldsymbol{\sigma}_{\mathrm{nz}} (L) \), 
where the quantum map has poles. 
Some eigenvalues of \(H\) in this set
may be detected if \(-k\) is not also in the set,
but in general, these 
cannot be inferred directly from
\(\mathsf{U}(k)\). 

\begin{theorem}[Kostrykin,
Schrader\cite{KS2006}]
\label{thm1}\ \\
Let 
\(k \in  D_\mathsf{L}\) with \(k \neq 0\).
%and \( \mathrm{Im}\ k \geq 0\). 
Then, \(E=k^2\in \boldsymbol{\sigma}(H)\)
is an eigenvalue of \(H\) 
if and only if $\xi(k,1)=0$.      
\end{theorem}

This theorem allows to detect all eigenvalues 
\(E=k^2 \in \boldsymbol{\sigma}(H)\)
with the exceptions \(k=0\) and the exception of \(k=i \kappa\) 
with \( \kappa \in \sigma (L) \) 
where \( \xi(k,z)\)
has poles. \\
For \(k=0\), 
Bolte and Endres have 
shown\cite{Bolte_tf} that
\(0 \in \boldsymbol{\sigma}(H)\) is an eigenvalue of
the Schr\"odinger Hamiltonian \(H\)
with multiplicity \(m\) if and only if 
one is an eigenvalue of the matrix 
\(\mathsf{S}(k=1) \mathsf{C}( \boldsymbol{\ell})\) 
with the same multiplicity \(m\)
where
\(
    \mathsf{C}( \boldsymbol{\ell}):=
    \frac{\boldsymbol{\ell}}{2 i +  \boldsymbol{\ell}}+ \mathsf{\Pi}
     \frac{2i}{2 i +  \boldsymbol{\ell}}\ .
\)

For negative eigenvalues, general
relations that apply to any \(k = i \kappa\)
with \(\kappa \in \mathbb{R}\)
have not been established yet. This is 
one of the aims of this manuscript.

While Theorem~\ref{thmk} covered multiplicities
of degenerate eigenvalues this is 
\emph{not covered}
in Theorem~\ref{thm1}.
For this reason, one has 
to establish a relation between
the order of the zero and the multiplicity of one 
as an eigenvalue of \(\mathsf{U}(k)\). 
This relation has been 
established for the positive spectrum
by Bolte and Endres \cite{Bolte_tf} 
with additional assumptions which we were able to relax.

\begin{theorem}[Bolte, Endres \cite{Bolte_tf} with relaxed assumptions]\label{thmpos}\ \\
    The multiplicity of a positive eigenvalue $E=k^2 >0$ of 
    the Schr\"odinger Hamiltonian \(H\) is equal to the 
    multiplicity of \(k\) (and \(-k\)) 
    as a zero of the secular function \(\xi(k,1)\). 
\end{theorem}

\begin{remark}
    If \(\boldsymbol{\sigma}_+(\mathsf{L})\) 
    is not empty then 
    the proof of Theorem~\ref{thmpos}
    by Bolte and Endres is only valid under
    some geometric constraints: the theorem
    requires \(\ell_{\mathrm{min}} 
    \lambda^+_{\mathrm{min}} > 2\)
    with the minimum edge length 
    \(\ell_{\mathrm{min}}=\min_{\me \in \Eset} 
    (\ell_\me)\)
    and the smallest positive 
    eigenvalue 
    \(\lambda^+_{\mathrm{min}}=\min ( 
    \boldsymbol{\sigma}_+(\mathsf{L}))\).
    There are no such restrictions if 
    \(\boldsymbol{\sigma}_+(\mathsf{L})\)
    is empty.
    We were able to relax the 
    technical assumptions.
    The generalized proof is described below in
    Section~\ref{proof_extensions}.
\end{remark}

\subsection{The Kottos--Smilansky trace formula 
for the spectral counting function}
\label{sec:KS-traceformula}

Heuristically (based on the observation that 
the
eigenvalues of the Laplacian on an interval 
of length \(\ell\) with
Neumann boundary conditions is 
given by \(E_n = k_n^2\) with
\(k_n= \pi n/\ell\) for \(n=0,1,\dots\))
one expects that the number of energy eigenvalues
smaller than \(E=k^2>0\) in a quantum graph 
of total length
\begin{equation}
    \mathcal{L}= \sum_{\me \in \Eset}
    \ell_\me
\end{equation}
is \(\sim k \mathcal{L}/\pi\) asymptotically 
as \(k\to \infty\).
The trace formulas by Roth  or Kottos--Smilansky allow for a rigorous proof of 
that expectation and give a much more detailed
account of spectral counting.
Let us here summarize the rigorous 
approach
to the 
Kottos--Smilansky \cite{kottos:1997,kottos:1998} 
trace formula for the spectral 
counting function 
for positive energies.
Kottos and Smilansky derived the trace formula
for \(\delta\)-type matching conditions.
We will base our exposition on the 
work by Bolte and Endres \cite{Bolte_tf} 
who rigorously derived a
more general trace formula that applies to 
self-adjoint 
free Schr\"odinger Hamiltonians on a 
quantum graph and more 
general spectral functions. We will not 
present their results
in full generality but focus on the 
application to spectral counting.
The relaxed technical assumptions in 
Theorem \ref{thmpos} allow us to 
reformulate some of the main 
results with the same relaxation
(though some care has to be taken).
Let us start with stating the functional 
equation that is the basis
for the trace formula
\begin{proposition}
    For \(k \in \mathrm{R}\) and 
    \(z \in \mathbb{C}\setminus\{0\}\) the secular function
    obeys the functional equation
    \begin{equation}
        \xi(k,z)^*=
        \xi(k, 1/z^*)  \det\left( z^* 
        \mathsf{U}(k)^\dagger\right).
        \label{eq:functional_equation_pos}
    \end{equation}
    Moreover, the function
    \begin{equation}
        Z(k)= i^{|\Eset|}
        e^{-i k \mathcal {L}}
        \det\left(-i\mathsf{P} +
        \mathsf{Q}\left(k-i\mathsf{L} 
        \right) \right)
        \xi(k,1)
        \label{eq:real_sec_function_pos}
    \end{equation}
    is real and free of poles if \(k\) 
    is real and is a secular function for the 
    positive spectrum:  for \(k \neq 0 \) one 
    has  \(Z(k)=0\) if and 
    only if
    \(\xi(k,1)=0\) (with the same 
    multiplicities).
\end{proposition}
\begin{remark}
    The functional equation 
    \eqref{eq:functional_equation_pos}
    follows from the unitarity of 
    the quantum map \(\mathsf{U}(k)\).
    It immediately implies 
    the reality of \(Z(k)\)
    as a short calculation shows
    \begin{equation}
        \left[ i^{|\Eset|}
        e^{-i k \mathcal{L}}
        \det\left(-i\mathsf{P} +
        \mathsf{Q}\left(k-i\mathsf{L} 
        \right) \right)\right]^*
        \det\left( \mathsf{U}(k)^\dagger\right)
        =i^{|\Eset|}
        e^{-i k \mathcal {L}}
        \det\left(-i\mathsf{P} +
        \mathsf{Q}\left(k-i\mathsf{L} 
        \right) \right)\ .
    \end{equation}
    Finally, the 
    additional \(k\)-dependent factors 
    \( 
    e^{-i k \mathcal {L}}
            \det\left(-i\mathsf{P} +
        \mathsf{Q}\left(k-i\mathsf{L} 
        \right) \right)\)
        are never zero for real \(k\neq 0\).
\end{remark}

The positive spectrum
\(\boldsymbol{\sigma}_+(H)= \{E 
\in \boldsymbol{\sigma}(H): E>0\} \)
can be written as a 
non-decreasing sequence
\(\boldsymbol{\sigma}_+(H)= 
\{ E_n\}_{n=1}^\infty \)
with \( E_{n+1}\ge E_n\)
(where every degenerate eigenvalue 
appears multiple times according to 
their multiplicities).
We define the spectral counting 
function in the positive spectrum for 
\(k>0\) 
and \(k^2 \notin \boldsymbol{\sigma}_+(H)\)
as
\(N_+(k)=n
\) where \(n\) is the (unique) integer 
such that \(k_n < k < k_{n+1}\)
(and \(N_+(k)=0\) for \(k<k_1\)).
Using Theorem~\ref{thmpos} the counting 
function is equal to the number of zeros in 
\(\xi(k,1)\) or \(Z(k)\).
Using the argument principle this directly 
leads to the following lemma, where
we use the convention
\(\lim_{\epsilon \to 0^+} f(\epsilon)\)
for the limit from above and we define
\(\log(\xi(k,z))= \sum_{n=1}^{2 |\Eset|} 
\log(1-z e^{i \theta_n(k)})\)
in terms of the eigenvalues \(e^{i \theta_(k)}\)
of the quantum map \(\mathsf{U}(k)\) and 
each individual logarithm having its 
branch cut on the negative real axis.
\begin{lemma}
Let \(k>0\) such that 
\(k^2 \notin \boldsymbol{\sigma}_+(H) \).
Then 
spectral counting function obeys the 
following identities
\begin{subequations}
\begin{align}
    N_+(k)
    = & - \frac{1}{\pi}
    \lim_{\delta \to 0^+} 
    \lim_{\epsilon\to 0^+} \mathrm{Im}
    \int_\delta^k 
    \frac{Z'(u+i \epsilon)}{Z(u+i\epsilon)} du
    \label{eq:arg_princ_pos}
    \\
    = &\frac{\mathcal{L} k}{\pi} 
    -\frac{1}{\pi} \sum_{\lambda \in 
    \boldsymbol{\sigma}_{\mathrm{nz}}  }
    \arctan\left(\frac{k}{\lambda}\right)
    %
    %\mathrm{Im} 
    %\log\left(1+ i\frac{k}{\lambda}\right)
    +\nonumber\\
    &+\frac{1}{\pi} \lim_{\delta \to 0^+}
    \lim_{\epsilon \to 0^+}
    \mathrm{Im}\, 
    \log \xi(\delta+i \epsilon,1)
    -
    \frac{1}{\pi} 
    \lim_{\epsilon \to 0^+}
    \mathrm{Im}\, 
    \log \xi(k +i \epsilon,1)
    \label{eq:nk_pos1} \\
    = &\frac{\mathcal{L} k}{\pi} 
    -\frac{1}{\pi} \sum_{\lambda \in 
    \boldsymbol{\sigma}_{\mathrm{nz}}  }
    \arctan\left(\frac{k}{\lambda}\right)
    %    \mathrm{Im} 
    %\log\left(1+ i\frac{k}{\lambda}\right)
    +\nonumber\\
    &+\frac{1}{\pi} \lim_{\delta \to 0^+}
    \lim_{\epsilon \to 0^+}
    \mathrm{Im}\, 
    \log \xi(\delta,e^{-\epsilon})
    -
    \frac{1}{\pi} 
    \lim_{\epsilon \to 0^+}
    \mathrm{Im}\, 
    \log \xi(k,e^{-\epsilon}), 
    \label{eq:nk_pos2}
\end{align}
\end{subequations}
where sums over \(\lambda \in 
    \boldsymbol{\sigma}_{\mathrm{nz}} \)
    include multiplicities (each term 
    should be added multiple times according to 
    multiplicity of the eigenvalue).
\end{lemma}
\begin{remark}
    The order of the limits \(\epsilon \to 0^+\)
    and
    \(\delta \to 0^+\) cannot in general be
    interchanged.
    The expressions on the right-hand side 
    are well-defined 
    when \(k^2 \in \boldsymbol{\sigma}(H)\)
    -- one may extend the definition of the spectral counting
    function such that it is defined by the right-hand side
    on the spectrum. This convention will be adopted below in 
    the trace formula.
    Bolte and Endres \cite{Bolte_tf} state 
    analogous identities with 
    additional (restrictive)
    technical assumptions on the geometry of
    the graph. 
    The relaxation 
    of these assumptions in Theorem~\ref{thmpos}
    allows us to state this without any 
    geometric restrictions on the quantum graph.
    The first line 
    \eqref{eq:arg_princ_pos}
    is a direct application of the 
    argument principle. The next line 
    performs the integral
    term by term. Note that none of 
    the logarithms crosses a branch cut 
    as \(\mathrm{Re} (1 - e^{i 
    \theta_n(k+i\epsilon)}) >0\)
    for any real \(k\) and sufficiently small 
    \(\epsilon\) (if \(k^2\) 
    is not in the spectrum
    we can just take \(\epsilon =0\) and for 
    \(k^2\) in the spectrum this is 
    implied by our proof of Theorem~\ref{thmpos}).
    The last line \eqref{eq:nk_pos2}
    replaces the limit \(\epsilon \to 0^+\)
    by an equivalent limit. The latter is 
    relevant for expanding 
    \(\log \xi(k,e^{-\epsilon})\).
\end{remark}

\begin{theorem}[Kottos--Smilansky trace 
formula \cite{kottos:1997,kottos:1998}; this version 
is implied by  
Bolte, Endres \cite{Bolte_tf} and our extension 
of Theorem~\ref{thmpos}]\ \\
    The spectral counting function can be expressed 
    as the trace formula
    \begin{subequations}
    \begin{align}
    N_+(k)=& N_+^{\mathrm{Weyl}}(k) 
    + N_+^{\mathrm{osc}}(k)\\
    N_+^{\mathrm{Weyl}}(k)=&
    \frac{\mathcal{L} k}{\pi} 
    -\frac{1}{\pi} \sum_{\lambda \in 
    \boldsymbol{\sigma}_{\mathrm{nz}}  }
    \arctan\left(\frac{k}{\lambda} \right)
    %
    %\mathrm{Im} 
    %\log\left(1+ i\frac{k}{\lambda}\right)
    +N_{+,0}\\
    N_{+,0}=&\frac{1}{\pi} \lim_{\delta \to 0^+}
    \lim_{\epsilon \to 0^+}
    \mathrm{Im}\, 
    \log \xi(\delta,e^{-\epsilon})\\
    N_+^{\mathrm{osc}}(k)=&
    \frac{1}{\pi} 
    \lim_{\epsilon\to 0^+}\sum_{n=1}^\infty
    \frac{e^{-\epsilon n}}{n} \mathrm{Im}\ \mathrm{tr} 
    \left(\mathsf{U}(k)^n \right) .
    \end{align}
    \end{subequations}
    %where \(
    %N_0=\frac{1}{\pi} \lim_{\delta \to 0^+}
    %\lim_{\epsilon \to 0^+}
    %\mathrm{Im}\, 
    %\log \xi(\delta,e^{-\epsilon})\).
\end{theorem}
\begin{remark}
    The damping factors \(e^{-n \epsilon}\) 
    ensure absolute convergence 
    for any \(\epsilon >0\). 
    This can be achieved alternatively
    by choosing \(k \mapsto k+ i \epsilon\) but that does 
    require the additional geometric 
    assumptions\cite{Bolte_tf} that 
    we could
    surpass in Theorem~\ref{thmpos}. The proof  
    worked by focussing on values \(k\) such 
    that \(k^2\)
    is inside the spectrum -- however here one needs
    to consider \(\xi(k+i\epsilon,1)\) for 
    general \(k>0\) and we were not able to improve
    the bounds that Bolte and Endres gave for the derivatives
    of eigenphases of the spectral map.
    Shifting the regularization 
    \(\xi(k+i\epsilon,1) \mapsto \xi(k, e^{-\epsilon})\)
    the expansion into traces works without 
    geometric restrictions.
\end{remark}
\begin{remark}
    The analogy to the Gutzwiller trace formula
    becomes apparent when 
    each trace \(\mathrm{tr} 
    \left(\mathsf{U}(k)^n\right)\)
    is further expanded in terms of periodic orbits 
    of length \(n\).
    For this, let us define a trajectory 
    \(\tau={( \me_{n, \sigma_n}, 
    \dots \me_{1, \sigma_1})}\) 
    of length \(n\)
    on the graph as a sequence of \(n\) connected
    directed edges (such that \(
    o(\me_{j, \sigma_{j}})=t(\me_{j-1, \sigma_{j-1}})\)
    for \(j=2,3 \dots, n\)).
    A periodic orbit
    \(p = \overline{( \me_{n, \sigma_n}, 
    \dots \me_{1, \sigma_1})}\)
    is an equivalence class of closed 
    trajectories 
    (where \(t(\me_{n,\sigma_n})=o(\me_{1,\sigma_1})\))
    where cyclic permutations (different starting points)
    are equivalent.
    A periodic orbit is primitive if it is not the repetition 
    of a shorter periodic orbit. 
    Any periodic orbit \(p\) 
    is the \(r_p\)-th repetition
    of a primitive orbit of length 
    \(n_{\mathrm{prim}}\)
    and its length obeys
    \(n=r_p n_{\mathrm{prim}}\).
    The quantum amplitude of a periodic orbit \(p\)
    is defined as
    \( A_p = \prod_{j=1}^n 
    \mathsf{U}(k)_{\me_{j+1, \sigma_{j+1}} \me_{j, 
    \sigma_j}}\) (where \(\me_{j+n, \sigma_{j+n}}\equiv
    \me_{j, \sigma_{j}}
    \)).
    One may then write
    \begin{equation}
         \frac{1}{n}\mathrm{tr} 
    \left(\mathsf{U}(k)^n\right)= 
    \sum_{p} \frac{1}{r_p} A_p
    \end{equation}
    where the sum is over all periodic orbits of length \(n\).
\end{remark}

\section{The negative spectrum of quantum graphs and 
a corresponding trace formula: main results}
\label{main_results}

In Section~\ref{sec:negative_energy_scattering_approach}
we have constructed a scattering approach
for negative energies \(E=-\kappa^2<0\)
based on the negative energy quantum map
\(\mathsf{U}_-(\kappa)\). 
There we have stated some properties that follow immediately
from the definitions. Let us summarize these properties in the
following proposition.

\begin{proposition}
If \(\kappa \in \mathbb{R}\), then 
\(\mathsf{U}_-(\kappa)\) 
is unitary. 
Moreover, 
there is an open domain \(D_-\subset \mathbb{C}\)
that includes the real axis 
such that \(\mathsf{U}_-(\kappa)\) is analytic for
\(\kappa \in D_-\).  
\end{proposition}
\begin{remark}
One may use the 
Kottos--Smilansky quantum map 
\(\mathsf{U}(k)\) also to describe the
negative energy spectrum 
by evaluating it at \(k=i\kappa\)
with \(\kappa \in \mathbb{R}\).
There are however two main 
advantages for the quantum map
\(\mathsf{U}_-(\kappa)\)
that we have defined.
First \(\mathsf{U}_-(\kappa)\)
is defined for all real values 
\(\kappa \in \mathbb{R}\) including
\(\kappa \in 
\boldsymbol{\sigma}_{\mathrm{nz}}(\mathsf{L})\)
where \(\mathsf{U}(i \kappa)\) has poles.
Second, 
\(\mathsf{U}_-(\kappa)\) is unitary 
for real \(\kappa\) while
\(\mathsf{U}(i \kappa)\) is pseudo-Hermitian.
Removing the poles allows us to describe the 
full negative spectrum and unitarity will allow
us to expand the secular 
function in a trace formula.
\end{remark}

\subsection{The negative energy quantum map and 
the corresponding secular function}

By construction there is a 
one-to-one correspondence between 
eigenstates of \(H\) at energy \(E=-\kappa^2<0\)
and a set of corresponding amplitudes that can 
be written as a \(2|\Eset|\)-dimensional vector 
\( \mathbf{b}\) that obeys 
\(\mathsf{U}_-(\kappa)\mathbf{b} = \mathbf{b}\).
As \(\mathsf{U}_-(\kappa)\) is also unitary 
the following theorem follows directly.
\begin{theorem}\label{thm6}
Let \(E=-\kappa^2 < 0\), then
\(E \in \boldsymbol{\sigma}_-(H)\)
if and only if \(\mathsf{U}_-(\kappa)\)
has an eigenvalue 1. 
Moreover, the multiplicity of 
the eigenvalue \(E=-\kappa^2 < 0\) 
coincides with the 
geometric multiplicity of one as an eigenvalue of 
\(\mathsf{U}_-(\kappa)\).
\end{theorem}
In analogy to the situation in the 
positive spectrum
we require a stronger statement 
to proceed towards
a trace formula based on the negative 
energy quantum map. This is 
expressed in the following theorem.
\begin{theorem}\label{thmneg}
Let \(E= -\kappa^2 <0\), then
\(E \in \boldsymbol{\sigma}_-(H)\)
is a negative eigenvalue of the quantum graph 
with Schr\"odinger Hamiltonian \(H\)
if and only if
\(\xi_-(\kappa,1)=0\).
Moreover, the multiplicity of the eigenvalue 
\(E=-\kappa^2\) 
coincides 
with the multiplicity of the corresponding
zero in the secular function 
\(\xi_-(\kappa,1)\). 
\end{theorem}
\begin{remark}
    Note that Theorem~\ref{thm6} implies 
    that 
    \(E=-\kappa^2 \in \boldsymbol{\sigma}_-(H)\)
    if and only if \(\xi_-(\kappa,1)=0\). 
    The equality of multiplicities is proven 
    below in Section~\ref{multiplicity_proof}.
\end{remark}

\subsection{The trace formula for 
counting negative energies}

Theorem \ref{thmneg} is the main ingredient to derive a trace formula
which now follows standard methods in complete analogy to the 
positive energy case as summarized in Section 
\ref{sec:KS-traceformula}. The functional equation is essentially
the same as in the positive energy case when written in terms
of the corresponding unitary maps. 
\begin{proposition}
    For \(0<\kappa \in \mathbb{R}\), and \(z \in \mathbb{C}\setminus\{0\}\) the
    secular function for negative energies obeys the identity
    \begin{equation}
        \xi_-(\kappa,z)^*= \xi_-(\kappa,1/z^*)\,
        \mathrm{det}(z^* \mathsf{U}_-(\kappa)^\dagger)
        =
        \xi_-(\kappa,1/z^*)\,  \left(z^*\right)^{2|\Eset|}
        \frac{\mathrm{det}
        \left(\mathsf{id} - i \mathsf{H}(\kappa) \right)}{
        \mathrm{det}
         \left(\mathsf{id} + i \mathsf{H}(\kappa) \right)
        }
        \ ,
    \end{equation}
    where the quotient of determinants is defined 
    for 
    \(\kappa \in 
    \boldsymbol{\sigma}_{\mathrm{nz}}(\mathsf{L})\)
    by analytic continuation.
    Moreover, let \(N_Q\) be the rank of 
    \(\mathsf{Q}\) then
    the function
    \begin{equation}
        Z_-(\kappa)= i^{N_Q}
        \mathrm{det}
        \left(\mathsf{id}+i \mathsf{T}_-(\kappa) 
        \right)
        \mathrm{det}\left(
        \mathsf{P}- i \frac{\mathsf{L}}{\kappa}+i 
        \frac{\mathsf{id} -i 
        \mathsf{T}_-(\kappa)}{\mathsf{id +
        i \mathsf{T}_-(\kappa)}} \mathsf{Q}
        \right)
        \xi_-(\kappa,1)    
        \label{eq:realsecular_neg}
    \end{equation}
    has the following properties:
    \begin{enumerate}
        \item if \(\kappa> 0\) is real, 
        then so is
        \(Z_-(\kappa) \in \mathbb{R}\);
        \item For \(0 < \kappa \in \mathbb{R}\) one has
        \(Z_-(\kappa)=0\) if and only 
        if \(\xi_-(\kappa,1)=0\) 
        (with the same multiplicities);
        \item 
        \(Z_-(\kappa)\) is analytic
        for \(\kappa \in D_Z\)
        (where \(D_Z\subset D_-\setminus\{0\}\) is an open set in the complex plane 
        that contains the positive real axis).
    \end{enumerate}
\end{proposition}
\begin{remark}
    Using the definition of the quantum map
    \eqref{definition_unitary_map1}
    the second equality for the functional equation
    follows from 
    \begin{equation}
        \mathrm{det}\ \mathsf{U}_-(\kappa) = \mathrm{det}(-i \mathsf{\Pi})
     \frac{\mathrm{det}
        \left(\mathsf{id} + i \mathsf{H}(\kappa) \right)}{
        \mathrm{det}
         \left(\mathsf{id} - i \mathsf{H}(\kappa) \right)
        }
    \end{equation}
    and \(\mathrm{det}(-i \mathsf{\Pi})=(-i)^{2 
    |\Eset|} (1)^{|\Eset|} (-1)^{|\Eset|}=1\). 
\end{remark}
\begin{remark}
    The functional equation suggests a different definition of the
    real secular function as
    \(Y(\kappa) =\xi_-(\kappa,1) \mathrm{det}
    \left( \mathsf{id} - i \mathsf{H}(\kappa) \right)\).
    While \(Y(\kappa)\) is also real for real \(\kappa\), it
    does contain poles on the real axis (\(\mathsf{H}(\kappa)\) has poles).
    Applying the argument principle will then 
    lead to formulas that count eigenvalues and
    poles with opposite signs. 
    Indeed, avoiding such poles is the 
    non-trivial
    part of this proposition.
    The secular function \(Z_-(\kappa)\)
    follows from 
    the expression 
    \eqref{definition_unitary_map2}
    for the quantum map that is free of poles
    for real \(\kappa\). This leads to
    \begin{subequations}
        \begin{align}
        \mathrm{det}\left( 
        \mathsf{U}_-(\kappa)\right)^\dagger
        =&
        \frac{
        \mathrm{det}\left( 
        \mathsf{id}+i \mathsf{T}_-(\kappa)
        \right)
        \mathrm{det}\left(
        \mathsf{P} 
        -i \mathsf{L} 
        + i \kappa 
        \frac{\mathsf{id} 
        -i \mathsf{T}_-(\kappa)}{\mathsf{id} +
        i\mathsf{T}_-(\kappa)}
        \mathsf{Q} 
        \right)}{
         \mathrm{det}\left( 
        \mathsf{id}-i \mathsf{T}_-(\kappa)
        \right)
        \mathrm{det}\left( 
        \mathsf{P} 
        -i \mathsf{L} 
        +i \kappa 
        \frac{\mathsf{id} 
        +i \mathsf{T}_-(\kappa)}{\mathsf{id} -
        i\mathsf{T}_-(\kappa)}
        \mathsf{Q} 
        \right)
        }\nonumber \\
        =&
        \frac{\mathrm{det}\left(\mathsf{P}+
        \kappa\mathsf{Q}\right)}
        {\mathrm{det}\left(\mathsf{P}-
        \kappa\mathsf{Q}\right)}
        \frac{
        \mathrm{det}\left( 
        \mathsf{id}+i \mathsf{T}_-(\kappa)
        \right)
        \mathrm{det}\left(
        \mathsf{P} 
        -i \frac{\mathsf{L}}{\kappa} 
        + i 
        \frac{\mathsf{id} 
        -i \mathsf{T}_-(\kappa)}{\mathsf{id} +
        i\mathsf{T}_-(\kappa)}
        \mathsf{Q} 
        \right)}{
         \mathrm{det}\left( 
        \mathsf{id}-i \mathsf{T}_-(\kappa)
        \right)
        \mathrm{det}\left( 
        \mathsf{P} 
        +i \frac{\mathsf{L}}{\kappa} 
        -i 
        \frac{\mathsf{id} 
        +i \mathsf{T}_-(\kappa)}{\mathsf{id} -
        i\mathsf{T}_-(\kappa)}
        \mathsf{Q} 
        \right)
        }
        \end{align}
    \end{subequations}
    where
    \(
     \frac{\mathrm{det}\left(\mathsf{P}+
        \kappa\mathsf{Q}\right)}
        {\mathrm{det}\left(\mathsf{P}-
        \kappa\mathsf{Q}\right)}=
    \mathrm{det}(\mathsf{P}-\mathsf{Q})=(-1)^{N_Q}\) and the 
    denominator and numerator in the remaining expression are 
    complex conjugate. The proof of the above proposition 
    follows directly from this calculation.
\end{remark}

In theorem~\ref{thmneg}, we have established a one-to-one
correspondence (including multiplicities) 
between the negative spectrum
and zeros of
secular function 
\(\xi_-(\kappa,1)\) (and hence \(Z_-(\kappa)\)). We can proceed
to use Cauchy's argument principle to count the number 
of eigenvalues. 
For this we define the negative energy 
spectral counting function
\(N_-(\kappa)\) for real \(\kappa>0\) where
\(-\kappa^2 \notin
\boldsymbol{\sigma}_-(H)
\) is not in the spectrum as the number of 
eigenvalues \(E\in \boldsymbol{\sigma}_-(H)\)
such that \( -\kappa^2 < E<0 \). The following lemma 
expresses this counting function in terms of the
argument principle
\begin{lemma}
\label{mainlemma}
    Let \(\kappa>0\) such that
    \(-\kappa^2 \notin \boldsymbol{\sigma}_-(H)\). Then 
    the negative energy spectral counting function 
    obeys the following identities
    \begin{subequations}
        \begin{align}
            N_-(\kappa)=& \frac{1}{\pi}
            \lim_{\delta \to 0^+}
            \lim_{\epsilon\to 0^+}
            \mathrm{Im}
            \int_{\delta}^\kappa 
            \frac{Z_-'(u - i \epsilon)}{Z_-(u- i \epsilon)} du
            \label{eq:Nneg1}\\
            =&
            - %
            \sum_{e\in \Eset}
            \frac{\pi - 4 
            \arctan(e^{-\kappa \ell_{\me}})}{2 \pi}
             -%
             \frac{1}{\pi} \lim_{\delta \to 0^+}
            \mathrm{Im} \log \mathrm{det} \left( 
             \mathsf{id}- i \frac{\mathsf{L}}{\delta} 
             %+i 
            %\frac{1-i \mathsf{T}_-(\delta)}{
            %1+i \mathsf{T}_-(\delta)}\mathsf{Q}
            \right) \nonumber \\
            &+ \frac{1}{\pi} \mathrm{Im}
            \log \mathrm{det}\left(
            \mathsf{P} + \frac{2 \mathsf{T}_-(\kappa)}{
            \mathsf{id} + \mathsf{T}_-(2\kappa)
            }\mathsf{Q}
            - i \frac{\mathsf{L}}{\kappa} 
            +i
            \frac{\mathsf{id}-\mathsf{T}_-(2\kappa)}{
            \mathsf{id}+ \mathsf{T}_-(2\kappa)}\mathsf{Q}
            \right)
            \nonumber\\       
            &
            -\frac{1}{\pi} 
            \lim_{\delta\to 0^+}\lim_{\epsilon \to 0^+}
            \mathrm{Im} \log\, \xi_-(\delta-i\epsilon,1)
            +\frac{1}{\pi} \lim_{\epsilon \to 0^+}
            \mathrm{Im} \log\,  \xi_-(\kappa-i\epsilon,1)
            \label{eq:Nneg2}\\
            =&
            -\sum_{e\in \Eset}
            \frac{\pi -  
            4\arctan(e^{-\kappa \ell_{\me}})}{2 \pi}
             -\frac{1}{\pi} \lim_{\delta \to 0^+}
            \mathrm{Im} \log \mathrm{det} \left( 
             \mathsf{id}- i 
             \frac{\mathsf{L}}{\delta} 
             %+i 
            %\frac{1-i \mathsf{T}_-(\delta)}{
            %1+i \mathsf{T}_-(\delta)}\mathsf{Q}
            \right) \nonumber \\
            &+ 
            \frac{1}{\pi} \mathrm{Im}
            \log \mathrm{det}\left(
            \mathsf{P} + \frac{2 \mathsf{T}_-(\kappa)}{
            \mathsf{id} + \mathsf{T}_-(2\kappa)
            }\mathsf{Q}
            - i \frac{\mathsf{L}}{\kappa} 
            +i
            \frac{\mathsf{id}-\mathsf{T}_-(2\kappa)}{
            \mathsf{id}+ \mathsf{T}_-(2\kappa)}\mathsf{Q}
            \right)
            \nonumber\\       
            &
            -\frac{1}{\pi} 
            \lim_{\delta\to 0^+}\lim_{\epsilon \to 0^+}
            \mathrm{Im} \log\, \xi_-(\delta,e^{-\epsilon})
            +\frac{1}{\pi} \lim_{\epsilon \to 0^+}
            \mathrm{Im} \log\, \xi_-(\kappa,e^{-\epsilon})\label{eq:Nneg3}
        \end{align}
    \end{subequations}
\end{lemma}
\begin{remark}
    As before, for a matrix \(A\) 
    we define  
    \(\log \mathrm{det}\ A = 
    \sum_{a \in \boldsymbol{\sigma}(A)} \log a\) 
    in terms of the spectrum (with 
    algebraic multiplicities). In particular
    \(\log\, \xi_-(\kappa,z)= \sum_{j=1}^{2|\Eset|}
    \log(1 - z e^{i \alpha_j(\kappa)})\) in terms
    of the eigenvalues \(e^{i \alpha_j(\kappa)}\)
    of \(\mathsf{U}_-(\kappa)\).
\end{remark}
\begin{remark}
    The first equality is a direct application
    of the Cauchy argument principle.
    Note that we take the imaginary shift 
    \(\kappa - i \epsilon\) implying that
    we start from a closed contour that encircles the 
    zeros in counter-clockwise way. This also
    explains the different sign when comparing this to 
    the corresponding expression for 
    the positive energy counting function.
    The reason for the different choice stems from the proof
    of Theorem~\ref{thmneg} which shows that all eigenvalues
    \(e^{i \alpha_j(\kappa)}\) of 
    \(\mathsf{U}_-(\kappa)\) 
    satisfy
    \(\alpha_j'(\kappa)<0\) whenever \(e^{i 
    \alpha_j(\kappa)}=1\). The imaginary 
    shift \(\kappa-i\epsilon\) for \(\epsilon > 0\)
    then implies that 
    \(|e^{i \alpha_j(\kappa-i \epsilon)}|<1\)
    whenever \(e^{ i \alpha_j(\kappa)}=1\) 
    (and \(\epsilon\) sufficiently small).\\  
    The next equality
    is less trivial.
    One can show that the matrix
    arguments of all logarithms that
    need to be evaluated along the integral 
    have eigenvalues with strictly positive real parts.
    The full proof is given in Section~\ref{sec:lemmaproof}.
\end{remark}
\begin{remark}
    The order of limits 
    \(\delta \to 0^+\)
    and \(\epsilon \to 0\)
    can generally not be reversed.
    However, if \(\xi_-(0,1)\neq 0\) then 
    \begin{equation}
        \lim_{\delta\to 0^+}\lim_{\epsilon \to 0^+}
        \mathrm{Im} \log \xi_-(\delta,e^{-
        \epsilon})=
        \mathrm{Im} \log \xi_-(0,1)
        =
        \lim_{\delta\to 0^+}\lim_{\epsilon \to 0^+}
        \mathrm{Im} 
        \log \xi_-(\delta-i\epsilon,1)\ .
    \end{equation}
    In the expressions 
    \(\lim_{\epsilon \to 0^+}
    \mathrm{Im} \log \xi_-(\kappa-i\epsilon,
    1)\)
    and \(\lim_{\epsilon \to 0^+}
    \mathrm{Im} \log \xi_-(\kappa,e^{-\epsilon})\)
    the limit \(\epsilon \to 0^+\) is trivial
    for \(- \kappa^2 \notin 
    \boldsymbol{\sigma}_-(H)\) 
    (as then \(\xi_-(\kappa,1) \neq 0\)) -- 
    we prefer to keep the explicit limits for two
    reasons. First, we can use these expressions 
    to \emph{define} the counting function 
    for arbitrary \(\kappa>0\) including the
    values that correspond to
    the spectrum \(-\kappa^2 \in 
    \boldsymbol{\sigma}_-(H)\). 
    Second (and this is more relevant), even where
    the expression is well defined,
    \(\log  \xi_-(\kappa, 1)\) can only be 
    expanded
    into a conditionally converging series
    in terms of traces of powers of the 
    quantum map (excluding \(\kappa\) in 
    the spectrum). The 
    \(\epsilon\)-regularization
    as given in 
    \eqref{eq:Nneg3} ensures absolute convergence 
    of such an expansion for any \(\epsilon>0\).\\
    If \(n_{\mathsf{L},+}\)
    and \(n_{\mathsf{L},-}\)
    are the number of positive and 
    negative eigenvalues of \(\mathsf{L}\), then 
    \begin{equation}
        \lim_{\delta \to 0^+}
        \mathrm{Im} \log \det \left(\mathsf{id}- i 
        \frac{\mathsf{L}}{\delta}\right)
        = \left(n_{\mathsf{L},-} - 
        n_{\mathsf{L},+}\right)\frac{\pi}{2} \ .
    \end{equation}
\end{remark}
\begin{remark}
    The following theorem states the trace 
    formula for the negative energy counting 
    function. It follows directly
    from Lemma~\ref{mainlemma}
    and the remarks above.
\end{remark}

\begin{theorem}[Negative energy trace formula]
The negative energy spectral counting function can be expressed as the trace formula
\begin{subequations}
    \begin{align}
        N_-(\kappa)=&
        N_-^{\mathrm{sm}}(\kappa)
        +N_-^{\mathrm{po}}(\kappa)\\
        N_-^{\mathrm{sm}}(\kappa)=&
        N_{-,0}-
        \sum_{\me \in \Eset} \frac{\pi - 4 
        \arctan(e^{- \kappa \ell_\me})}{2\pi}
        \nonumber\\
        &
        +
        \frac{1}{\pi}\mathrm{Im} \log \det
        \left(\mathsf{P} + \frac{2 \mathsf{T}_-
        (\kappa)}{\mathsf{id}+ 
        \mathsf{T}_-(2\kappa)}\mathsf{Q}
        -i \frac{\mathsf{L}}{\kappa}
        +i 
        \frac{\mathsf{id}- 
        \mathsf{T}_-(2\kappa)}{\mathsf{id}+ 
        \mathsf{T}_-(2\kappa)}\mathsf{Q}
        \right)\\
        N_{-,0}=&
        \frac{n_{\mathsf{L},+} - n_{\mathsf{L},-}}{2}
        -
        \frac{1}{\pi}
        \lim_{\delta\to 0^+}
        \lim_{\epsilon\to 0^+}
        \mathrm{Im}\, \log \xi_-(\delta, 
        e^{-\epsilon})\\
        N_-^{\mathrm{po}}(\kappa)=& -
        \frac{1}{\pi} \lim_{\epsilon \to 0^+}
        \sum_{n=1}^\infty \frac{e^{- n \epsilon}}{n}
        \mathrm{Im}\ \mathrm{tr} \left( 
        \mathsf{U}_-(\kappa)^n \right) .
    \end{align}
\end{subequations}
\end{theorem}
\begin{remark}
    We have written the counting function
    as a sum of a smooth part 
    \(N_-^{\mathrm{sm}}(\kappa)\)
    which smoothly depends on \(\kappa\)
    and a periodic orbit part
    \(N_-^{\mathrm{po}}(\kappa)\)
    that contains the sum over traces 
    which creates the discontinuous jumps
    of the counting function in the limit.
    The latter can in turn
    be written as a sum over weights 
    for periodic orbits in analogy to the
    Kottos--Smilansky trace formula for the positive
    spectrum (see 
    Section~\ref{sec:KS-traceformula} for 
    details).\\
    For positive energies these two parts are often
    referred to as Weyl part and oscillating 
    part but that is not appropriate in 
    the negative spectrum as the smooth part is
    not expressed in terms of the total length 
    of the graph and the periodic orbit part 
    is not written in terms of 
    oscillating functions.
    Nonetheless the structure of a smooth 
    slowly varying part plus periodic orbits which
    give the finer structure remains in place.
\end{remark}

\section{Proofs}
\label{sec:proofs}

\subsection{Correspondence between the positive 
energy spectrum and zeros of the positive energy
secular functions}
\label{proof_extensions}
\begin{proof}[Proof of Theorem \ref{thmpos}]
In view of Theorem \ref{thmk}, 
the multiplicity of 
Laplace eigenvalue \(k^2 >0\) is equal to the 
geometric multiplicity of one as an eigenvalue 
of the 
matrix \(\mathsf{U}(k)\). 
Therefore, it is enough to show that the 
geometric multiplicity 
of the eigenvalue one of \(\mathsf{U}(k)\) 
equals the 
multiplicity of \(k\) as a zero of \(\xi(k,1)\).\\
It is convenient to
introduce \(\tilde{\mathsf{U}}(k) = 
\mathsf{\Pi}\mathsf{T}(-k/2) 
\mathsf{U}(k) \mathsf{T}(k/2) \mathsf{\Pi}=
\mathsf{S}(k) \mathsf{T}(k) \mathsf{\Pi}
\) which is an asymmetric unitary variant of 
the quantum map.
We have \(\xi(k,z)= \det\left(
\mathsf{id} - z \tilde{\mathsf{U}}(k)
\right)\) and 
Theorem~\ref{thmk} and Theorem~\ref{thm1}
hold with \(\tilde{\mathsf{U}}(k)\) 
replacing \(\mathsf{U}(k)\).

Next let us denote the \(2 |\Eset|\)
eigenphases of the unitary matrix
\(\tilde{\mathsf{U}}(k)\)
by \(\theta_j (k)\) 
(where \(j=1,2,\dots, 2 |\Eset|\)
and the corresponding normalized 
(and mutually orthogonal) 
eigenvectors by 
\(\mathbf{v}_j(k)=(v_{j,1}(k), \cdots , 
v_{j,2|\Eset|}(k))\)
for \(k \in \mathbb{R}\). 
That is  
\begin{equation}\label{333}
    \tilde{\mathsf{U}}(k) \mathbf{v}_j(k)=
    e^{i \theta_j (k)} \mathbf{v}_j(k), 
    \quad  
    \mathbf{v}_l(k)^\dagger 
    \mathbf{v}_j(k)=\delta_{lj} .
\end{equation}
Since \(\tilde{\mathsf{U}}(k)\) is analytic 
along the real axis 
we can choose eigenvalues and eigenvectors to 
be analytic
as functions of \(k\).
We have \(\xi(k,1) = \prod_{j=1}^{2 |E|}
\left( 1- e^{i \theta_j(k)} \right)
\)
and 
Theorem \ref{thmk} implies that the 
positive spectrum of \(H\) 
(including multiplicities) is the collection
of values \(E=k^2 >0\)
where 
\(1-e^{i \theta_j(k)}=0\) for one \(j\)
along either the positive  \(k>0\) or negative 
\(k<0\) axis.
In order to prove Theorem~\ref{thmpos} we thus 
need to show that
the factors \((1-e^{i \theta_j(k)})\) have single 
zeros, 
or equivalently that \(\theta_j'(k) \neq 0\)
whenever \(e^{i \theta_j(k)}=1\). Bolte and 
Endres\cite{Bolte_tf}
could prove that \(\theta_j(k)\) is a (strictly) 
increasing 
function for all \(k\) if 
\(\ell_{\mathrm{min}} 
\lambda^+_{\mathrm{min}}> 2\).
In the following proof we can relax this 
condition by focusing
at real values \(k \neq 0\) 
where \(e^{i \theta_j(k)}=1\).

Let us first consider some general formulas for the 
derivatives \(\theta_j'(k)\).
Taking the derivative of both sides of \eqref{333}
with respect to \(k\) and multiplying the equation 
with
\(\mathbf{v}_j(k)^\dagger\) from the left
one has
\begin{equation}
   \theta'_j(k)= -i e^{-i \theta_j(k)}
    \mathbf{v}_j(k)^\dagger\, \tilde{\mathsf{U}}'(k) 
   \mathbf{v}_j(k) \ .
   \label{334}
\end{equation}
Next, using \eqref{derivative_of_S}
we can write the derivative of the quantum map as
\begin{align}
    \tilde{\mathsf{U}}'(k)=&
    \dfrac{1}{2k}
    \mathsf{T}(k) \mathsf{\Pi}-
    \dfrac{1}{2k}\mathsf{S}(k)\tilde{\mathsf{U}}(k)+
    i \tilde{\mathsf{U}}(k) \mathsf{\boldsymbol{\ell}} 
    \nonumber\\
    =&
    \dfrac{1}{2k}\mathsf{T}(k) \mathsf{\Pi}-
    \dfrac{1}{2k}\tilde{\mathsf{U}}(k)
    \mathsf{T}(-k) \mathsf{\Pi}
    \tilde{\mathsf{U}}(k)
    +i \tilde{\mathsf{U}}(k) \ell .
    \label{335}
\end{align}
Now let us assume that \(k \neq 0\) satisfies 
\(e^{i \theta_j(k)}=1\) and let us substitute \eqref{335}
into \eqref{334} and express
\begin{align}
    \theta_j'(k)= 
    &
    \mathbf{v}_j(k)^\dagger \boldsymbol{\ell}
    \mathbf{v}_j(k)
    +\frac{1}{k }
    \mathbf{v}_j(k)^\dagger
    \sin\left(k \boldsymbol{\ell}\right)
     \mathsf{\Pi}
    \mathbf{v}_j(k)\nonumber \\
    =&
    \sum_{\me \in \Eset}
    \ell_\me \left[ 
     \left|v_{j,\me_+}\right|^2 + \left| 
    v_{j,\me_-}
    \right|^2 +
     \frac{\sin(k \ell_\me)}{k \ell_\me}
    \left(v_{j,\me_+}^* v_{j,\me_-} +
    v_{j,\me_-}^* v_{j,\me_+}
    \right)
    \right]
\end{align}
Now consider the contributions of 
individual edges.
Let us first consider any edge \(\me\)
such that both 
\(v_{j, \me_+}\neq 0\) and
\(v_{j, \me_-}\neq 0\).
Using \(|\sin(x)| < x\) for \(x >0 \)
one has 
\(
\frac{\sin(k \ell_\me)}{k \ell_\me}
    \left(v_{j,\me_+}^* v_{j,\me_-} +
    v_{j,\me_-}^* v_{j,\me_+}
    \right)> -2 \left|v_{j,\me_+} v_{j,\me_{-}}\right|\)
and thus
\begin{align}
    \ell_\me \left[ 
     \left|v_{j,\me_+}\right|^2 + \left| 
    v_{j,\me_-}
    \right|^2 +
     \frac{\sin(k \ell_\me)}{k \ell_\me}
    \left(v_{j,\me_+}^* v_{j,\me_-} +
    v_{j,\me_-}^* v_{j,\me_+}
    \right)
    \right]
    >
    \ell_\me \left(
    \left|v_{j,\me_+}\right| - \left| 
    v_{j,\me_-}
    \right| \right)^2 \ge 0
    %\qquad \Rightarrow \qquad  \theta'_j(k) > 0 .
\end{align}
Next consider any edge \(\me\) where 
\(v_{j, \me_+}\neq 0\) and
\(v_{j, \me_-}= 0\).
Then
\begin{align}
    \ell_\me \left[ 
     \left|v_{j,\me_+}\right|^2 + \left| 
    v_{j,\me_-}
    \right|^2 +
     \frac{\sin(k \ell_\me)}{k \ell_\me}
    \left(v_{j,\me_+}^* v_{j,\me_-} +
    v_{j,\me_-}^* v_{j,\me_+}
    \right)
    \right]
    =
    \ell_\me 
    \left|v_{j,\me_+}\right|^2 > 0
    %\qquad \Rightarrow \qquad  \theta'_j(k) > 0 .
\end{align}
and analogously 
\begin{align}
    \ell_\me \left[ 
     \left|v_{j,\me_+}\right|^2 + \left| 
    v_{j,\me_-}
    \right|^2 +
     \frac{\sin(k \ell_\me)}{k \ell_\me}
    \left(v_{j,\me_+}^* v_{j,\me_-} +
    v_{j,\me_-}^* v_{j,\me_+}
    \right)
    \right]
    =
    \ell_\me 
    \left|v_{j,\me_-}\right|^2 > 0
    %\qquad \Rightarrow \qquad  \theta'_j(k) > 0 .
\end{align}on any edge \(\me\)
where \(v_{j, \me_+}= 0\) and
\(v_{j, \me_-}\neq 0\).
As the eigenvector \(\mathbf{v}_j(k)\)
is not trivial the above cases show
that \(\theta'(k)\)
is a sum of strictly positive terms.
This shows that each factor 
\(1-e^{i \theta_j(k)}\) has only single zeros for 
\(k \neq 0\) and the multiplicity of any zero
of \(\xi(k,1)\) for real \(k \neq 0\) is equal
to the multiplicity of the eigenvalue \(1\)
of \(\tilde{\mathsf{U}}(k)\)
(and hence \(\mathsf{U}(k)\)) at the same value \(k\).

\end{proof}
\subsection{Correspondence between the negative 
energy spectrum and zeros of the negative 
energy secular function}
\label{multiplicity_proof}

\begin{proof}[Proof of Theorem~\ref{thmneg}]
    The proof starts analogously to
    the proof of Theorem~\ref{thmpos}
    in Section~\ref{proof_extensions}.
    As stated in the remark the non-trivial 
    part of the proof concerns the
    multiplicities. Indeed
    Theorem~\ref{thm6} implies that 
    the multiplicity of an eigenvalue
    \(E=-\kappa^2 \in \boldsymbol{\sigma}_-(H)\)
    is equal to the geometric and algebraic
    multiplicity of the eigenvalue 1 
    of the negative energy quantum 
    map \(\mathsf{U}_-(\kappa)\).\\
    Next let us denote the \(2 |\Eset|\)
    eigenphases of the unitary matrix
    \(\mathsf{U}_-(\kappa)\)
    by \(\alpha_j (\kappa)\) 
    (where \(j=1,2,\dots, 2 |\Eset|\)
    and the corresponding normalized 
    (and mutually orthogonal) 
    eigenvectors by 
    \(\mathbf{w}_j(\kappa)=(w_{j,1}(\kappa), 
    \cdots , 
    w_{j,2|\Eset|}(\kappa))\)
    for \(\kappa \in \mathbb{R}\). 
    That is  
    \begin{equation}\label{eq:qm_eigenphases}
        \mathsf{U}_-(\kappa) 
        \mathbf{w}_j(\kappa)=
        e^{i \alpha_j (\kappa)} \mathbf{w}_j(\kappa), 
        \quad \mathbf{w}_l(\kappa)^\dagger 
        \mathbf{w}_j(\kappa)=\delta_{lj} .
    \end{equation}
    Since \(\mathsf{U}_-(\kappa)\) 
    is analytic 
    along the real axis 
    we can choose eigenvalues and eigenvectors to 
    be analytic
    functions of \(\kappa\).
    We have \(\xi_-(\kappa,1) = 
    \prod_{j=1}^{2 |E|}
    \left( 1- e^{i \alpha_j(\kappa)} \right)
    \). 
    Theorem~\ref{thm6} implies that 
    the negative spectrum 
    of \(H\) 
    (including multiplicities) is the 
    collection 
    of values 
    \(E=-\kappa^2 <0\) \(\kappa \in \mathbb{R}\) 
    where 
    \(1-e^{i \alpha_j(\kappa)}=0\) for one \(j\)
    along either the positive \(\kappa>0\) 
    or negative \(\kappa <0\) real axis.
    In order to prove Theorem~\ref{thmneg} 
    we thus 
    need to show that
    the factors \((1-e^{i \alpha_j(\kappa)})\) 
    have single  zeros, 
    or equivalently that \(\alpha_j'(\kappa) \neq 0\)
    whenever \(e^{i \alpha_j(\kappa)}=1\).   \\
    Taking derivatives of both sides 
    of \eqref{eq:qm_eigenphases} one finds
    \begin{equation}
        \alpha_j'(\kappa)=-i
        \mathbf{w}_j(\kappa)^\dagger 
        \mathsf{U}_-(\kappa)^\dagger 
        \mathsf{U}_-'(\kappa) \mathbf{w}_j(\kappa)=
        -i e^{- i \alpha_j(\kappa)}
        \mathbf{w}_j(\kappa)^\dagger 
        \mathsf{U}_-'(\kappa) \mathbf{w}_j(\kappa)\ .
        \label{eq:alpha_der}
    \end{equation}
    Direct calculation gives the following identities
    \begin{subequations}
    \begin{align}
        \frac{d}{d \kappa}\mathsf{S}_-(\kappa)
        =&
        \frac{1}{2\kappa} \left( \mathsf{id} - \mathsf{S}_-(\kappa)^2\right)\\
        \frac{d}{d \kappa}
        \mathsf{H}(\kappa)=&
        \frac{1}{2\kappa}
        \left(\mathsf{T}_-(\kappa)
        -\mathsf{H}(\kappa) \mathsf{T}_-(-\kappa)
        \mathsf{H}(\kappa) -
        \kappa \boldsymbol{\ell}\mathsf{H}(\kappa)
        - \kappa \mathsf{H}(\kappa) \boldsymbol{\ell}
        \right)\\
        \frac{d}{d\kappa}
        \mathsf{U}_-(\kappa)=&
        -\frac{1}{4\kappa}
        \left(\mathsf{U}_-(\kappa)-i \mathsf{\Pi} 
        \right)
        \mathsf{T}_-(\kappa) \mathsf{\Pi}
        \left( \mathsf{U}_-(\kappa)
        -i\mathsf{\Pi}\right) \nonumber\\
        &
        -
        \frac{1}{4\kappa}
        \left(\mathsf{U}_-(\kappa)+ i 
        \mathsf{\Pi} 
        \right)
        \mathsf{T}_-(-\kappa) \mathsf{\Pi}
        \left(  \mathsf{U}_-(\kappa)
        + i \mathsf{\Pi}\right)\nonumber\\
        %&
        %-
        %\left(i\mathsf{U}_-(\kappa)+  
        %\mathsf{\Pi} 
        %\right)\boldsymbol{\ell}\kappa
        %\left(  \mathsf{\Pi} \mathsf{U}_-(\kappa)
        %+ i \mathsf{id}\right)
        %\nonumber\\
        %&
        %-
        %\left(\mathsf{U}_-(\kappa)+  
        %i\mathsf{\Pi} 
        %\right)\boldsymbol{\ell}\kappa
        %\left( i \mathsf{\Pi} \mathsf{U}_-
        %(\kappa)
        %+  \mathsf{id}\right)\\
        &- \frac{i}{2}  \mathsf{U}_-(\kappa)\boldsymbol{\ell}
        \mathsf{\Pi} \mathsf{U}_-(\kappa)
        -\frac{i}{2}  \boldsymbol{\ell} \mathsf{\Pi}
        \label{eq:Uprime_neg}
    \end{align}
    \end{subequations}
    Although the above derivation uses \(\mathsf{H}(\kappa)\) away from its poles equation
    \eqref{eq:Uprime_neg} extends across these points by analyticity of \(\mathsf{U}_-(\kappa)\).
    Now let us 
    assume that \(E=-\kappa^2 \in \boldsymbol{\sigma}_-(H)\)
    for \(\kappa \neq 0\) with multiplicity \(m\).
    Among the \(2|\Eset|\)
    eigenvalues \(e^{i \alpha_j(\kappa)}\)
    (where \(1\le j \le 2|\Eset|\))
    of the negative quantum map \(\mathsf{U}_-(\kappa)\)
    there is then a subset of exactly \(m\)
    eigenvalues that are unity.
    Now we take any \(j\) such that \(e^{i  \alpha_j(\kappa)}=1\)
    and consider the corresponding (normalized) eigenvector
    \(\mathbf{w}_j(\kappa)\).
    Substituting \eqref{eq:Uprime_neg} into
    \eqref{eq:alpha_der} and using
    \(\mathbf{U}_-(\kappa) \mathbf{w}_j(\kappa)=
    \mathbf{w}_j(\kappa)
    \),
    \(\mathbf{w}_j(\kappa)^\dagger \mathbf{U}_-(\kappa) =
    \mathbf{w}_j(\kappa)^\dagger
    \), \(\frac{\sinh (x)}{x} > 1\) for \(x \neq 0\),
    and \(|a|^2 + |b|^2 -a^*b -b^*a \ge 
    (|a|-|b|)^2
    \) for any complex numbers \(a,b \in \mathbb{C}\)
    one obtains
    \begin{subequations}
    \begin{align}
        -\alpha_j'(\kappa)=& \frac{1}{2\kappa}
        \mathbf{w}_j(\kappa)^\dagger
        \left(\mathsf{T}_-(-\kappa) -
        \mathsf{T}_-(\kappa)
        + 2 \kappa
        \boldsymbol{\ell}\mathsf{\Pi} \right)
        \mathbf{w}_j(\kappa)\nonumber\\
        =&
        \sum_{\me \in \Eset}
        \ell_\me\left[
        \frac{\sinh(\kappa \ell_\me)}{\kappa \ell_\me}
        \left(|w_{j, \me_+}|^2 +|w_{j, \me_-}|^2\right)
        + \left(w_{j, \me_+}^* w_{j, \me_-}
        + w_{j, \me_-}^* w_{j, \me_+}
        \right)
        \right]\nonumber\\
        > &
         \sum_{\me \in \Eset}
        \ell_\me\left[
        \left(|w_{j, \me_+}|^2 +|w_{j, \me_-}|^2\right)
        +\left(w_{j, \me_+}^* w_{j, \me_-}
        + w_{j, \me_-}^* w_{j, \me_+}
        \right)
        \right]\nonumber \\
        \ge &
        \sum_{\me \in \Eset}
        \ell_\me
        \left(|w_{j, \me_+}| -|w_{j, \me_-}|\right)^2 \ge 0 \ .
    \end{align}
    \end{subequations}
    The strict inequality in the third line
    follows as the vector \(\mathbf{w}_j\)
    is not trivial and some terms
    \(|w_{j,\me_+}|^2\) or 
    \(|w_{j,\me_-}|^2\) are positive.
    This proves \(-\alpha'_j(\kappa) >0\)
    whenever \(e^{i\alpha_j(\kappa)}=1\).
    This implies that each factor
    \(1-e^{i \alpha_j(\kappa)}\) only
    has simple zeros which concludes this proof.
\end{proof}

\subsection{Proof of the main lemma for the negative energy counting function}
\label{sec:lemmaproof}

\begin{proof}[Proof of Lemma~\ref{mainlemma}]
    The first expression \eqref{eq:Nneg1}
    is a direct application
    of Cauchy's argument principle.
    The second expression
    \eqref{eq:Nneg2}
    is obtained by performing the integral 
    explicitly where the non-trivial part is to 
    ensure that the branch cut of 
    the logarithm along the negative real axis is 
    not crossed.
    When 
    substituting the secular function
    \eqref{eq:realsecular_neg} into
    the integral \eqref{eq:Nneg1}
    the 
    integrand \(Z_-'(u-i \epsilon)/Z_-(u-i \epsilon) \)
    is a sum of three terms for each of the three
    \(\kappa\)-dependent factors that make up
    \(Z_-(\kappa)\).
    Let us discuss each of the three 
    terms.
    In the first term the two limits are trivial
    and one finds 
    \begin{equation}
        \frac{1}{\pi} \mathrm{Im} 
        \int_{0}^\kappa
        \frac{d}{du} \log \det(
        \mathrm{id}+i \mathsf{T}_-(u))
        du=
         - \sum_{e\in \Eset}
            \frac{\pi - 4 
            \arctan(e^{-\kappa \ell_{\me}})}{2 \pi} 
    \end{equation}
    where the branch cut of the logarithm does not
    create any problems 
    as all diagonal entries of the diagonal matrix
    \(\mathsf{id}+ i \mathsf{T}_-(\kappa)\)
    have real part equal to one. 
    In the  next term the limit \(\epsilon \to 0^+\) 
    can be performed trivially and leads to 
    \begin{equation}
    \begin{split}
        &\frac{1}{\pi} \lim_{\delta\to 0^+}
        \mathrm{Im}
        \int_{\delta}^\kappa
        \frac{d}{du} \log 
        \det\left(
        \mathsf{P} - i \frac{\mathsf{L}}{u}
        + i \frac{\mathsf{id} -i \mathsf{T}_-(u)}{
        \mathsf{id}+i \mathsf{T}_-(u)
        }\mathsf{Q}
        \right) du\\
        =& \frac{1}{\pi} \lim_{\delta\to 0^+}
        \mathrm{Im}
        \int_{\delta}^\kappa
        \frac{d}{du}
        \log \det\left(
            \mathsf{P} + \frac{2 \mathsf{T}_-(u)}{
            \mathsf{id} + \mathsf{T}_-(2u)
            }\mathsf{Q}
            - i \frac{\mathsf{L}}{u} 
            +i
            \frac{\mathsf{id}-\mathsf{T}_-(2u)}{
            \mathsf{id}+ \mathsf{T}_-(2u)}\mathsf{Q}
            \right) du\\
        =&
        \frac{1}{\pi} \mathrm{Im} \log\det\left( 
        \mathsf{P} + \frac{2 \mathsf{T}_-(\kappa)}{
            \mathsf{id} + \mathsf{T}_-(2\kappa)
            }\mathsf{Q}
            - i \frac{\mathsf{L}}{\kappa} 
            +i
            \frac{\mathsf{id}-\mathsf{T}_-(2\kappa)}{
            \mathsf{id}+ \mathsf{T}_-(2\kappa)}\mathsf{Q}
        \right) \\
        &
        - \lim_{\delta\to 0^+}
        \frac{1}{\pi} \mathrm{Im} \log\det\left( 
        \mathsf{id} 
            - i \frac{\mathsf{L}}{\delta} 
        \right) 
       \ .  
        \end{split}
    \end{equation} 
    The first equality merely rewrites the argument of the 
    determinant in an equivalent way. 
    In this form one can see that every eigenvalue
    of the matrix inside the determinant has a 
    positive real part for any \(u>0\)
    which allows us to perform the integral 
    without crossing the branch cut of the logarithm
    to obtain the final equality.
    The third and last term 
    is
    \begin{equation}
    \begin{split}
        \frac{1}{\pi} \lim_{\delta\to 0^+}
        \lim_{\epsilon \to 0^+}
        \mathrm{Im}
        \int_{\delta}^\kappa
        \frac{d}{du}
        \log \xi_-(u -i \epsilon,1) \ du\\
        =  \frac{1}{\pi} 
        \lim_{\epsilon \to 0^+}
        \mathrm{Im}
        \log \xi_-(\kappa -i \epsilon,1)-\frac{1}{\pi} 
         \lim_{\delta\to 0^+}
        \lim_{\epsilon \to 0}
        \mathrm{Im}
        \log \xi_-(\delta -i \epsilon,1)
        \end{split}
    \end{equation}
    where regularization with \(\epsilon >0\)
    ensures that the singularity of
    the logarithm at the origin and the branch 
    cut along the negative real axis are avoided.
    To see this in detail let us write the 
    secular
    function in terms of the eigenvalues
    \(e^{i \alpha_j(u-i\epsilon)}\) of the 
    quantum map
    \(\mathsf{U}_-(u-i\epsilon)\) which gives
    \begin{equation}
        \xi_-(u-i \epsilon,1)=\prod_{j=1}^{2|\Eset|}
    \left(1 - e^{i \alpha_j(u-i\epsilon)} \right)
    =
    \prod_{j=1}^{2|\Eset|}
    \left(1 -  e^{\alpha_j'(u) \epsilon+O(\epsilon^2)}
    e^{i \alpha_j(u)} \right) \ .
    \end{equation}
    We need to show that
    real part of each factor remains 
    strictly positive for all \(u\) in order to
    avoid the singularity 
    when taking the logarithm.
    It is obvious that the
    regularization with \(\epsilon>0\)
    is only required at values of \(u\)
    where some 
    eigenvalue satisfies \(e^{i \alpha_j(u)}=1\).
    In that case the proof of Theorem~\ref{thmneg}
    in Section~\ref{multiplicity_proof} shows that
    \(\alpha'_j(u) < 0\) such that 
    \(1- e^{\epsilon \alpha'_j(u)}>0\) avoids 
    the singularity and we 
    can perform the integral.
    This concludes the proof of the first 
    equality.\\
    The final expression \eqref{eq:Nneg3}
    is obtained from \eqref{eq:Nneg2} 
    by replacing
    \(\log \xi_-(\kappa-i \epsilon,1)\)
    with \(\log \xi_-(\kappa, e^{-\epsilon})\).
    This is a straightforward change of regularization
    that avoids the singularity 
    of the logarithm when \(\xi_-(\kappa,1)=0\)
    in the same manner. 
\end{proof}

\begin{acknowledgments}
This work is dedicated to Uzy Smilansky for his 
85th birthday. \\
Sven Gnutzmann writes: Uzy has been  
my teacher, mentor and friend for 
almost 30 years. 
Our scientific discussions have shaped my 
career and my way of thinking. Above all, I thank 
him for his support, both professional and personal, 
and for his enduring inspiration.
\\
Sven Gnutzmann also thanks Stephen Creagh for 
a discussion on trace formulas in a different 
context that planted the seed for this work.
\end{acknowledgments}

\appendix

\section{Worked examples}
\label{sec:worked_examples}

\subsection{Interval with general Robin 
boundary conditions}

\begin{figure*}[t]
\centering
\begin{tikzpicture}[
  robin exact/.style={black,very thick},
  robin smooth/.style={black!55,densely dashed,thick},
  robin one/.style={blue!75!black,thick},
  robin five/.style={orange!90!black,thick},
  robin ten/.style={teal!75!black,thick},
  declare function={
    % PGF trigonometric functions use degrees.
    robinps(\k)=\k/pi-(atan(\k/2)+atan(\k/4))/180-0.5;
    robinpangle(\k)=360*robinps(\k)+180;
    % The arctangent terms are written using atan2 to include x=0
    % and to avoid large sinh and cosh evaluations.
    robinarc(\x,\a)=atan2((\x-\a)-(\x+\a)*exp(-2*\x),2*\x*exp(-\x));
    robinns(\x)=1+atan(exp(-\x))/90+(robinarc(\x,2)+robinarc(\x,4))/180;
    robinnangle(\x)=180
      +2*atan2(exp(-\x)*(\x+2),\x-2)
      +2*atan2(exp(-\x)*(\x+4),\x-4);
    robinone(\a)=sin(\a)/pi;
    robinfive(\a)=robinone(\a)
      +(sin(2*\a)/2+sin(3*\a)/3+sin(4*\a)/4+sin(5*\a)/5)/pi;
    robinten(\a)=robinfive(\a)
      +(sin(6*\a)/6+sin(7*\a)/7+sin(8*\a)/8
        +sin(9*\a)/9+sin(10*\a)/10)/pi;
  }
]

\begin{groupplot}[
  group style={group name=robin,group size=2 by 1,horizontal sep=1.4cm},
  scale only axis,width=0.403\linewidth,height=0.26\linewidth,
  axis lines=left,xmin=0,ymin=-0.30,
  tick align=outside,tick label style={font=\small},
  label style={font=\small},title style={font=\small},
  ymajorgrids,major grid style={black!13},
  no markers,samples=321,
  legend style={draw=none,font=\small,legend columns=5,
    /tikz/every even column/.append style={column sep=0.55em}}
]
\nextgroupplot[
  title={Negative energies},xlabel={$\kappa$},ylabel={$N_-(\kappa)$},
  xmax=5.2,ymax=2.26,xtick={0,1,2,3,4,5},ytick={0,1,2},
  domain=0:5.2,samples=601,legend to name=robinintervallegend
]
% These jump locations solve
% (kappa-2)(kappa-4)-exp(-2*kappa)*(kappa+2)(kappa+4)=0.
\addlegendimage{robin exact}\addlegendentry{Exact count}
\addplot[robin smooth] {robinns(x)};
\addlegendentry{Smooth part}

\addlegendimage{robin one}\addlegendentry{$M=1$}
\addplot[robin one,forget plot]  {robinns(x)-robinone(robinnangle(x))};
\addlegendimage{robin five}\addlegendentry{$M=5$}
\addplot[robin five,forget plot] {robinns(x)-robinfive(robinnangle(x))};
\addlegendimage{robin ten}\addlegendentry{$M=10$}
\addplot[robin ten,forget plot]  {robinns(x)-robinten(robinnangle(x))};
\addplot[robin exact,const plot,forget plot] coordinates
  {(0,0) (1.690818973511,1) (4.007911709397,2) (5.2,2)};

\nextgroupplot[
  title={Positive energies},xlabel={$k$},ylabel={$N_+(k)$},
  xmax=13,ymin=-0.55,ymax=3.26,xtick={0,2,4,6,8,10,12},ytick={0,1,2,3},
  domain=0:13
]
\addplot[robin smooth] {robinps(x)};
\addplot[robin one]  {robinps(x)+robinone(robinpangle(x))};
\addplot[robin five] {robinps(x)+robinfive(robinpangle(x))};
\addplot[robin ten]  {robinps(x)+robinten(robinpangle(x))};
% The nth positive root solves k-atan(k/2)-atan(k/4)=n*pi.
\addplot[robin exact,const plot] coordinates
  {(0,0) (5.271448234689,1) (8.772839202972,2)
         (12.082633738602,3) (13,3)};
\end{groupplot}

\path (robin c1r1.south west) -- (robin c2r1.south east)
  node[midway,below=28pt] {\pgfplotslegendfromname{robinintervallegend}};
\end{tikzpicture}
\caption{Spectral counting functions (black lines) 
for the Robin interval with
  \(\ell=1\), \(\lambda_1=2\), and \(\lambda_2=4\).
  The dashed lines give the smooth part 
  (the Weyl part for positive energies).
  The coloured curves add the first \(M\) repetitions of the primitive
  periodic orbit to the smooth part.}
\label{fig:robin-interval-counting}
\end{figure*}
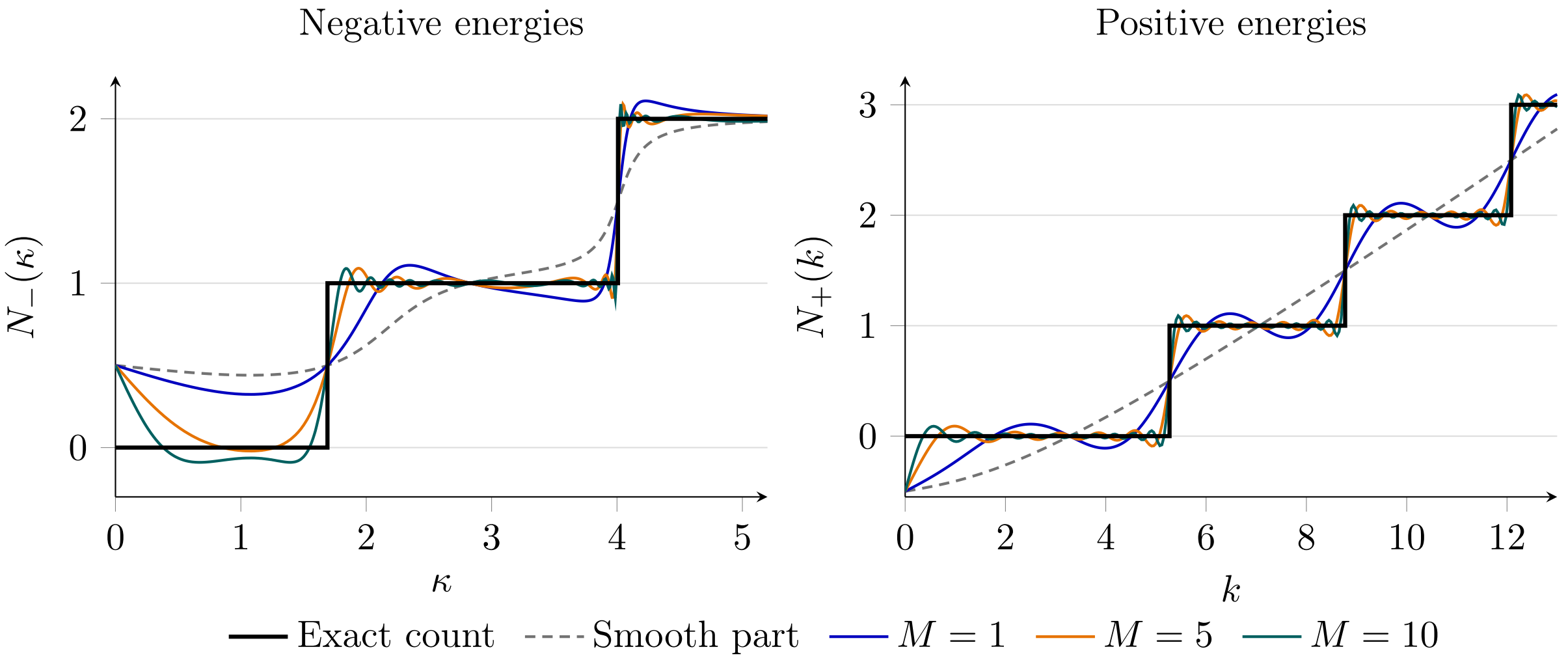

Consider an interval of length 
\(\ell\) as the simplest 
non-trivial example of a quantum 
graph with a single edge.
There are two vertices \(\mv_1\)
and \(\mv_2\) and one edge
\(\me\) connecting both.
We choose the directions such that
\(\me_{+}\) points from \(\mv_1\)
to \(\mv_2\) or, equivalently, 
that the coordinate 
\(x \in (0,\ell) \) approaches \(\mv_1\) as 
\(x \to 0\) and \(\mv_2\) as \(x\to \ell\).
General Robin boundary conditions 
for a self-adjoint Schr\"odinger Hamiltonian
can then be summarized as
\begin{subequations}
    \begin{align}
        \mathsf{P}=&\begin{pmatrix}
        0 & 0\\
        0 & 0
        \end{pmatrix}
        &
        \mathsf{Q}=&\begin{pmatrix}
        1 & 0\\
        0 & 1
        \end{pmatrix}\\
        \mathsf{L}=&\begin{pmatrix}
        \lambda_1 & 0\\
        0 & \lambda_2
        \end{pmatrix}
        &
        \mathsf{\Pi}=&\begin{pmatrix}
        0 & 1\\
        1 & 0
        \end{pmatrix}\ ,
    \end{align}
    where \(\lambda_1,\lambda_2 \in \mathbb{R}\)
    are real.
    These Robin conditions include Neumann
    conditions by setting \(\lambda_{1}=0\)
    and (or) \(\lambda_2=0\) (Dirichlet conditions
    are not included but can be obtained 
    by sending \(\lambda_{j} \to - \infty\)).
    The matching conditions imply the following
    scattering matrices
    and quantum maps
    \begin{align}
        \mathsf{S}(k)=&
        \begin{pmatrix}
           \frac{k+i \lambda_1}{k-i\lambda_1}& 0\\
           0 &
           \frac{k+i \lambda_2}{k-i\lambda_2}
        \end{pmatrix},
        & 
        \mathsf{S}_-(\kappa)=&
        \begin{pmatrix}
             \frac{\kappa+ \lambda_1}{\kappa-
             \lambda_1}& 0\\
           0 &
           \frac{\kappa+ \lambda_2}{\kappa-
           \lambda_2}
        \end{pmatrix},\\
        \mathsf{U}(k)=&
        \begin{pmatrix}
            0 &  \frac{k+i \lambda_2}{k-
            i\lambda_2}e^{i k \ell}\\
            \frac{k+i \lambda_1}{k-i\lambda_1}e^{i 
            k \ell} & 0
        \end{pmatrix},&
        \mathsf{U}_-(\kappa)=&
        \begin{pmatrix}
            0 &  -i \frac{\kappa-\lambda_2 + 
            i e^{-\kappa \ell}\left(\kappa 
            +\lambda_2\right)}{\kappa-\lambda_2
            -i e^{-\kappa \ell}\left(\kappa 
            +\lambda_2\right)}\\
            -i\frac{\kappa-\lambda_1 + 
            i e^{-\kappa \ell}\left(\kappa 
            +\lambda_1\right)}{\kappa-\lambda_1
            -i e^{-\kappa \ell}\left(\kappa 
            +\lambda_1\right)}& 0
        \end{pmatrix}
    \end{align}
    \end{subequations}
    for positive energies \(E=k^2>0\) and negative
    energies \(E=-\kappa^2 <0\) respectively.
    The positive energy secular function 
    and trace formulas are
    \begin{subequations}
    \begin{align}
        \xi(k,z)=&
        1- z^2 e^{2i \ell k}
        \frac{\left(k +i \lambda_1\right)
        \left(k+i \lambda_2 \right)}{
        \left(k -i \lambda_1\right)
        \left(k-i \lambda_2 \right)
        }
        \\
        N_+(k)=& N_+^{\mathrm{Weyl}}(k) +
        N_+^{\mathrm{osc}}(k) \nonumber\\
        N_+^{\mathrm{Weyl}}(k)=&
        \frac{\ell k}{\pi} -
        \frac{
       \sum_{j\in \{1,2\}: \lambda_j \neq 0}
        \arctan(k/\lambda_j)}{\pi}
        +N_{+,0}\\
        N_{+,0}=& 
        \begin{cases}
            0 &
            \text{if   \(\lambda_1 \neq 0\)
            and \(\lambda_2 =0\),
            or if \(\lambda_2 \neq 0\)
            and \(\lambda_1 =0\)}
            \\
            \frac{1}{2}&
            \text{if 
            \(\lambda_1\lambda_2 \neq 0\) and
            \(\ell< \frac{1}{\lambda_1}
            +\frac{1}{\lambda_2}\)}
            \\
            -\frac{1}{2}&
            \text{if 
             \(\lambda_1\lambda_2 \neq 0\) and
            \(\ell\ge \frac{1}{\lambda_1} +
            \frac{1}{\lambda_2}\),
            or if
             \(\lambda_1=\lambda_2=0\).
            }
        \end{cases}       
        \\
        N_+^{\mathrm{osc}}=&
        \lim_{\epsilon\to 0^+} 
        \sum_{n=1}^{\infty}
        \mathrm{Im}
        \frac{e^{-2 \epsilon n + 2 k i \ell n}}{n \pi}
        \left(
        \frac{\left(k +i \lambda_1\right)
        \left(k+i \lambda_2 \right)}{
        \left(k -i \lambda_1\right)
        \left(k-i \lambda_2 \right)}
        \right)^n
    \end{align}  
\end{subequations}
and, finally, 
the corresponding negative energy secular function 
and explicit trace formula are
 \begin{subequations}
    \begin{align}
        \xi_-(\kappa,z)=&
        1+ z^2
        \frac{
        \left(\kappa - \lambda_1 + i 
        e^{- \kappa \ell}\left(\kappa+\lambda_1 
        \right)\right)
         \left(\kappa - \lambda_2 + i 
        e^{- \kappa \ell}\left(\kappa+\lambda_2 
        \right)\right)
        }{
        \left(\kappa - \lambda_1 - i 
        e^{- \kappa \ell}\left(\kappa+\lambda_1 
        \right)\right)
         \left(\kappa - \lambda_2 - i 
        e^{- \kappa \ell}\left(\kappa+\lambda_2 
        \right)\right)\ ,
        }
        \\
        N_-(\kappa)=& N_-^{\mathrm{sm}}(\kappa) +
        N_-^{\mathrm{po}}(\kappa) \nonumber\\
        N_-^{\mathrm{sm}}(\kappa)=&    N_{-,0} - 
        \frac{\pi - 4 \arctan(e^{-\kappa \ell})}{2 \pi}
        \nonumber\\
        &-
        \frac{
            \arctan
                \left( 
                \frac{\lambda_1}{\kappa} \cosh(\kappa \ell)
                -\sinh{\kappa \ell}\right)
            +
            \arctan
                \left( 
                \frac{\lambda_2}{\kappa} \cosh(\kappa \ell)
                -\sinh{\kappa \ell}
            \right)}{\pi}
        \\
        N_{-,0}=& 
        \begin{cases}
            1.5  \qquad \qquad& 
            \text{if \(\lambda_1>0\) and \(\lambda_2>0\) 
            and \(\ell > \frac{1}{\lambda_1} +
            \frac{1}{\lambda_2}\)}\\
            \\
            0.5 
             & 
             \parbox{0.4\textwidth}{
             \text{if 
             \(\lambda_1>0\) and 
             \(\lambda_2>0\) and 
             \(\ell \le \frac{1}{\lambda_1} +
             \frac{1}{\lambda_2}\)},\\ 
             \text{or 
             if \(\lambda_1>0\) and 
             \(\lambda_2=0\), 
             or if \(\lambda_1=0\) and
             \(\lambda_2>0\)},\\
             or if \(\lambda_1\lambda_2<0\)
             and  \(\ell > \frac{1}{\lambda_1} +
            \frac{1}{\lambda_2}\)
             }
             \\
             \\
             -0.5 
             & 
             \parbox{0.4\textwidth}{
             \text{ 
             if \(\lambda_1\le 0\) and 
             \(\lambda_2\le 0\),} 
             \\
             \text{
             or if
             \(\lambda_1\lambda_2<0\)
             and  \(\ell \le \frac{1}{\lambda_1} +
            \frac{1}{\lambda_2}\)
             }}
             \\
            %0 &
            %\text{if   \(\lambda_1 \neq 0\)
            %and \(\lambda_2 =0\),
            %or if \(\lambda_2 \neq 0\)
            %and \(\lambda_1 =0\)}
            %\\
            %\frac{1}{2}&
            %\text{if 
            %\(\lambda_1\lambda_2 \neq 0\) and
            %\(\ell< \frac{1}{\lambda_1}
            %+\frac{1}{\lambda_2}\)}
            %\\
            %-\frac{1}{2}&
            %\text{if 
            %% \(\lambda_1\lambda_2 \neq 0\) and
            %\(\ell\ge \frac{1}{\lambda_1} +
            %\frac{1}{\lambda_2}\),
            %or if
            % \(\lambda_1=\lambda_2=0\).
            %}
        \end{cases}       
        \\
        N_-^{\mathrm{po}}=&-
        \lim_{\epsilon\to 0^+}
        \sum_{n=1}^{\infty}
        \frac{(-1)^n e^{-2 \epsilon n}}{n \pi}
        \mathrm{Im}
        \left(
        \frac{
            \left(
                \kappa - \lambda_1 + i 
                e^{- \kappa \ell}\left(\kappa+\lambda_1 
                \right)
            \right)
            \left(\kappa - \lambda_2 + i 
                e^{- \kappa \ell}
                \left(\kappa+\lambda_2 
            \right)\right)
        }{
        \left(\kappa - \lambda_1 - i 
        e^{- \kappa \ell}\left(\kappa+\lambda_1 
        \right)\right)
         \left(\kappa - \lambda_2 - i 
        e^{- \kappa \ell}\left(\kappa+\lambda_2 
        \right)\right)}\right)^n .
    \end{align}  
\end{subequations}
It is straightforward to see 
that the total number of eigenvalues 
in the negative spectrum is
\(N_{-,0}+ \frac{1}{2}\).
One can also check that \(E=0\) is an eigenvalue
if
\(\lambda_1 + \lambda_2= \ell \lambda_1 \lambda_2 \).
Figure~\ref{fig:robin-interval-counting} 
shows the exact 
counting functions for the 
negative and positive spectrum and 
compares this to the 
smooth part of the trace 
formula and the full trace formula with a 
cut-off for the infinite
periodic orbit sum.

\subsection{Star with 
\texorpdfstring{$\delta$}{delta}-type matching 
conditions at the centre}

\begin{figure*}[t]
\centering
\begin{tikzpicture}[
  star exact/.style={black,very thick},
  star smooth/.style={black!55,densely dashed,thick},
  star one/.style={blue!75!black,thick},
  star five/.style={orange!90!black,thick},
  star ten/.style={teal!75!black,thick}
]
% Negative-energy table:
% A=sum(tanh(kappa*l_e)-lambda/kappa), B=sum(sech(kappa*l_e)).
% The three truncations add sum_{n=1}^M (-1)^{n+1} Im(rho^n)/(pi*n),
% with rho=(A+iB)/(A-iB), to 1/2+atan(A/B)/pi.
\pgfplotstableread{
x smooth one five ten
0.0000000 0.0000000 0.0000000 0.0000000 0.0000000
0.0081250 0.0025863 -0.0025860 -0.0025829 0.0025738
0.0162500 0.0051726 -0.0051708 -0.0051453 0.0050730
0.0243750 0.0077590 -0.0077529 -0.0076671 0.0074253
0.0325000 0.0103456 -0.0103310 -0.0101284 0.0095624
0.0406250 0.0129324 -0.0129039 -0.0125095 0.0114223
0.0487500 0.0155194 -0.0154703 -0.0147917 0.0129509
0.0568750 0.0181068 -0.0180287 -0.0169568 0.0141034
0.0650000 0.0206945 -0.0205780 -0.0189875 0.0148460
0.0731250 0.0232827 -0.0231168 -0.0208676 0.0151565
0.0812500 0.0258714 -0.0256438 -0.0225819 0.0150252
0.0893750 0.0284606 -0.0281577 -0.0241166 0.0144551
0.0975000 0.0310505 -0.0306573 -0.0254592 0.0134618
0.1056250 0.0336411 -0.0331412 -0.0265985 0.0120733
0.1137500 0.0362325 -0.0356082 -0.0275250 0.0103288
0.1218750 0.0388248 -0.0380570 -0.0282309 0.0082783
0.1300000 0.0414181 -0.0404863 -0.0287097 0.0059803
0.1381250 0.0440125 -0.0428948 -0.0289571 0.0035012
0.1462500 0.0466080 -0.0452814 -0.0289701 0.0009127
0.1543750 0.0492049 -0.0476447 -0.0287479 -0.0017102
0.1625000 0.0518032 -0.0499835 -0.0282912 -0.0042909
0.1706250 0.0544031 -0.0522965 -0.0276026 -0.0067536
0.1787500 0.0570046 -0.0545826 -0.0266866 -0.0090258
0.1868750 0.0596080 -0.0568404 -0.0255493 -0.0110396
0.1950000 0.0622134 -0.0590688 -0.0241987 -0.0127347
0.2031250 0.0648209 -0.0612664 -0.0226444 -0.0140594
0.2112500 0.0674308 -0.0634321 -0.0208976 -0.0149724
0.2193750 0.0700432 -0.0655647 -0.0189711 -0.0154441
0.2275000 0.0726582 -0.0676629 -0.0168793 -0.0154578
0.2356250 0.0752762 -0.0697254 -0.0146378 -0.0150098
0.2437500 0.0778973 -0.0717511 -0.0122637 -0.0141101
0.2518750 0.0805217 -0.0737387 -0.0097750 -0.0127819
0.2600000 0.0831496 -0.0756870 -0.0071911 -0.0110615
0.2681250 0.0857814 -0.0775947 -0.0045321 -0.0089971
0.2762500 0.0884173 -0.0794606 -0.0018190 -0.0066475
0.2843750 0.0910575 -0.0812834 0.0009266 -0.0040810
0.2925000 0.0937023 -0.0830619 0.0036823 -0.0013731
0.3006250 0.0963520 -0.0847947 0.0064257 0.0013955
0.3087500 0.0990070 -0.0864805 0.0091339 0.0041410
0.3168750 0.1016675 -0.0881181 0.0117841 0.0067791
0.3250000 0.1043339 -0.0897061 0.0143535 0.0092274
0.3331250 0.1070065 -0.0912432 0.0168197 0.0114079
0.3412500 0.1096857 -0.0927279 0.0191605 0.0132495
0.3493750 0.1123718 -0.0941589 0.0213544 0.0146901
0.3575000 0.1150653 -0.0955347 0.0233808 0.0156787
0.3656250 0.1177665 -0.0968540 0.0252198 0.0161776
0.3737500 0.1204759 -0.0981151 0.0268528 0.0161634
0.3818750 0.1231939 -0.0993165 0.0282623 0.0156282
0.3900000 0.1259209 -0.1004568 0.0294323 0.0145806
0.3981250 0.1286575 -0.1015342 0.0303483 0.0130456
0.4062500 0.1314040 -0.1025471 0.0309978 0.0110644
0.4143750 0.1341611 -0.1034938 0.0313698 0.0086939
0.4225000 0.1369291 -0.1043725 0.0314556 0.0060049
0.4306250 0.1397087 -0.1051815 0.0312487 0.0030809
0.4387500 0.1425003 -0.1059188 0.0307447 0.0000155
0.4468750 0.1453046 -0.1065825 0.0299419 -0.0030901
0.4550000 0.1481221 -0.1071705 0.0288410 -0.0061302
0.4631250 0.1509534 -0.1076809 0.0274453 -0.0089978
0.4712500 0.1537991 -0.1081113 0.0257609 -0.0115882
0.4793750 0.1566599 -0.1084597 0.0237968 -0.0138029
0.4875000 0.1595363 -0.1087236 0.0215648 -0.0155527
0.4956250 0.1624292 -0.1089006 0.0190797 -0.0167617
0.5037500 0.1653391 -0.1089882 0.0163592 -0.0173708
0.5118750 0.1682668 -0.1089838 0.0134240 -0.0173402
0.5200000 0.1712130 -0.1088847 0.0102978 -0.0166521
0.5281250 0.1741784 -0.1086880 0.0070072 -0.0153127
0.5362500 0.1771637 -0.1083908 0.0035816 -0.0133532
0.5443750 0.1801699 -0.1079900 0.0000532 -0.0108304
0.5525000 0.1831976 -0.1074824 -0.0035432 -0.0078257
0.5606250 0.1862477 -0.1068647 -0.0071704 -0.0044437
0.5687500 0.1893210 -0.1061334 -0.0107888 -0.0008095
0.5768750 0.1924184 -0.1052850 -0.0143570 0.0029347
0.5850000 0.1955407 -0.1043155 -0.0178316 0.0066346
0.5931250 0.1986889 -0.1032212 -0.0211683 0.0101293
0.6012500 0.2018639 -0.1019980 -0.0243213 0.0132576
0.6093750 0.2050665 -0.1006415 -0.0272447 0.0158652
0.6175000 0.2082978 -0.0991475 -0.0298923 0.0178118
0.6256250 0.2115587 -0.0975113 -0.0322186 0.0189789
0.6337500 0.2148502 -0.0957282 -0.0341790 0.0192770
0.6418750 0.2181734 -0.0937933 -0.0357310 0.0186521
0.6500000 0.2215291 -0.0917012 -0.0368344 0.0170918
0.6581250 0.2249185 -0.0894469 -0.0374524 0.0146293
0.6662500 0.2283427 -0.0870247 -0.0375523 0.0113460
0.6743750 0.2318026 -0.0844289 -0.0371064 0.0073719
0.6825000 0.2352995 -0.0816535 -0.0360930 0.0028832
0.6906250 0.2388343 -0.0786925 -0.0344971 -0.0019027
0.6987500 0.2424083 -0.0755396 -0.0323118 -0.0067351
0.7068750 0.2460224 -0.0721881 -0.0295385 -0.0113409
0.7150000 0.2496780 -0.0686313 -0.0261886 -0.0154382
0.7231250 0.2533760 -0.0648623 -0.0222841 -0.0187524
0.7312500 0.2571177 -0.0608739 -0.0178580 -0.0210338
0.7393750 0.2609042 -0.0566589 -0.0129557 -0.0220758
0.7475000 0.2647367 -0.0522096 -0.0076350 -0.0217339
0.7556250 0.2686164 -0.0475184 -0.0019670 -0.0199418
0.7637500 0.2725443 -0.0425775 0.0039642 -0.0167256
0.7718750 0.2765217 -0.0373788 0.0100613 -0.0122127
0.7800000 0.2805497 -0.0319141 0.0162144 -0.0066354
0.7881250 0.2846295 -0.0261753 0.0223015 -0.0003265
0.7962500 0.2887621 -0.0201538 0.0281898 0.0062930
0.8043750 0.2929487 -0.0138414 0.0337372 0.0127358
0.8125000 0.2971904 -0.0072294 0.0387946 0.0184783
0.8206250 0.3014883 -0.0003094 0.0432085 0.0229994
0.8287500 0.3058433 0.0069271 0.0468241 0.0258244
0.8368750 0.3102565 0.0144886 0.0494890 0.0265735
0.8450000 0.3147288 0.0223834 0.0510578 0.0250084
0.8531250 0.3192611 0.0306196 0.0513968 0.0210749
0.8612500 0.3238544 0.0392054 0.0503896 0.0149341
0.8693750 0.3285094 0.0481484 0.0479427 0.0069783
0.8775000 0.3332269 0.0574560 0.0439918 -0.0021737
0.8856250 0.3380075 0.0671353 0.0385079 -0.0117058
0.8937500 0.3428518 0.0771930 0.0315039 -0.0206605
0.9018750 0.3477604 0.0876350 0.0230406 -0.0280206
0.9100000 0.3527336 0.0984669 0.0132320 -0.0328121
0.9181250 0.3577719 0.1096935 0.0022506 -0.0342222
0.9262500 0.3628753 0.1213187 -0.0096693 -0.0317203
0.9343750 0.3680441 0.1333459 -0.0222294 -0.0251682
0.9425000 0.3732781 0.1457771 -0.0350661 -0.0149030
0.9506250 0.3785773 0.1586137 -0.0477531 -0.0017764
0.9587500 0.3839413 0.1718556 -0.0598045 0.0128644
0.9668750 0.3893698 0.1855018 -0.0706820 0.0272646
0.9750000 0.3948620 0.1995497 -0.0798037 0.0394219
0.9831250 0.4004174 0.2139955 -0.0865568 0.0473127
0.9912500 0.4060349 0.2288339 -0.0903124 0.0491681
0.9993750 0.4117135 0.2440579 -0.0904428 0.0437723
1.0075000 0.4174519 0.2596590 -0.0863421 0.0307475
1.0156250 0.4232487 0.2756271 -0.0774467 0.0107834
1.0237500 0.4291023 0.2919502 -0.0632587 -0.0142327
1.0318750 0.4350108 0.3086145 -0.0433678 -0.0412184
1.0400000 0.4409722 0.3256046 -0.0174735 -0.0660587
1.0481250 0.4469844 0.3429031 0.0145953 -0.0839303
1.0562500 0.4530449 0.3604910 0.0528633 -0.0897697
1.0643750 0.4591511 0.3783473 0.0971965 -0.0788431
1.0725000 0.4653004 0.3964496 0.1472943 -0.0473508
1.0806250 0.4714897 0.4147736 0.2026882 0.0070105
1.0887500 0.4777160 0.4332935 0.2627466 0.0846121
1.0968750 0.4839760 0.4519820 0.3266867 0.1836584
1.1050000 0.4902661 0.4708106 0.3935929 0.3002046
1.1131250 0.4965830 0.4897495 0.4624419 0.4284448
1.1212500 0.5029228 0.5087680 0.5321326 0.5612522
1.1293750 0.5092817 0.5278345 0.6015215 0.6909092
1.1375000 0.5156557 0.5469167 0.6694595 0.8099371
1.1456250 0.5220409 0.5659819 0.7348310 0.9119139
1.1537500 0.5284331 0.5849972 0.7965918 0.9921654
1.1618750 0.5348281 0.6039296 0.8538046 1.0482345
1.1700000 0.5412217 0.6227464 0.9056696 1.0800635
1.1781250 0.5476097 0.6414154 0.9515508 1.0898682
1.1862500 0.5539879 0.6599049 0.9909933 1.0817317
1.1943750 0.5603521 0.6781841 1.0237346 1.0609832
1.2025000 0.5666980 0.6962234 1.0497066 1.0334613
1.2106250 0.5730215 0.7139943 1.0690297 1.0047705
1.2187500 0.5793186 0.7314698 1.0820003 0.9796363
1.2268750 0.5855852 0.7486244 1.0890701 0.9614402
1.2350000 0.5918176 0.7654346 1.0908222 0.9519840
1.2431250 0.5980118 0.7818783 1.0879410 0.9514919
1.2512500 0.6041644 0.7979356 1.0811823 0.9588240
1.2593750 0.6102718 0.8135887 1.0713409 0.9718464
1.2675000 0.6163306 0.8288216 1.0592203 0.9878840
1.2756250 0.6223378 0.8436206 1.0456043 1.0041826
1.2837500 0.6282902 0.8579739 1.0312317 1.0183134
1.2918750 0.6341851 0.8718718 1.0167755 1.0284700
1.3000000 0.6400197 0.8853068 1.0028270 1.0336344
1.3081250 0.6457917 0.8982732 0.9898845 1.0336078
1.3162500 0.6514988 0.9107673 0.9783466 1.0289242
1.3243750 0.6571388 0.9227872 0.9685111 1.0206766
1.3325000 0.6627099 0.9343328 0.9605766 1.0102957
1.3406250 0.6682104 0.9454056 0.9546487 0.9993173
1.3487500 0.6736387 0.9560086 0.9507485 0.9891726
1.3568750 0.6789936 0.9661462 0.9488230 0.9810238
1.3650000 0.6842738 0.9758243 0.9487569 0.9756598
1.3731250 0.6894783 0.9850497 0.9503853 0.9734535
1.3812500 0.6946064 0.9938305 0.9535058 0.9743754
1.3893750 0.6996574 1.0021756 0.9578909 0.9780529
1.3975000 0.7046307 1.0100948 0.9632989 0.9838583
1.4056250 0.7095260 1.0175985 0.9694836 0.9910118
1.4137500 0.7143431 1.0246979 0.9762035 0.9986839
1.4218750 0.7190819 1.0314044 0.9832281 1.0060869
1.4300000 0.7237424 1.0377301 0.9903442 1.0125466
1.4381250 0.7283248 1.0436873 0.9973597 1.0175512
1.4462500 0.7328293 1.0492885 1.0041065 1.0207768
1.4543750 0.7372563 1.0545463 1.0104420 1.0220900
1.4625000 0.7416062 1.0594735 1.0162500 1.0215337
1.4706250 0.7458796 1.0640828 1.0214397 1.0192984
1.4787500 0.7500770 1.0683869 1.0259455 1.0156863
1.4868750 0.7541993 1.0723983 1.0297244 1.0110716
1.4950000 0.7582470 1.0761296 1.0327547 1.0058618
1.5031250 0.7622211 1.0795930 1.0350332 1.0004626
1.5112500 0.7661223 1.0828004 1.0365732 0.9952486
1.5193750 0.7699517 1.0857637 1.0374016 0.9905419
1.5275000 0.7737100 1.0884943 1.0375564 0.9865974
1.5356250 0.7773985 1.0910033 1.0370848 0.9835952
1.5437500 0.7810179 1.0933018 1.0360405 0.9816401
1.5518750 0.7845694 1.0954001 1.0344819 0.9807649
1.5600000 0.7880541 1.0973085 1.0324701 0.9809392
1.5681250 0.7914730 1.0990368 1.0300676 0.9820790
1.5762500 0.7948272 1.1005944 1.0273368 0.9840592
1.5843750 0.7981178 1.1019906 1.0243388 0.9867258
1.5925000 0.8013460 1.1032340 1.0211323 0.9899076
1.6006250 0.8045128 1.1043331 1.0177733 0.9934274
1.6087500 0.8076194 1.1052960 1.0143140 0.9971109
1.6168750 0.8106669 1.1061303 1.0108029 1.0007949
1.6250000 0.8136564 1.1068436 1.0072841 1.0043329
1.6331250 0.8165890 1.1074427 1.0037974 1.0075992
1.6412500 0.8194658 1.1079345 1.0003780 1.0104915
1.6493750 0.8222880 1.1083253 0.9970571 1.0129318
1.6575000 0.8250565 1.1086214 0.9938613 1.0148666
1.6656250 0.8277726 1.1088284 0.9908132 1.0162652
1.6737500 0.8304372 1.1089520 0.9879316 1.0171182
1.6818750 0.8330514 1.1089973 0.9852316 1.0174348
1.6900000 0.8356162 1.1089695 0.9827247 1.0172402
1.6981250 0.8381328 1.1088732 0.9804197 1.0165727
1.7062500 0.8406020 1.1087129 0.9783223 1.0154805
1.7143750 0.8430248 1.1084928 0.9764357 1.0140194
1.7225000 0.8454023 1.1082171 0.9747608 1.0122496
1.7306250 0.8477354 1.1078895 0.9732965 1.0102336
1.7387500 0.8500251 1.1075137 0.9720402 1.0080345
1.7468750 0.8522722 1.1070930 0.9709874 1.0057136
1.7550000 0.8544777 1.1066307 0.9701327 1.0033292
1.7631250 0.8566425 1.1061299 0.9694693 1.0009359
1.7712500 0.8587674 1.1055934 0.9689897 0.9985829
1.7793750 0.8608534 1.1050239 0.9686857 0.9963143
1.7875000 0.8629011 1.1044241 0.9685486 0.9941682
1.7956250 0.8649116 1.1037963 0.9685692 0.9921766
1.8037500 0.8668855 1.1031428 0.9687380 0.9903658
1.8118750 0.8688236 1.1024658 0.9690456 0.9887560
1.8200000 0.8707268 1.1017672 0.9694823 0.9873621
1.8281250 0.8725958 1.1010491 0.9700384 0.9861939
1.8362500 0.8744312 1.1003132 0.9707046 0.9852563
1.8443750 0.8762339 1.0995612 0.9714715 0.9845500
1.8525000 0.8780045 1.0987947 0.9723300 0.9840720
1.8606250 0.8797438 1.0980152 0.9732713 0.9838161
1.8687500 0.8814523 1.0972240 0.9742868 0.9837731
1.8768750 0.8831308 1.0964225 0.9753685 0.9839319
1.8850000 0.8847799 1.0956120 0.9765083 0.9842791
1.8931250 0.8864001 1.0947936 0.9776989 0.9848001
1.9012500 0.8879922 1.0939684 0.9789332 0.9854795
1.9093750 0.8895568 1.0931374 0.9802044 0.9863008
1.9175000 0.8910943 1.0923015 0.9815061 0.9872473
1.9256250 0.8926054 1.0914618 0.9828325 0.9883024
1.9337500 0.8940906 1.0906189 0.9841780 0.9894494
1.9418750 0.8955505 1.0897737 0.9855374 0.9906721
1.9500000 0.8969856 1.0889270 0.9869057 0.9919548
1.9581250 0.8983964 1.0880794 0.9882787 0.9932824
1.9662500 0.8997835 1.0872315 0.9896520 0.9946407
1.9743750 0.9011472 1.0863840 0.9910219 0.9960163
1.9825000 0.9024882 1.0855374 0.9923849 0.9973967
1.9906250 0.9038068 1.0846922 0.9937379 0.9987705
1.9987500 0.9051035 1.0838489 0.9950778 1.0001273
2.0068750 0.9063788 1.0830080 0.9964021 1.0014574
2.0150000 0.9076331 1.0821699 0.9977084 1.0027526
2.0231250 0.9088669 1.0813350 0.9989946 1.0040051
2.0312500 0.9100805 1.0805035 1.0002588 1.0052086
2.0393750 0.9112743 1.0796760 1.0014993 1.0063573
2.0475000 0.9124488 1.0788526 1.0027146 1.0074465
2.0556250 0.9136043 1.0780336 1.0039035 1.0084723
2.0637500 0.9147413 1.0772194 1.0050648 1.0094315
2.0718750 0.9158600 1.0764101 1.0061977 1.0103217
2.0800000 0.9169609 1.0756060 1.0073013 1.0111411
2.0881250 0.9180442 1.0748072 1.0083750 1.0118886
2.0962500 0.9191104 1.0740141 1.0094183 1.0125636
2.1043750 0.9201598 1.0732266 1.0104309 1.0131660
2.1125000 0.9211927 1.0724450 1.0114123 1.0136963
2.1206250 0.9222094 1.0716695 1.0123626 1.0141553
2.1287500 0.9232102 1.0709001 1.0132815 1.0145441
2.1368750 0.9241955 1.0701369 1.0141692 1.0148642
2.1450000 0.9251655 1.0693801 1.0150256 1.0151175
2.1531250 0.9261206 1.0686298 1.0158510 1.0153060
2.1612500 0.9270609 1.0678860 1.0166456 1.0154318
2.1693750 0.9279869 1.0671487 1.0174097 1.0154974
2.1775000 0.9288987 1.0664182 1.0181435 1.0155054
2.1856250 0.9297967 1.0656943 1.0188475 1.0154583
2.1937500 0.9306810 1.0649772 1.0195221 1.0153588
2.2018750 0.9315520 1.0642668 1.0201678 1.0152098
2.2100000 0.9324098 1.0635633 1.0207850 1.0150140
2.2181250 0.9332548 1.0628665 1.0213743 1.0147743
2.2262500 0.9340872 1.0621766 1.0219361 1.0144935
2.2343750 0.9349072 1.0614936 1.0224711 1.0141743
2.2425000 0.9357150 1.0608174 1.0229798 1.0138196
2.2506250 0.9365109 1.0601481 1.0234629 1.0134321
2.2587500 0.9372950 1.0594856 1.0239208 1.0130143
2.2668750 0.9380676 1.0588300 1.0243543 1.0125690
2.2750000 0.9388289 1.0581811 1.0247639 1.0120986
2.2831250 0.9395790 1.0575391 1.0251502 1.0116055
2.2912500 0.9403183 1.0569039 1.0255140 1.0110922
2.2993750 0.9410468 1.0562754 1.0258557 1.0105610
2.3075000 0.9417648 1.0556536 1.0261761 1.0100139
2.3156250 0.9424725 1.0550385 1.0264756 1.0094531
2.3237500 0.9431700 1.0544300 1.0267551 1.0088806
2.3318750 0.9438575 1.0538282 1.0270149 1.0082984
2.3400000 0.9445352 1.0532330 1.0272559 1.0077081
2.3481250 0.9452033 1.0526443 1.0274784 1.0071115
2.3562500 0.9458619 1.0520621 1.0276832 1.0065103
2.3643750 0.9465112 1.0514863 1.0278709 1.0059059
2.3725000 0.9471513 1.0509170 1.0280419 1.0052998
2.3806250 0.9477824 1.0503540 1.0281968 1.0046933
2.3887500 0.9484047 1.0497973 1.0283363 1.0040878
2.3968750 0.9490183 1.0492468 1.0284608 1.0034843
2.4050000 0.9496234 1.0487026 1.0285708 1.0028840
2.4131250 0.9502201 1.0481645 1.0286669 1.0022878
2.4212500 0.9508085 1.0476326 1.0287496 1.0016968
2.4293750 0.9513887 1.0471067 1.0288194 1.0011117
2.4375000 0.9519610 1.0465867 1.0288767 1.0005334
2.4456250 0.9525255 1.0460727 1.0289221 0.9999626
2.4537500 0.9530822 1.0455646 1.0289560 0.9994000
2.4618750 0.9536313 1.0450623 1.0289788 0.9988461
2.4700000 0.9541729 1.0445658 1.0289909 0.9983015
2.4781250 0.9547072 1.0440750 1.0289929 0.9977667
2.4862500 0.9552343 1.0435898 1.0289851 0.9972421
2.4943750 0.9557542 1.0431103 1.0289679 0.9967281
2.5025000 0.9562672 1.0426363 1.0289416 0.9962250
2.5106250 0.9567733 1.0421677 1.0289068 0.9957331
2.5187500 0.9572726 1.0417046 1.0288637 0.9952527
2.5268750 0.9577652 1.0412469 1.0288127 0.9947840
2.5350000 0.9582513 1.0407945 1.0287542 0.9943271
2.5431250 0.9587309 1.0403473 1.0286885 0.9938821
2.5512500 0.9592041 1.0399053 1.0286158 0.9934493
2.5593750 0.9596711 1.0394685 1.0285366 0.9930286
2.5675000 0.9601320 1.0390367 1.0284511 0.9926201
2.5756250 0.9605868 1.0386100 1.0283596 0.9922238
2.5837500 0.9610356 1.0381882 1.0282625 0.9918397
2.5918750 0.9614786 1.0377714 1.0281599 0.9914678
2.6000000 0.9619158 1.0373594 1.0280522 0.9911080
}\starNegativeData

% Positive-energy table:
% The smooth term is L*k/pi-atan(k/lambda)/pi.
% The three truncations add sum_{n=1}^M Im tr(R(k)^n)/(pi*n), where
% R(k)=diag(exp(2*i*k*l_e))*(2*k*J/(3*(k-i*lambda))-I)
% and J is the 3-by-3 all-ones matrix.
\pgfplotstableread{
x smooth one five ten
0.0000000 0.0000000 0.0000000 0.0000000 0.0000000
0.0082813 0.0082936 -0.0082921 -0.0082713 0.0082121
0.0165625 0.0165876 -0.0165757 -0.0164098 0.0159421
0.0248438 0.0248823 -0.0248422 -0.0242848 0.0227406
0.0331250 0.0331781 -0.0330830 -0.0317709 0.0282216
0.0414063 0.0414753 -0.0412896 -0.0387493 0.0320884
0.0496875 0.0497744 -0.0494535 -0.0451107 0.0341531
0.0579687 0.0580756 -0.0575662 -0.0507570 0.0343486
0.0662500 0.0663793 -0.0656192 -0.0556030 0.0327323
0.0745313 0.0746859 -0.0736042 -0.0595782 0.0294804
0.0828125 0.0829957 -0.0815128 -0.0626278 0.0248745
0.0910938 0.0913090 -0.0893366 -0.0647137 0.0192809
0.0993750 0.0996263 -0.0970674 -0.0658154 0.0131236
0.1076563 0.1079478 -0.1046968 -0.0659299 0.0068549
0.1159375 0.1162739 -0.1122169 -0.0650723 0.0009226
0.1242188 0.1246050 -0.1196194 -0.0632749 -0.0042601
0.1325000 0.1329413 -0.1268964 -0.0605868 -0.0083434
0.1407812 0.1412832 -0.1340398 -0.0570731 -0.0110634
0.1490625 0.1496310 -0.1410418 -0.0528135 -0.0122587
0.1573438 0.1579850 -0.1478947 -0.0479005 -0.0118793
0.1656250 0.1663456 -0.1545907 -0.0424383 -0.0099872
0.1739063 0.1747130 -0.1611223 -0.0365400 -0.0067484
0.1821875 0.1830876 -0.1674819 -0.0303264 -0.0024188
0.1904688 0.1914696 -0.1736620 -0.0239228 0.0026778
0.1987500 0.1998594 -0.1796555 -0.0174574 0.0081745
0.2070312 0.2082572 -0.1854552 -0.0110583 0.0136903
0.2153125 0.2166633 -0.1910539 -0.0048516 0.0188573
0.2235938 0.2250780 -0.1964448 0.0010414 0.0233485
0.2318750 0.2335015 -0.2016209 0.0065059 0.0268999
0.2401563 0.2419342 -0.2065757 0.0114365 0.0293276
0.2484375 0.2503762 -0.2113024 0.0157385 0.0305391
0.2567187 0.2588279 -0.2157949 0.0193298 0.0305358
0.2650000 0.2672894 -0.2200466 0.0221428 0.0294090
0.2732813 0.2757610 -0.2240515 0.0241249 0.0273284
0.2815625 0.2842429 -0.2278036 0.0252402 0.0245251
0.2898438 0.2927354 -0.2312970 0.0254698 0.0212694
0.2981250 0.3012387 -0.2345261 0.0248117 0.0178465
0.3064062 0.3097530 -0.2374852 0.0232816 0.0145317
0.3146875 0.3182784 -0.2401691 0.0209119 0.0115663
0.3229688 0.3268152 -0.2425725 0.0177512 0.0091380
0.3312500 0.3353636 -0.2446903 0.0138634 0.0073655
0.3395313 0.3439237 -0.2465177 0.0093263 0.0062897
0.3478125 0.3524957 -0.2480500 0.0042303 0.0058720
0.3560938 0.3610798 -0.2492826 -0.0013240 0.0059997
0.3643750 0.3696761 -0.2502111 -0.0072269 0.0064980
0.3726563 0.3782849 -0.2508315 -0.0133626 0.0071479
0.3809375 0.3869062 -0.2511396 -0.0196108 0.0077085
0.3892188 0.3955402 -0.2511317 -0.0258497 0.0079404
0.3975000 0.4041869 -0.2508041 -0.0319578 0.0076312
0.4057813 0.4128467 -0.2501534 -0.0378167 0.0066178
0.4140625 0.4215195 -0.2491763 -0.0433133 0.0048048
0.4223438 0.4302054 -0.2478698 -0.0483419 0.0021779
0.4306250 0.4389047 -0.2462309 -0.0528065 -0.0011900
0.4389062 0.4476173 -0.2442571 -0.0566225 -0.0051405
0.4471875 0.4563434 -0.2419457 -0.0597188 -0.0094394
0.4554688 0.4650830 -0.2392946 -0.0620385 -0.0137931
0.4637500 0.4738363 -0.2363016 -0.0635406 -0.0178715
0.4720313 0.4826033 -0.2329648 -0.0642007 -0.0213358
0.4803125 0.4913841 -0.2292825 -0.0640115 -0.0238676
0.4885938 0.5001787 -0.2252533 -0.0629828 -0.0251991
0.4968750 0.5089873 -0.2208757 -0.0611414 -0.0251399
0.5051562 0.5178097 -0.2161487 -0.0585307 -0.0235990
0.5134375 0.5266462 -0.2110714 -0.0552098 -0.0206005
0.5217188 0.5354967 -0.2056431 -0.0512521 -0.0162895
0.5300000 0.5443613 -0.1998632 -0.0467441 -0.0109296
0.5382813 0.5532400 -0.1937315 -0.0417834 -0.0048896
0.5465625 0.5621328 -0.1872479 -0.0364768 0.0013787
0.5548438 0.5710398 -0.1804123 -0.0309382 0.0073708
0.5631250 0.5799609 -0.1732252 -0.0252860 0.0125660
0.5714063 0.5888962 -0.1656870 -0.0196407 0.0164678
0.5796875 0.5978457 -0.1577984 -0.0141223 0.0186445
0.5879688 0.6068094 -0.1495602 -0.0088476 0.0187678
0.5962500 0.6157872 -0.1409735 -0.0039279 0.0166459
0.6045313 0.6247792 -0.1320396 0.0005338 0.0122479
0.6128125 0.6337854 -0.1227599 0.0044455 0.0057179
0.6210938 0.6428056 -0.1131360 0.0077276 -0.0026236
0.6293750 0.6518401 -0.1031698 0.0103158 -0.0122908
0.6376563 0.6608886 -0.0928633 0.0121625 -0.0226575
0.6459375 0.6699512 -0.0822187 0.0132382 -0.0329934
0.6542188 0.6790278 -0.0712384 0.0135331 -0.0425106
0.6625000 0.6881184 -0.0599250 0.0130575 -0.0504174
0.6707812 0.6972230 -0.0482810 0.0118427 -0.0559753
0.6790625 0.7063415 -0.0363096 0.0099408 -0.0585565
0.6873438 0.7154739 -0.0240138 0.0074245 -0.0576961
0.6956250 0.7246202 -0.0113968 0.0043867 -0.0531368
0.7039063 0.7337802 0.0015379 0.0009393 -0.0448616
0.7121875 0.7429540 0.0147868 -0.0027885 -0.0331112
0.7204687 0.7521415 0.0283460 -0.0066512 -0.0183849
0.7287500 0.7613426 0.0422117 -0.0104897 -0.0014231
0.7370313 0.7705573 0.0563798 -0.0141335 0.0168269
0.7453125 0.7797855 0.0708460 -0.0174027 0.0352629
0.7535938 0.7890271 0.0856060 -0.0201118 0.0526923
0.7618750 0.7982821 0.1006552 -0.0220717 0.0679079
0.7701562 0.8075505 0.1159891 -0.0230931 0.0797688
0.7784375 0.8168321 0.1316026 -0.0229897 0.0872821
0.7867188 0.8261268 0.1474910 -0.0215812 0.0896813
0.7950000 0.8354347 0.1636492 -0.0186962 0.0864934
0.8032813 0.8447556 0.1800718 -0.0141754 0.0775930
0.8115625 0.8540894 0.1967536 -0.0078740 0.0632373
0.8198438 0.8634362 0.2136892 0.0003352 0.0440799
0.8281250 0.8727957 0.2308728 0.0105600 0.0211610
0.8364063 0.8821680 0.2482990 0.0228864 -0.0041257
0.8446875 0.8915529 0.2659617 0.0373773 -0.0300893
0.8529688 0.9009503 0.2838552 0.0540706 -0.0548176
0.8612500 0.9103602 0.3019735 0.0729788 -0.0762700
0.8695313 0.9197826 0.3203103 0.0940884 -0.0923817
0.8778125 0.9292172 0.3388596 0.1173595 -0.1011743
0.8860938 0.9386641 0.3576150 0.1427263 -0.1008649
0.8943750 0.9481231 0.3765701 0.1700978 -0.0899706
0.9026563 0.9575941 0.3957186 0.1993592 -0.0673980
0.9109375 0.9670772 0.4150538 0.2303732 -0.0325164
0.9192188 0.9765721 0.4345692 0.2629818 0.0147921
0.9275000 0.9860788 0.4542580 0.2970092 0.0741091
0.9357813 0.9955972 0.4741137 0.3322634 0.1444830
0.9440625 1.0051272 0.4941293 0.3685403 0.2244604
0.9523438 1.0146687 0.5142980 0.4056254 0.3121441
0.9606250 1.0242217 0.5346130 0.4432984 0.4052745
0.9689063 1.0337860 0.5550673 0.4813354 0.5013303
0.9771875 1.0433615 0.5756540 0.5195130 0.5976436
0.9854688 1.0529482 0.5963659 0.5576116 0.6915224
0.9937500 1.0625460 0.6171962 0.5954185 0.7803747
1.0020313 1.0721548 0.6381377 0.6327317 0.8618273
1.0103125 1.0817745 0.6591833 0.6693623 0.9338330
1.0185937 1.0914050 0.6803260 0.7051378 0.9947603
1.0268750 1.1010462 0.7015586 0.7399048 1.0434623
1.0351562 1.1106980 0.7228741 0.7735308 1.0793200
1.0434375 1.1203603 0.7442652 0.8059068 1.1022592
1.0517188 1.1300331 0.7657249 0.8369482 1.1127397
1.0600000 1.1397162 0.7872461 0.8665964 1.1117201
1.0682813 1.1494096 0.8088217 0.8948194 1.1005979
1.0765625 1.1591132 0.8304445 0.9216120 1.0811313
1.0848438 1.1688268 0.8521076 0.9469957 1.0553461
1.0931250 1.1785505 0.8738039 0.9710179 1.0254335
1.1014063 1.1882840 0.8955264 0.9937512 0.9936452
1.1096875 1.1980274 0.9172680 1.0152915 0.9621898
1.1179687 1.2077805 0.9390220 1.0357565 0.9331389
1.1262500 1.2175432 0.9607814 1.0552833 0.9083434
1.1345312 1.2273155 0.9825393 1.0740255 0.8893682
1.1428125 1.2370973 1.0042890 1.0921511 0.8774445
1.1510938 1.2468884 1.0260237 1.1098386 0.8734421
1.1593750 1.2566889 1.0477368 1.1272744 0.8778630
1.1676563 1.2664985 1.0694216 1.1446488 0.8908532
1.1759375 1.2763173 1.0910715 1.1621530 0.9122319
1.1842188 1.2861452 1.1126802 1.1799752 0.9415345
1.1925000 1.2959819 1.1342412 1.1982975 0.9780654
1.2007813 1.3058276 1.1557482 1.2172922 1.0209575
1.2090625 1.3156821 1.1771949 1.2371188 1.0692331
1.2173438 1.3255452 1.1985752 1.2579211 1.1218626
1.2256250 1.3354170 1.2198831 1.2798239 1.1778179
1.2339062 1.3452973 1.2411126 1.3029313 1.2361171
1.2421875 1.3551861 1.2622577 1.3273243 1.2958590
1.2504688 1.3650833 1.2833128 1.3530587 1.3562455
1.2587500 1.3749888 1.3042722 1.3801643 1.4165928
1.2670313 1.3849025 1.3251303 1.4086440 1.4763313
1.2753125 1.3948244 1.3458817 1.4384729 1.5349954
1.2835938 1.4047544 1.3665209 1.4695988 1.5922073
1.2918750 1.4146923 1.3870429 1.5019423 1.6476546
1.3001563 1.4246382 1.4074425 1.5353981 1.7010663
1.3084375 1.4345919 1.4277147 1.5698357 1.7521904
1.3167188 1.4445533 1.4478547 1.6051019 1.8007732
1.3250000 1.4545225 1.4678577 1.6410222 1.8465456
1.3332812 1.4644992 1.4877192 1.6774037 1.8892148
1.3415625 1.4744836 1.5074346 1.7140376 1.9284651
1.3498438 1.4844754 1.5269997 1.7507023 1.9639649
1.3581250 1.4944745 1.5464101 1.7871666 1.9953828
1.3664063 1.5044811 1.5656620 1.8231931 2.0224074
1.3746875 1.5144948 1.5847513 1.8585415 2.0447722
1.3829688 1.5245158 1.6036743 1.8929721 2.0622825
1.3912500 1.5345439 1.6224273 1.9262497 2.0748403
1.3995313 1.5445790 1.6410068 1.9581465 2.0824666
1.4078125 1.5546211 1.6594094 1.9884454 2.0853186
1.4160938 1.5646702 1.6776321 2.0169438 2.0836986
1.4243750 1.5747260 1.6956717 2.0434555 2.0780546
1.4326562 1.5847887 1.7135253 2.0678143 2.0689716
1.4409375 1.5948580 1.7311902 2.0898756 2.0571529
1.4492188 1.6049340 1.7486637 2.1095188 2.0433929
1.4575000 1.6150166 1.7659434 2.1266487 2.0285433
1.4657813 1.6251057 1.7830271 2.1411969 2.0134724
1.4740625 1.6352013 1.7999125 2.1531223 1.9990235
1.4823438 1.6453033 1.8165977 2.1624120 1.9859713
1.4906250 1.6554115 1.8330809 2.1690808 1.9749824
1.4989063 1.6655261 1.8493604 2.1731710 1.9665803
1.5071875 1.6756469 1.8654346 2.1747516 1.9611188
1.5154688 1.6857738 1.8813022 2.1739169 1.9587644
1.5237500 1.6959068 1.8969619 2.1707850 1.9594898
1.5320313 1.7060458 1.9124128 2.1654962 1.9630798
1.5403125 1.7161908 1.9276539 2.1582102 1.9691468
1.5485937 1.7263417 1.9426844 2.1491040 1.9771586
1.5568750 1.7364985 1.9575038 2.1383696 1.9864732
1.5651563 1.7466611 1.9721116 2.1262103 1.9963815
1.5734375 1.7568294 1.9865075 2.1128386 2.0061529
1.5817188 1.7670034 2.0006914 2.0984726 2.0150824
1.5900000 1.7771830 2.0146633 2.0833335 2.0225356
1.5982813 1.7873682 2.0284233 2.0676421 2.0279885
1.6065625 1.7975589 2.0419718 2.0516163 2.0310602
1.6148438 1.8077551 2.0553092 2.0354682 2.0315361
1.6231250 1.8179567 2.0684362 2.0194011 2.0293803
1.6314063 1.8281637 2.0813533 2.0036080 2.0247364
1.6396875 1.8383760 2.0940616 1.9882684 2.0179163
1.6479687 1.8485935 2.1065620 1.9735474 2.0093798
1.6562500 1.8588163 2.1188558 1.9595934 1.9997029
1.6645313 1.8690442 2.1309442 1.9465371 1.9895408
1.6728125 1.8792772 2.1428287 1.9344907 1.9795850
1.6810938 1.8895153 2.1545108 1.9235473 1.9705189
1.6893750 1.8997585 2.1659922 1.9137805 1.9629747
1.6976563 1.9100065 2.1772748 1.9052447 1.9574931
1.7059375 1.9202595 2.1883605 1.8979753 1.9544899
1.7142188 1.9305174 2.1992515 1.8919898 1.9542303
1.7225000 1.9407801 2.2099498 1.8872885 1.9568127
1.7307813 1.9510475 2.2204579 1.8838561 1.9621635
1.7390625 1.9613197 2.2307782 1.8816629 1.9700417
1.7473438 1.9715966 2.2409132 1.8806668 1.9800539
1.7556250 1.9818782 2.2508656 1.8808154 1.9916781
1.7639063 1.9921643 2.2606382 1.8820472 2.0042948
1.7721875 2.0024550 2.2702339 1.8842947 2.0172230
1.7804688 2.0127502 2.2796556 1.8874858 2.0297592
1.7887500 2.0230499 2.2889064 1.8915465 2.0412164
1.7970313 2.0333540 2.2979896 1.8964025 2.0509618
1.8053125 2.0436625 2.3069083 1.9019814 2.0584494
1.8135938 2.0539753 2.3156660 1.9082146 2.0632479
1.8218750 2.0642924 2.3242662 1.9150393 2.0650605
1.8301563 2.0746138 2.3327122 1.9223993 2.0637371
1.8384375 2.0849394 2.3410079 1.9302471 2.0592784
1.8467188 2.0952692 2.3491568 1.9385446 2.0518314
1.8550000 2.1056032 2.3571628 1.9472640 2.0416790
1.8632812 2.1159413 2.3650297 1.9563881 2.0292224
1.8715625 2.1262834 2.3727614 1.9659112 2.0149595
1.8798438 2.1366295 2.3803619 1.9758384 1.9994610
1.8881250 2.1469797 2.3878352 1.9861858 1.9833446
1.8964063 2.1573338 2.3951855 1.9969796 1.9672503
1.9046875 2.1676918 2.4024168 2.0082558 1.9518178
1.9129688 2.1780537 2.4095334 2.0200585 1.9376662
1.9212500 2.1884195 2.4165395 2.0324393 1.9253786
1.9295313 2.1987890 2.4234394 2.0454552 1.9154907
1.9378125 2.2091624 2.4302374 2.0591678 1.9084830
1.9460938 2.2195395 2.4369380 2.0736406 1.9047781
1.9543750 2.2299202 2.4435454 2.0889383 1.9047402
1.9626562 2.2403047 2.4500642 2.1051239 1.9086771
1.9709375 2.2506928 2.4564988 2.1222576 1.9168439
1.9792188 2.2610845 2.4628536 2.1403946 1.9294462
1.9875000 2.2714798 2.4691331 2.1595831 1.9466426
1.9957813 2.2818786 2.4753419 2.1798631 1.9685461
2.0040625 2.2922810 2.4814845 2.2012647 1.9952220
2.0123438 2.3026868 2.4875653 2.2238063 2.0266850
2.0206250 2.3130960 2.4935890 2.2474938 2.0628924
2.0289062 2.3235087 2.4995600 2.2723195 2.1037365
2.0371875 2.3339248 2.5054828 2.2982614 2.1490351
2.0454687 2.3443442 2.5113620 2.3252825 2.1985228
2.0537500 2.3547669 2.5172021 2.3533306 2.2518419
2.0620312 2.3651929 2.5230076 2.3823384 2.3085373
2.0703125 2.3756222 2.5287829 2.4122241 2.3680533
2.0785938 2.3860547 2.5345326 2.4428911 2.4297360
2.0868750 2.3964905 2.5402609 2.4742298 2.4928402
2.0951563 2.4069294 2.5459724 2.5061181 2.5565421
2.1034375 2.4173714 2.5516714 2.5384226 2.6199580
2.1117188 2.4278166 2.5573622 2.5710009 2.6821681
2.1200000 2.4382649 2.5630492 2.6037022 2.7422441
2.1282813 2.4487162 2.5687365 2.6363699 2.7992811
2.1365625 2.4591706 2.5744285 2.6688435 2.8524303
2.1448438 2.4696280 2.5801292 2.7009604 2.9009317
2.1531250 2.4800883 2.5858429 2.7325581 2.9441449
2.1614063 2.4905517 2.5915735 2.7634765 2.9815765
2.1696875 2.5010179 2.5973251 2.7935599 3.0129004
2.1779688 2.5114871 2.6031017 2.8226589 3.0379729
2.1862500 2.5219592 2.6089071 2.8506326 3.0568380
2.1945313 2.5324341 2.6147451 2.8773505 3.0697252
2.2028125 2.5429118 2.6206196 2.9026940 3.0770373
2.2110938 2.5533924 2.6265343 2.9265578 3.0793308
2.2193750 2.5638757 2.6324927 2.9488518 3.0772884
2.2276562 2.5743618 2.6384984 2.9695013 3.0716852
2.2359375 2.5848506 2.6445549 2.9884485 3.0633517
2.2442187 2.5953422 2.6506656 3.0056530 3.0531340
2.2525000 2.6058364 2.6568338 3.0210916 3.0418546
2.2607812 2.6163333 2.6630628 3.0347589 3.0302758
2.2690625 2.6268328 2.6693556 3.0466669 3.0190677
2.2773438 2.6373350 2.6757155 3.0568442 3.0087824
2.2856250 2.6478398 2.6821453 3.0653356 2.9998363
2.2939063 2.6583471 2.6886479 3.0722009 2.9925013
2.3021875 2.6688570 2.6952261 3.0775139 2.9869045
2.3104688 2.6793694 2.7018828 3.0813605 2.9830373
2.3187500 2.6898843 2.7086203 3.0838378 2.9807720
2.3270313 2.7004018 2.7154414 3.0850517 2.9798849
2.3353125 2.7109217 2.7223483 3.0851154 2.9800848
2.3435938 2.7214440 2.7293434 3.0841477 2.9810437
2.3518750 2.7319688 2.7364289 3.0822704 2.9824279
2.3601563 2.7424959 2.7436070 3.0796070 2.9839280
2.3684375 2.7530255 2.7508797 3.0762802 2.9852844
2.3767188 2.7635574 2.7582488 3.0724104 2.9863078
2.3850000 2.7740917 2.7657162 3.0681140 2.9868922
2.3932813 2.7846283 2.7732835 3.0635010 2.9870206
2.4015625 2.7951672 2.7809525 3.0586746 2.9867625
2.4098438 2.8057084 2.7887245 3.0537288 2.9862633
2.4181250 2.8162519 2.7966010 3.0487480 2.9857279
2.4264063 2.8267976 2.8045832 3.0438057 2.9853980
2.4346875 2.8373456 2.8126724 3.0389640 2.9855259
2.4429687 2.8478957 2.8208695 3.0342732 2.9863476
2.4512500 2.8584481 2.8291755 3.0297712 2.9880562
2.4595312 2.8690027 2.8375914 3.0254843 2.9907777
2.4678125 2.8795594 2.8461177 3.0214267 2.9945531
2.4760937 2.8901182 2.8547553 3.0176016 2.9993259
2.4843750 2.9006792 2.8635045 3.0140019 3.0049379
2.4926563 2.9112423 2.8723659 3.0106109 3.0111335
2.5009375 2.9218075 2.8813397 3.0074037 3.0175723
2.5092188 2.9323747 2.8904261 3.0043485 3.0238493
2.5175000 2.9429440 2.8996254 3.0014081 3.0295215
2.5257813 2.9535154 2.9089373 2.9985412 3.0341399
2.5340625 2.9640887 2.9183620 2.9957047 3.0372833
2.5423438 2.9746641 2.9278990 2.9928547 3.0385926
2.5506250 2.9852415 2.9375482 2.9899486 3.0378026
2.5589063 2.9958209 2.9473092 2.9869467 3.0347686
2.5671875 3.0064022 2.9571814 2.9838140 3.0294865
2.5754688 3.0169854 2.9671642 2.9805215 3.0221035
2.5837500 3.0275706 2.9772569 2.9770478 3.0129187
2.5920313 3.0381577 2.9874587 2.9733803 3.0023736
2.6003125 3.0487467 2.9977687 2.9695167 2.9910308
2.6085938 3.0593376 3.0081860 2.9654652 2.9795447
2.6168750 3.0699304 3.0187094 2.9612460 2.9686230
2.6251563 3.0805250 3.0293378 2.9568913 2.9589824
2.6334375 3.0911214 3.0400698 2.9524456 2.9513021
2.6417188 3.1017197 3.0509042 2.9479658 2.9461760
2.6500000 3.1123198 3.0618396 2.9435212 2.9440685
}\starPositiveData

\begin{groupplot}[
  group style={group name=countingstar,group size=2 by 1,horizontal sep=1.4cm},
  scale only axis,width=0.403\linewidth,height=0.26\linewidth,
  axis lines=left,xmin=0,tick align=outside,
  tick label style={font=\small},label style={font=\small},
  title style={font=\small},ymajorgrids,major grid style={black!13},
  no markers,
  legend style={draw=none,font=\small,legend columns=5,
    /tikz/every even column/.append style={column sep=0.55em}}
]
\nextgroupplot[
  title={Negative energies},xlabel={$\kappa$},ylabel={$N_-(\kappa)$},
  xmax=2.6,ymin=-0.18,ymax=1.2,xtick={0,0.5,1,1.5,2,2.5},ytick={0,1},
  legend to name=starcountinglegend
]
\addlegendimage{star exact}\addlegendentry{Exact count}
\addplot[star smooth] table[x=x,y=smooth] {\starNegativeData};
\addlegendentry{Smooth part}
\addplot[star one] table[x=x,y=one] {\starNegativeData};
\addlegendentry{$M=1$}
\addplot[star five] table[x=x,y=five] {\starNegativeData};
\addlegendentry{$M=5$}
\addplot[star ten] table[x=x,y=ten] {\starNegativeData};
\addlegendentry{$M=10$}
% The negative root solves kappa*sum_e tanh(kappa*l_e)=3*lambda.
\addplot[star exact,const plot,forget plot] coordinates {(0,0) (1.117507527654,1) (2.6,1)};

\nextgroupplot[
  title={Positive energies},xlabel={$k$},ylabel={$N_+(k)$},
  xmax=2.65,ymin=-0.32,ymax=3.25,xtick={0,0.5,1,1.5,2,2.5},ytick={0,1,2,3}
]
\addplot[star smooth] table[x=x,y=smooth] {\starPositiveData};
\addplot[star one] table[x=x,y=one] {\starPositiveData};
\addplot[star five] table[x=x,y=five] {\starPositiveData};
\addplot[star ten] table[x=x,y=ten] {\starPositiveData};
% The positive roots solve k*sum_e tan(k*l_e)=-3*lambda.
\addplot[star exact,const plot] coordinates {(0,0) (0.967867629782,1) (1.273609479573,2) (2.087708330267,3) (2.65,3)};
\end{groupplot}

\path (countingstar c1r1.south west) -- (countingstar c2r1.south east)
  node[midway,below=28pt] {\pgfplotslegendfromname{starcountinglegend}};
\end{tikzpicture}
\caption{Spectral counting functions (black lines) 
for the star with edge lengths
  \(1,\sqrt{2},\sqrt{3}\), Neumann conditions at the leaves, and
  \(\delta\)-type matching at the centre with \(\lambda=1\).
  The dashed lines compare this to the smooth part of the trace formula.
  The coloured curves add the contributions of the first
  \(M\) trace terms to the smooth part.}
\label{fig:star-counting}
\end{figure*}
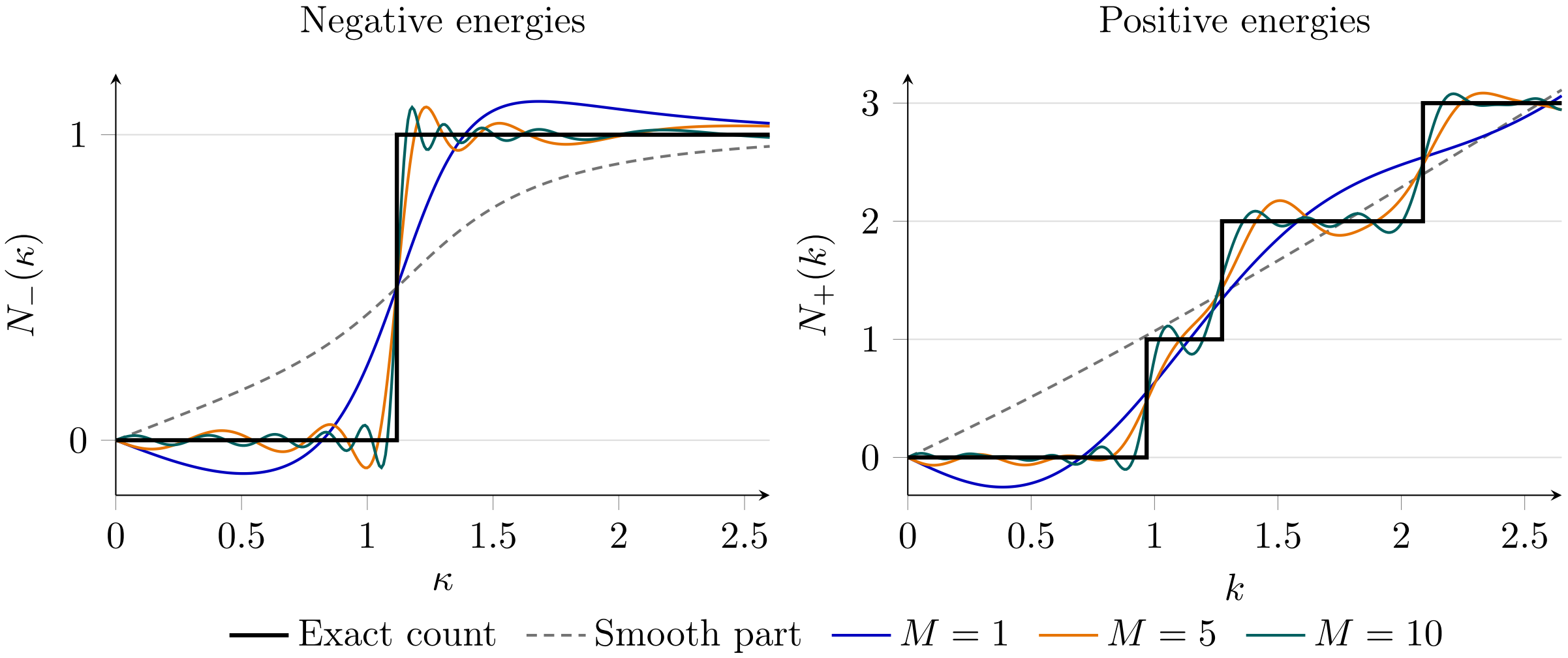

Next, let us consider a star 
graph with \(|\Eset|\) edges
and coordinates 
\(x_j \in (0, \ell_j)\)
(\(j=1,\dots, |\Eset|\)).
All edges are incident to a 
central vertex \(\mv_0\)
of degree \(d_0=|\Eset|\)
at their origin \(x_j=0\).
Their ends at 
\(x_j=\ell_j\) are 
incident to vertices \(\mv_j\)
of degree \(d_j=1\).
At the outer vertices we 
choose Neumann boundary 
conditions and at the central vertex
we choose \(\delta\)-type 
matching conditions
with strength \(\lambda\).
The connectivity of the graph and
the matching conditions 
imply
\begin{subequations}
    \begin{align}
        \mathsf{P}
        =&
        \begin{pmatrix}
            \mathsf{id}-
            \frac{1}{|\Eset|} 
            \mathbf{1} 
            \mathbf{1}^\dagger & 
            \mathsf{0}\\
            \mathsf{0}
            &
            \mathsf{0}
        \end{pmatrix},
        &
        \mathsf{Q}
        =&
        \begin{pmatrix}
            \frac{1}{|\Eset|} 
            \mathbf{1} 
            \mathbf{1}^\dagger & 
            \mathsf{0}\\
            \mathsf{0}
            &
            \mathsf{id}
        \end{pmatrix},\\
         \mathsf{L}
        =&
        \begin{pmatrix}
            \frac{\lambda}{|\Eset|} 
            \mathbf{1} 
            \mathbf{1}^\dagger & 
            \mathsf{0}\\
            \mathsf{0}
            &
            \mathsf{0}
        \end{pmatrix},&
         \mathsf{\Pi}
        =&
        \begin{pmatrix}
            \mathsf{0} & 
            \mathsf{id}\\
            \mathsf{id}
            &
            \mathsf{0}
        \end{pmatrix},\\
         \mathsf{S}(k)
        =&
        \begin{pmatrix}
            -\mathsf{id}+
            \frac{2 k}{(k-i\lambda)|\Eset|} 
            \mathbf{1} 
            \mathbf{1}^\dagger& 
            \mathsf{0}\\
            \mathsf{0}
            &
            \mathsf{id}
        \end{pmatrix},&
         \mathsf{S}_-(\kappa)
        =&
        \begin{pmatrix}
            -\mathsf{id}+
            \frac{2 \kappa}{(\kappa-\lambda)|\Eset|} 
            \mathbf{1} 
            \mathbf{1}^\dagger& 
            \mathsf{0}\\
            \mathsf{0}
            &
            \mathsf{id}
        \end{pmatrix},\\
        \mathsf{U}(k)
        =&
        \begin{pmatrix}
            \mathsf{0}
            &
            e^{i k \boldsymbol{\ell}}\\
            - e^{i k \boldsymbol{\ell}}
            +
            \frac{2 k e^{i k \boldsymbol{\ell}/2}
            \mathbf{1} 
            \mathbf{1}^\dagger
            e^{i k \boldsymbol{\ell}/2}}{(k-
            i\lambda)|\Eset|} 
            %e^{i k \boldsymbol{\ell}/2}
            %\mathbf{1} 
            %\mathbf{1}^\dagger
            %e^{i k \boldsymbol{\ell}/2}
            &
            \mathsf{0}
        \end{pmatrix},& 
        \mathsf{U}_-(\kappa)
        =&
        \begin{pmatrix}
            \mathsf{0}
            &-i
            \frac{
            \mathsf{id}+i 
            e^{- \kappa 
            \boldsymbol{\ell}}}{
            \mathsf{id}-i 
            e^{- \kappa 
            \boldsymbol{\ell}}
            }
            \\
            - i
            \frac{
            \mathsf{id}
            -i e^{- \kappa 
            \boldsymbol{\ell}}
            +i
            \frac{2 \kappa
            e^{-\kappa 
            \boldsymbol{\ell}/2}
            \mathbf{1} 
            \mathbf{1}^\dagger
            e^{-\kappa 
            \boldsymbol{\ell}/2}
            }{(\kappa-
            \lambda)|\Eset|} 
            %e^{-\kappa 
            %\boldsymbol{\ell}/2}
            %\mathbf{1} 
            %mathbf{1}^\dagger
            %e^{-\kappa 
            %\boldsymbol{\ell}/2}
            }{
            \mathsf{id}
            +i e^{- \kappa 
            \boldsymbol{\ell}}-i
            \frac{2 \kappa 
            e^{-\kappa 
            \boldsymbol{\ell}/2}
            \mathbf{1} 
            \mathbf{1}^\dagger
            e^{-\kappa 
            \boldsymbol{\ell}/2}}{
            (\kappa-
            \lambda)|\Eset|} 
            %e^{-\kappa 
            %\boldsymbol{\ell}/2}
            %\mathbf{1} 
            %\mathbf{1}^\dagger
            %e^{-\kappa 
            %\boldsymbol{\ell}/2
            %}
            }
            &
            \mathsf{0}
        \end{pmatrix},
    \end{align}
\end{subequations}
where all matrix blocks are \(|\Eset| \times 
|\Eset|\) matrices where
\(\mathbf{1}\) is the \(|\Eset|\)-dimensional
column vector with all components equal to 1 and
\(\boldsymbol{\ell}= 
\mathrm{diag} (\ell_1, \dots, \ell_{|\Eset|})\)
(note that this differs from the 
definition as a \(2|\Eset| 
\times 2 |\Eset|\) matrix in the main text as each
length only appears once).
The matrix fraction notation for 
the non-vanishing matrix blocks in \(\mathsf{U}_-(\kappa)\)
is well defined as numerator and denominator commute.
For positive energies \(E=k^2>0\) this leads to 
the secular function and trace formula
\begin{subequations}
    \begin{align}
        \xi(k,z)=
        &
        \mathrm{det}
        \left(\mathsf{id}+ 
        z^2 e^{2 i k \boldsymbol{\ell}}
        \left( 
        \mathsf{id}- \frac{2 k 
        \mathbf{1} 
        \mathbf{1}^\dagger}{
        (k - i \lambda) |\Eset|
        }
        \right)
        \right)\nonumber \\
        % = &
    %\mathrm{det}\left(\mathsf{id}+ 
     %   z^2 e^{2 i k 
      %  \boldsymbol{\ell}}\right)
       % \left(1
       % -\frac{2 k z^2}{
       % (k-i\lambda) |\Eset|
       % } \mathbf{1}^\dagger
       % \frac{e^{2 i k 
       % \boldsymbol{\ell}}}{
       % \mathsf{id} + z^2 e^{2 i k 
       % \boldsymbol{\ell}}}
       % \mathbf{1}
       % \right)\\
        =&
        \frac{-i}{(k-i\lambda)}
        \mathrm{det}
        \left(\mathsf{id}+ 
        z^2 e^{2 i k 
        \boldsymbol{\ell}}\right)
        \left(\lambda+ 
        \frac{k}{|\Eset|}
        \sum_{\me \in \Eset}
        \frac{z^2 
        e^{2 k i \ell_\me}-1}{i
        (z^2 e^{2ki \ell_\me}+1)}
        \right)\\
        N_+(k)=& 
        N_+^{\mathrm{Weyl}}(k) +
        N_+^{\mathrm{osc}}(k) 
        \nonumber\\
        N_+^{\mathrm{Weyl}}(k)=&
        \begin{cases}
        \frac{\mathcal{L} k}{\pi} -
        \frac{
        \arctan(k/\lambda)}{\pi}
        & 
        \text{if 
        \(\lambda \neq 0\)}\\
        \frac{\mathcal{L} k}{\pi} 
        -\frac{1}{2}&
        \text{if 
        \(\lambda = 0\)}
        \end{cases}
        \\
        N_+^{\mathrm{osc}}(k) =&
        \lim_{\epsilon \to 0^+}
        \sum_{n=1}^\infty
        \frac{e^{- 2 \epsilon n}}{n \pi} 
\mathrm{Im}\,
        \mathrm{tr}
        \left(
        e^{2 i k \boldsymbol{\ell}}
        \left(\frac{2k}{
        (k-i\lambda)|\Eset|} 
        \mathbf{1} 
        \mathbf{1}^\dagger
        -\mathsf{id}
        \right)   
        \right)^n .
    \end{align}
\end{subequations}
The corresponding expressions 
for the negative spectrum reduce to
\begin{subequations}
    \begin{align}
        \xi_-(\kappa,z)=
        &
        \mathrm{det} \left( 
        \mathsf{id} + z^2 
        \frac{\mathsf{id} +
        i 
        e^{-\kappa \boldsymbol{\ell}}}{
        \mathsf{id} -
        i 
        e^{-\kappa \boldsymbol{\ell}}
        } 
        \frac{\mathsf{id} -
        i 
        e^{
        -\kappa 
        \boldsymbol{\ell}}
        +\frac{2 i \kappa 
        e^{-\kappa \boldsymbol{\ell}/2}
        \mathbf{1}\mathbf{1}^\dagger
        e^{-\kappa \boldsymbol{\ell}/2}
        }{(\kappa -\lambda)|\Eset|}
        }{
        \mathsf{id} +
        i 
        e^{-\kappa \boldsymbol{\ell}}
        -\frac{2 i \kappa 
        e^{-\kappa \boldsymbol{\ell}/2}
        \mathbf{1}\mathbf{1}^\dagger
        e^{-\kappa \boldsymbol{\ell}/2}
        }{(\kappa -\lambda)|\Eset|}
        }
        \right) \nonumber\\
        %=
        %&
        %\mathrm{det} \left( 
        %\mathsf{id} + z^2 
        %\frac{\mathsf{id} +
        %i 
        %e^{-\kappa \boldsymbol{\ell}}}{
        %^\mathsf{id} -
        %i 
        %e^{-\kappa \boldsymbol{\ell}}
        %} 
        %\frac{\mathsf{id} 
        %-
        %i 
        %e^{
        %-\kappa 
        %\boldsymbol{\ell}}
        %+
        %\frac{2i\kappa e^{
        %-\kappa \boldsymbol{\ell}}}{
        %\left(
        %\mathsf{id}-i
        %e^{
        %-\kappa 
        %\boldsymbol{\ell}}\right)
        %\left(\kappa -\lambda
        %\right)|\Eset|
        %}\mathbf{1}
        %\mathbf{1}^\dagger
        %\frac{2 i \kappa 
        %e^{-\kappa \boldsymbol{\ell}/2}
        %\mathbf{1}\mathbf{1}^\dagger
        %e^{-\kappa \boldsymbol{\ell}/2}
        %}{(\kappa -\lambda)|\Eset|}
        %
        %}{
        %\mathsf{id} -
        %\frac{2i\kappa e^{
        %-\kappa \boldsymbol{\ell}}}{
        %\left(\mathsf{id}+i
        %e^{
        %-\kappa 
        %\boldsymbol{\ell}}\right)
        %\left(\kappa -\lambda
        %\right)|\Eset|
        %}\mathbf{1}
        %\mathbf{1}^\dagger
        %i 
        %e^{-\kappa \boldsymbol{\ell}}
        %-\frac{2 i \kappa 
        %e^{-\kappa \boldsymbol{\ell}/2}
        %\mathbf{1}\mathbf{1}^\dagger
        %e^{-\kappa \boldsymbol{\ell}/2}
        %}{(\kappa -\lambda)|\Eset|}
        %}
        %\right) \\
        %=&
        %(1+z^2)^{|\Eset|}
        %\frac{
        %\lambda - 
        %\frac{\kappa}{|\Eset|}
        %\sum_{\me \in\Eset}
        %\left(
        %\frac{1- e^{-2 \kappa 
        %\ell_\me}}{
        %1+e^{-2\kappa \ell_\me}
        %}
        %- \frac{1-z^2}{1+z^2}
        %\frac{2 i e^{-\kappa 
        %\ell_\me}}{
        %1+
        %e^{-2 \kappa \ell_\me}
        %}\right)
        %}{\lambda - 
        %\frac{\kappa}{|\Eset|} 
        %\sum_{\me \in 
        %\Eset}
        %\left(
        %\frac{1- e^{-2 \kappa 
        %\ell_\me}}{
        %1+e^{-2\kappa \ell_\me}
        %}
        %- 
        %\frac{2 i e^{-\kappa 
        %\ell_\me}}{
        %1+
        %e^{-2 \kappa \ell_\me}
        %}\right)}
        =&
        \left(1+z^2\right)^{|\Eset| -1}
        \left(1+z^2 \frac{A+iB}{A-iB}\right)
        \\
        A=& \sum_{\me \in \Eset}
        \left( \tanh{\kappa \ell_{\me}} - 
        \frac{\lambda}{\kappa}\right)
        \nonumber \\
        B=&\sum_{\me \in \Eset}
         \frac{1}{\cosh{\kappa \ell_{\me}}}
        \nonumber \\
        N_-(\kappa)=& N_-^{\mathrm{sm}}(\kappa) +
        N_-^{\mathrm{po}}(\kappa) \nonumber\\
        N_-^{\mathrm{sm}}(\kappa)=&    N_{-,0} + 
        \frac{1}{\pi}
            \arctan
                \left(
                \frac{
                A}{B}
                \right)
        \\
        N_{-,0}=& 
        \begin{cases}
            \frac{1}{2} & \text{if 
            \(\lambda>0\)}\\
            %0 & \text{if \(\lambda=0\)}\\
            -\frac{1}{2} & \text{if \(\lambda\le 0\)}
        \end{cases}\\
        N_-^{\mathrm{po}}=&
        - \lim_{\epsilon\to 0} 
        \sum_{n=1}^{\infty}\frac{(-1)^n e^{-2 \epsilon n}}{n \pi}
    %\mathrm{tr}
    %\left(
    %\frac{\mathsf{id} + \frac{2 i \kappa}
    %{(\kappa-
    %\lambda)|\Eset|}
    %\frac{e^{-\kappa \boldsymbol{\ell}}}{
    %\mathsf{id}
    %-i e^{-\kappa \boldsymbol{\ell}} 
    %}\mathbf{1}\mathbf{1}^\dagger
    %}{\mathsf{id}- \frac{2 i \kappa}{(\kappa-
    %\lambda)|\Eset|}
    %\frac{e^{-\kappa \boldsymbol{\ell}}}{
    %\mathsf{id}
    %+i e^{-\kappa \boldsymbol{\ell}} 
    %}\mathbf{1}\mathbf{1}^\dagger}
    %\right)^n  . 
    \mathrm{Im}
    \left(\frac{A+iB}{A-iB} \right)^n .
    \end{align}
\end{subequations}
The factorization of the secular function
above implies that negative energy eigenvalues
\(E=-\kappa^2\) (with \(\kappa>0\)) satisfy
\begin{equation}
    \kappa \sum_{\me \in \Eset} \tanh(\kappa \ell_{\me})= |\Eset| \lambda
\end{equation}
which implies that there is exactly one negative
eigenvalue if \(\lambda>0\), and none otherwise.
Figure~\ref{fig:star-counting} shows the corresponding
exact counting function
for a star graph with three edges and compares it to the
smooth part of the trace formula and addition of 
the first few
trace terms
that contribute to the periodic-orbit part.

%\bibliographystyle{unsrt}
%\bibliography{aipsamp}

%

\end{document}